\documentclass{iopjournal}

\usepackage{color}    
\usepackage{graphicx}
\usepackage{braket} 
\usepackage{dcolumn}
\usepackage{bm}
\usepackage{subfigure}
\usepackage{amssymb}
\usepackage{multirow}
\usepackage{amsmath}
\usepackage[english]{babel}
\usepackage{rotating}
\usepackage[utf8]{inputenc}
\usepackage{newunicodechar}
\DeclareUnicodeCharacter{0308}{\"{}}
\DeclareUnicodeCharacter{0300}{\`}
\usepackage[T1]{fontenc}
\usepackage[
backend=biber, 
style=phys, 
biblabel=brackets, 
pageranges=false,  
articletitle = true,
sortcites=true,
sorting=none,
defernumbers = false,
url=false,
doi=false,
isbn=false,
eprint=false
]{biblatex}
\hypersetup{
	    linktoc=page,
        colorlinks=true,               
        citecolor=blue,                 
        linkcolor=blue,                
        urlcolor=blue,                 
        breaklinks=true,               
 }
 
\usepackage{mathtools}

\newcommand{\eps}[0]{\varepsilon}	

\newcommand{\angstrom}{\text{\normalfont\AA}}
\newcommand{\lambdabar}{{\mkern0.75mu\mathchar '26\mkern -9.75mu\lambda}}

\renewcommand{\vec}[1]{\mathbf{#1}}

\bibliography{references_merged}

\begin{document}

\articletype{Topical  Review} 

\title{Quantum Effects in Plasmas II: Nonequilibrium\footnote{Dedicated to Werner Ebeling on the occasion of this 90th birthday.}}

\author{Michael Bonitz$^{1,2*}$\orcid{0000-0001-7911-0656}, 
Hanno Kählert$^{1,2}$\orcid{0000-0001-8242-9713}, 
Daniels Krimans$^{1}$\orcid{0009-0005-7582-2986}, 
Christopher Makait$^{1}$\orcid{0009-0008-1221-2664}, 
Jan-Philip Joost$^{1}$\orcid{0000-0000-0000-0000}, 
Erik Schroedter$^{1}$\orcid{0009-0000-5300-5620}, 
Dirk O.~Gericke$^{3}$\orcid{0000-0001-6797-9004},
Alina Kononov$^{4}$\orcid{0000-0002-6600-224X},
Andrew D. Baczewski$^{4}$\orcid{0000-0001-8553-9934},
Ulf Zastrau$^{5}$\orcid{0000-0002-3575-4449},
Yifan Yao$^{6}$\orcid{0009-0003-0331-3766 }, 
Andr\'e Schleife$^{6}$\orcid{0000-0003-0496-8214}, 
Jan Vorberger$^{7}$\orcid{0000-0001-5926-9192}, 
Zhandos Moldabekov$^{7}$\orcid{0000-0002-9725-9208}, 
Tobias Dornheim$^{7}$\orcid{0000-0001-7293-6615}
}

\affil{$^1$Institut für Theoretische Physik und Astrophysik, Christian-Albrechts-Universität zu Kiel, Kiel, Germany}

\affil{$^2$KiNSIS, Christian-Albrechts-Universität zu Kiel, Kiel, Germany}

\affil{$^3$Centre for Fusion, Space and Astrophysics, Department of Physics, University of Warwick, Coventry CV4 7AL, United Kingdom}

\affil{$^4$Center for Computing Research, Sandia National Laboratories, Albuquerque, NM 87123, United States of America}

\affil{$^5$European XFEL, Holzkoppel 4, 22869 Schenefeld, Germany}

\affil{$^6$Department of Materials Science \& Engineering, University of Illinois Urbana-Champaign,  Urbana, IL 61801, United States of America}

\affil{$^7$Institute for Radiation Physics, Helmholtz-Zentrum Dresden-Rossendorf e.V., 01328 Dresden, Germany}

\affil{$^*$Author to whom any correspondence should be addressed.}

\email{bonitz@physik.uni-kiel.de}

\keywords{warm dense matter, inertial confinement fusion, quantum plasmas, nonequilibrium, relaxation}

\begin{abstract}
In a recent article [M. Bonitz \textit{et al.}, Phys. Plasmas \textbf{33}, 100502 (2026), ``paper I''] an overview on quantum effects in plasmas in equilibrium was given that included a historical overview and a basic introduction to important equilibrium properties. Here we extend this analysis to nonequilibrium phenomena in dense plasmas. Nonequilibrium processes are of particular importance for plasmas exposed to strong time-dependent fields, such as x-rays or laser fields, e.g. in inertial fusion. The large variety of physical processes include shock waves, chemical and temperature relaxation, thermalization of the electron and ion momentum distribution, formation of plasmon spectra and so on. This field has seen dramatic progress over the recent decade. Here, we present an overview on the relevant physical processes and time scales. This is followed by an overview on recent experimental results and diagnostics tools. Finally, we summarize theoretical and simulation approaches which include quantum kinetic equations, time-dependent density functional theory and quantum hydrodynamics.
\end{abstract}

\tableofcontents

\section{Introduction}


The year 2025 was designated by UNESCO as year of quantum science and technology to celebrate 100 years of creation of quantum mechanics.
Since then quantum mechanics has completely revolutionized our understanding of the microcosmos and has led to dramatic progress in nanotechnology. This concerns nearly all areas of physics. Recent reviews cover, e.g., quantum materials and condensed-matter physics  \cite{qmaterialsroadmap2020}, quantum computation in chemistry \cite{mcardle2020}, atomic, molecular and optical physics  \cite{ye2024}, particle physics \cite{pdg2024}, quantum nanoscience \cite{quantumnanoscience2021},  quantum sensing in biomedicine \cite{aslam2023}, and quantum technology and novel programs across disciplines \cite{acin2018}.
On the other hand, plasmas -- the ``fourth state of matter'' -- are commonly associated with very hot ionized gases, that, at first sight, seem to have very little overlap with the realm of quantum physics. 
This notion is, of course, incorrect because quantum effects occur even in very hot matter such as fusion plasmas and, on the other hand, the field of plasmas - charged particle systems - has expanded tremendously extending also to very dense systems.
In fact, the relevance and diversity of quantum effects in plasmas was demonstrated in a recent journal issue \cite{bonitz_pop_26_ge}.
Further, in a recent review (paper I
\cite{bonitz_pop_26}) a broad overview on quantum effects in plasmas, the relevant parameters and theoretical methods was presented focusing on thermal equilibrium. At the same time, time-dependent phenomena are omnipresent in modern plasma physics, for example in plasmas exposed to shock compression, laser fields or x-rays. Thus, the question arises what is the importance and impact of quantum effects here. These questions are of particular relevance for warm dense matter (WDM) - an emerging field on the border of condensed matter and ionized gases - , for a recent overview and perspectives, see Vorberger \textit{et al.} \cite{vorberger_wdm_26}.

Compared to thermal equilibrium, observation and modeling of nonequilibrium processes in quantum plasmas is much more challenging and are, therefore, in the focus of the present review which directly continues paper I \cite{bonitz_pop_26}. Even though classical methods have advanced remarkably in recent decades, 
they are not a universal substitute for quantum dynamics. A classical phase-space model assigns ordinary probabilities to configurations; quantum theory evolves probability amplitudes and density matrices, and observables need not commute. Replacing amplitudes by probabilities discards phase-sensitive interference. A classical model also cannot, in general, represent entanglement, and take into account Fermi--Dirac exchange effects, Pauli blocking, or tunnelling.
Nonequilibrium conditions sharpen the distinction. A system under bias or exposed to an excitation pulse is not necessarily characterized by temperature and equilibrium free energy; it may have no conserved energy, may exchange energy with an environment, and may carry persistent currents. Quantum coherence can affect transient transport before dephasing, while memory effects and correlated dissipation can invalidate simple local-in-time rate equations. Classical concepts alone therefore miss mechanisms and sometimes predict qualitatively wrong behavior in the regimes where these effects are important \cite{landi2022,fazio2025}. A concrete example is electron irradiation of graphene: first-principles RT-TDDFT simulations show that, around 400~eV, an incident electron described as a quantum wave packet yields a finite backscattering yield due to quantum reflection, whereas an ensemble of classical point charges predicts a vanishing yield; this quantum effect diminishes only above about 600~eV~\cite{yao_npj_2026}, cf. also Sec.~\ref{ss:t-dep-stopping}. The main focus of the present paper is, therefore, on dedicated quantum methods that are crucial for accurately describing quantum plasmas and that will grow in importance in the years to come.

To discuss nonequilibrium quantum plasmas, first a comprehensive analysis of the relevant relaxation processes and their time scales  is needed which will be presented in Sec.~\ref{s:noneq-overview}.
After this, in Sec.~\ref{s:experiments}, we give an overview on time-resolved experiments and diagnostics.
In Sec.~\ref{s:simulations-old} standard plasma simulations are discussed, together with attempts to incorporate quantum effects. This is followed by an introduction to genuine nonequilibrium quantum methods, such as time-dependent DFT, in Sec.~\ref{s:tddft}, and generalized quantum kinetic equations, in Sec.~\ref{s:gen-qka}. Finally, in Sec.~\ref{s:qhd} we discuss how classical hydrodynamic approaches can be extended to quantum plasmas. The paper is concluded with a brief overview on additional quantum simulation methods and an outlook on future developments.


\section{Nonequilibrium quantum effects in dense plasmas}\label{s:noneq-overview}
The discussion of different relaxation stages of classical and quantum many-body systems goes back to Bogolyubov \cite{bogolyubov46} and has since then been extended to many fields, for recent discussions, see, e.g. Refs.~\cite{bonitz_qkt,bonitz_psst18} and references therein.
Here we present a brief overview on the relaxation stages that are relevant for quantum plasmas starting  by introducing  dimensionless parameters and proceeding to the relevant physical processes and time scales, cf. Tab.~\ref{tab:nonequilibrium-overview}.

\subsection{Dimensionless Parameters}\label{ss:parameters}
To set the stage we recall 
 the basic parameters of dense quantum plasmas and warm dense matter as defined in Refs.~\cite{ichimarureview1982,ICHIMARU198791,bonitz_qkt,bonitz_pop_19,ott_epjd18} and  paper I. The first are  
the degeneracy parameters of particle species ``a''
\begin{align}
\Theta_a & = \frac{k_B T_a}{E_{Fa}}  \label{eq:theta-def}  \,,\\
\chi_a & = n_a\Lambda_a^3,  \label{eq:chi-def}
\end{align}
  that contain characteristic length and energy scales -- the thermal de Broglie wavelength, and the Fermi energy of the particle species ``a'' (in 3D), respectively: 
\begin{align}
 \Lambda_a &=\frac{h}{\sqrt{2\pi m_a k_B T_a}}\,, \label{eq:lambda-def}\\
    E_{Fa} &= \frac{\hbar^2}{2m_a}(3\pi^2 n_a)^{2/3} = k_B T_{Fa}\,, 
    \label{eq:ef-def}
\end{align}
where $m_a$, $n_a$ and $T_a$ are the mass, free electron density and temperature.
Quantum degeneracy effects of the ions are important only in plasmas that are very strongly compressed, because the degeneracy parameter of the ions
is a factor $(m_e T_e/m_iT_i)^{3/2}$ smaller than the one of the electrons.
The second important parameter in dense plasmas is the classical coupling parameter of ions 
\begin{align}\label{eqn:gammai}
\Gamma_i= \frac{Q_i^2}{a_ik_BT_i}\,,    
\end{align}
 where $Q_i$ is the ion charge, $T_i$ the ion temperature, and $a_i$ is the mean interionic distance.
Further, the quantum coupling parameter (Brueckner parameter) of electrons in the low-temperature limit is
    \begin{equation}
    r_s = \frac{a_e}{a_B}, \qquad a_B = \frac{\hbar^2\epsilon_b}{m_r Q_i e},  
    \label{eq:rs-def}
    \end{equation}
    where $a_e=(4/3\pi n_e)^{-1/3}$ denotes the mean distance between two electrons,  $a_B$ is the Bohr radius, and $m_r=m_e m_i/(m_e+m_i)$ is  the reduced mass, and $\epsilon_b$ is the background dielectric constant. For hydrogen plasmas, $m_r \approx m_e$, $\epsilon_b=1$, and $a_B=0.529177\angstrom$. Alternatively, the coupling strength in the degenerate limit is defined by
    \begin{align}
        \Gamma^2_{qe} = \frac{(\hbar \omega_{pl})^2}{E^2_{Fe}} = r_s \cdot \frac{16}{9\pi}\left(\frac{12}{\pi} \right)^{1/3} \approx 0.885 \cdot r_s \,, 
    \end{align}
    where the factor $0.885$ applies to the case of hydrogen.
Sometimes it is useful to introduce an effective electron coupling parameter that interpolates between the classical and strongly degenerate limits,
\begin{align}
    \Gamma^{\rm eff}_e = \frac{e^2/a_e}{\left[(k_BT_e)^2+E_{Fe}^2\right]^{1/2} } = \frac{e^2}{a_ek_BT_e}\frac{1}{\left( 1 + \Theta_e^{-2} \right)^{1/2}}\,.
    \label{eq:gamma-eff}
\end{align}

Quantum effects may even be important in non-degenerate plasma, in particular when considering collisions between particles where, apart from inelastic effects such as ionization or recombination, the scattering of free particles causes diffraction effects. Such quantum diffraction during collisions may be estimated by the parameter 
$\kappa_a\Lambda_a$ with $\kappa_a$ being the inverse screening length (in the high temperature case given as $\kappa_a^2=4\pi e_a^2n_a/k_BT$). For values of $\kappa\Lambda\ge 1$, quantum diffraction is important, for $\kappa\Lambda<1$ a classical scattering process can be assumed.

Finally, the degree of ionization of the plasma -- the ratio of the density of free electrons, $n_e$, to the total (free plus bound) electron density -- 
\begin{align}
\alpha^{\rm ion} = \frac{n_e}{n_{\rm tot}}\,, \qquad n_{\rm tot} = n_e + n_{\rm bound}\,,
\label{eq:alpha-ion}
\end{align}
determines the relative importance of plasma properties compared with neutral gas or fluid effects. An alternative parameter that is often used for multi-electron atoms is the mean charge $Z$ per atom.
However, note that, in dense plasmas, there is no strict separation of electrons in ``free'' and ``bound'' ones (``chemical picture'', e.g., \cite{green-book}), and consequently, in first principles simulations, such as path integral Monte Carlo and density functional theory, no subdivision is being made (``physical picture''). At the same time, a distinction of the two components, even if it is only qualitative, maybe useful because free and bound electrons contribute differently to transport and optical properties of dense plasmas. Therefore, recently, various concepts to define and extract $\alpha^{\rm ion}$ and $Z$ in first-principles simulations were investigated, e.g., \cite{filinov_pre_23,bellenbaum_25,bonitz_cpp_25}, for a broader discussion, see Ref.~\cite{bonitz_pop_24}. 

In the following, we concentrate on nonequilibrium phenomena  of in quantum plasma and discuss the main relaxation stages, starting from the fastest processes and moving on to the longest time scales.

\subsection{Collective effects and screening}\label{ss:screening}
In systems with long range Coulomb interaction screening is a key effect. It leads to a regularization of the pair interaction at large distances and to a convergence of thermodynamic properties and collision integrals of charged particles.
The general result for the dielectric function can be expressed in terms of the Coulomb potential (Fourier component) $w_q$ and the longitudinal polarization function $\pi_q$:
\begin{align}\label{eq:eps-def}
    \varepsilon_\textbf{q}(\omega) &= 1 -  w_q\pi_\textbf{q}(\omega),\qquad  w_q \equiv w(q) = \frac{4\pi e^2}{q^2}\,.
\end{align}
The polarization function involves the random phase approximation (RPA) result and the dynamic local field correction $G(q,\omega)$ \cite{giuliani2005quantum, onida_electronic_2002}:
\begin{align}
    \pi_\textbf{q}(\omega)&= \frac{\pi^{\rm RPA}_\textbf{q}(\omega)}{1+ w_qG(\textbf{q},\omega)\pi^{\rm RPA}_\textbf{q}(\omega)}\,.
    \label{eq:pi-def}
\end{align}
$G(q,\omega)$ plays a key role in linear response theory, e.g. \cite{bonitz_pop_26} and in time-dependent DFT where it is directly related to the exchange-correlation kernel, cf. Sec.~\ref{ss:lr-tddft}.
In the mean field limit, $G \to 0$, and we recover the RPA dielectric function
\begin{align}
    \varepsilon^{\rm RPA}_\textbf{q}(\omega) &= 1 - w_q\pi^{\rm RPA}_\textbf{q}(\omega)\,,
    \label{eq:eps_rpa}\\
    \pi^{\rm RPA}_{\textbf{p}}(\omega) &=
    \sum_{\sigma}
    \int\frac{d\bar{\textbf{p}}}{(2\pi\hbar)^3}
    \frac{f(\bar{\textbf{p}},t) - f(\bar{\textbf{p}}+\textbf{p},t)}
    {E(\bar{\textbf{p}},t) - E(\bar{\textbf{p}}+\textbf{p},t) + \hbar\omega +i0^+}
    \,,
    \label{eq:pi_rpa}
\end{align}
which corresponds to the Lindhard (Vlasov) polarization, in case of a quantum (classical) plasma,  
that will be used throughout this paper. In multicomponent systems we will also use the notation $\pi^{\rm RPA}_{a}(\textbf{p},\omega)$ where ``a'' indicates the species and the polarization involves the distribution function $f_a$.
Collective modes with the dispersion $\omega(q)$ follow from the zeroes of the dielectric function, $\epsilon_\textbf{q}[\omega(q)] \equiv 0$, where we restrict ourselves to longitudinal modes, i.e., plasmons. This is a complex equation for a complex frequency which is usually solved assuming weak damping (weak imaginary part of $\omega$), for a detailed discussion, see Ref.~\cite{hamann_cpp_20}.

The dielectric function, at the same time, governs the dynamical (i.e., frequency-dependent) screening of the pair interaction within linear response.
The Fourier transform of the screened pair interaction will be denoted $W_\textbf{q} \equiv W(\textbf{q})$ and is given by:
\begin{align}
   W_{\mathbf{q}}(\omega) & \equiv \frac{w_q}{\varepsilon_\mathbf{q}(\omega)}=
w_q\, \varepsilon_{\mathbf{q}}^{-1}(\omega) \,,
\end{align}
where the inverse dielectric function is defined as
\begin{align}
    \varepsilon^{-1}_\mathbf{q}(\omega)=1+w_q \chi_\mathbf{q}(\omega)\,,
\end{align}
involving the density response function (susceptibility) 
$\chi$ that is related to the polarization via 
\begin{align}
    \chi_\textbf{q}(\omega) = \frac{\pi_\textbf{q}(\omega)}{1-w_q \pi_\textbf{q}(\omega)} = \pi_\textbf{q}(\omega)\left(1 + \frac{w_q \pi_\textbf{q}(\omega)}{1-w_q \pi_\textbf{q}(\omega)}\right)\,.
\end{align}
Thus, only for an ideal system, $w \to 0$, $\chi$ and $\pi$ are identical.

In nonequilibrium the response functions become time dependent, i.e., $\chi(\omega) \to \chi(\omega,t)$ and $\pi(\omega) \to \pi(\omega,t)$, i.e., the plasmon spectrum evolves in time. Note that this time dependence is, in general, quite complex: there is an explicit time dependence and an additional one through the distribution function, which depends on the time scales that are considered, cf. Sec.~\ref{ss:time-scales}.

\subsection{Relaxation stages and time scales}\label{ss:time-scales}
When a many-particle system is driven out of equilibrium by external fields or other excitations, a large variety of relaxation processes set in. If the excitation is weak, the relaxation is typically well described by perturbation theory or linear response theory, e.g. \cite{giuliani2005quantum}: the response of the system is computed based on the ground state or equilibrium properties of the unperturbed system. The key quantities here are linear response functions, such as the spin or density response function, the dielectric function, the dynamic structure factor, conductivity or opacity. These quantities were in the focus of paper I \cite{bonitz_pop_26}, and some new results will be presented in Sec.~\ref{ss:lr-tddft}.

If the excitation is moderately strong, one can attempt to go beyond linear response by considering nonlinear corrections while still assuming that the system remains in the initial state (typically ground state or equilibrium), e.g.~\cite{dornheim_prl_20,dornheim_prr_21}. However, the focus in the present paper is on strong excitation where linear and nonlinear response theory do not apply. In this case, the nonequilibrium dynamics of the perturbed system must be taken into account and computed directly using dedicated time-dependent simulations like those discussed in Sec.~\ref{ss:rt-tddft}.

The issue of different relaxation processes and time scales has been broadly discussed in condensed matter systems. Examples are coupled electron and phonon hydrodynamics in semiconductors \cite{quan_prl_25}. A detailed discussion of heat transport in semiconductors, including the large variety of different processes and the hierarchy of theoretical concepts has been given in Ref.~\cite{diLucente_adp_26}.

In classical and quantum plasmas there is a variety of relaxation processes with a broad spectrum of time scales. They include \cite{klimontovich_83, bonitz_qkt}
\begin{itemize}
    \item the correlation time, $\tau_{\rm cor} \sim \omega_{pl}^{-1}$, determining the formation of correlations and the plasmons is, in the case of a dense plasma (density of order of electron density in metals), on the order of sub-femtoseconds, see Sec.~\ref{ss:corr-eq}.
    \item the electron momentum orientation relaxation time, $t^{(\vec p)}_{\rm rel}$ which is the time scale of isotropization of an initially anisotropic momentum distribution, see Sec.~\ref{ss:momentum-orientation-eq}. 
    \item the electron energy relaxation time, $t_{\rm rel} \sim {\nu_{\rm col}}^{-1}$ which is related to binary collisions of frequency $\nu_{\rm col}$ and is different for different collision processes. The shortest time is typically related to electron-electron collisions which are happening on femto-second time scales. Collision frequencies follow from the collision integrals of kinetic theory, see Secs.~\ref{ss:momentum-eq} \&~\ref{ss:kin-eq}.
    \item the time scale of ionization and recombination processes is related to the corresponding rate coefficients $\alpha$ and $\beta$, respectively, cf. Sec.~\ref{ss:chem-eq}.
    \item the energy relaxation time, $t^i_{\rm rel} \sim {\nu^i_{\rm col}}^{-1}$ of ions which is related to binary collisions between ions of frequency $\nu^{ii}_{\rm col}$, as well as of ions with electrons, $\tau_{ei}\sim{\nu^{ei}_{\rm col}}^{-1}$, at scales of pico-seconds, see Sec.~\ref{ss:temp-eq}. 
    \item The ratio of the characteristic lengths of inhomogeneities to the sound speed determines a time scale for hydrodynamic simulations. Typical time scales, however, might be reduced by the time scales of shock waves traveling through the system (with typical speeds on the order of $(1\dots 100)$km/s$=(1\dots 100)$nm/ps), such that processes happen on several tens to hundreds of picoseconds up to tens and, sometimes even, up to tens of nanoseconds, see Sec.~\ref{ss:density-eq}. 
\end{itemize}

\begin{table}[ht]
    \centering
    \begin{tabular}{c|c|l|c|c|c}
        & \textbf{t-scale} & \textbf{process} & \textbf{Experiment} & \textbf{Theory} & \textbf{Simulation}\\\hline
        I. & $\tau_{\rm cor}$ & Formation of correlations & Sec.~\ref{ss:exp-generation} & Sec.~\ref{ss:corr-eq} & Sec.~\ref{ss:rt-tddft}, Fig.~\ref{fig:tddft_excitation}\\
        & & and spectra & Ref.~\cite{yan2024terawatt} &  & Sec.~\ref{ss:plasmon-buildup}, Fig.~\ref{fig:G1G2_DynScreening} \\
        II. & $t_{\vec p,\rm rel}$ & e-momentum orientation & -- & Sec.~\ref{ss:momentum-orientation-eq} & Sec.~\ref{ss:t-dep-stopping}, Fig.~\ref{fig:GWStopping}\\
        && relaxation &
         &  &\\
        III. & $t_{\rm rel}$ & e-momentum equilibration & Sec.~\ref{ss:exp-diagnostics} & Sec.~\ref{ss:momentum-eq} & Sec.~\ref{ss:rt-tddft}, Fig.~\ref{fig:tddft_thermalization}\\
        &&& Refs.~\cite{van2018clocking,Fletcher2022}  && Sec.~\ref{ss:t-dep-stopping}, Fig.~\ref{fig:G1G2_DynScreening}.a\\
        IV. & & Local chemical equilibration & Sec.~\ref{ss:exp-diagnostics}~\cite{Huang2026} & Sec.~\ref{ss:chem-eq} & \\
        V. & $t^{i}_{\rm rel}$ & i-momentum equilibration & Sec.~\ref{ss:exp-diagnostics}~\cite{Griffin2026} & Sec.~\ref{ss:momentum-eq-i} & Sec.~\ref{ss:md}\\
        VI. & $\tau_{ei}$& Temperature equilibration & Sec.~\ref{ss:exp-diagnostics} & Sec.~\ref{ss:temp-eq} & Fig.~\ref{fig:zei_scheme}\\
        &&& Refs.~\cite{zastrau_resolving_2014,Griffin2026} && Sec.~\ref{ss:lr-tddft}\\
        VII. & & Hydrodynamic relaxation & Sec.~\ref{ss:exp-generation}, \ref{ss:exp-diagnostics} & Sec.~\ref{ss:density-eq} & Secs.~\ref{ss:qhd}, \ref{s:qhd}\\
        &&& Refs.~\cite{Laso_Garcia_2026,Allen_2025} &&\\
    \end{tabular}
    \caption{Overview of nonequilibrium processes in dense quantum plasmas, starting from fast processes. Table shows the generic picture. In some cases phases may be overlapping, for details see text. 
    }
    \label{tab:nonequilibrium-overview}
\end{table}
\subsection{Dynamics of correlations and quasiparticle and plasmon spectra}\label{ss:corr-eq}
The shortest time scale in an interacting many-particle system is related to the formation of binary and higher order correlations that proceeds on the scale of the correlation time $\tau_{\rm cor}$ \cite{bonitz-etal.96pla,bonitz96pla}. For example, during rapid creation of a plasma, e.g. by photoionization, particles are initially uncorrelated and require some time of the order of $\tau_{\rm cor}$ to establish their correlations. If the net interaction energy is negative, as in a stable system, this correlation build up is associated with a kinetic energy increase, because total energy is conserved, as was demonstrated numerically by Bonitz \textit{et al.}, e.g. in Ref.~\cite{bonitz-etal.97pre} and by Murillo \cite{murillo_prl_01}. 
The effect of temporal and spatial correlation build up has been demonstrated for a classical system of dust particles in a harmonic trap that are known to form spherical crystals. Kählert\textit{ et al.} demonstrated via Langevin dynamics simulations that rapidly turning off the laser heating allows to follow the build up of correlations and shell structure~\cite{kaehlert_prl_10}.  
Similar dynamics of correlations is observed after rapid changes of the interaction potential or the spin statistics, e.g., due to laser ionization of an atomic gas~\cite{gericke_jpa03,gericke_jpa03spin}, and can even be associated with cooling, in case the plasma was initially in an overcorrelated state.
In order to observe this effect, obviously, the simulation must conserve total energy and not just kinetic energy, as in the case of standard Markovian kinetic equations that involve Fermi's golden rule, cf. Sec.~\ref{ss:kin-eq}. Generalized quantum kinetic equations that conserve total energy will be discussed in Sec.~\ref{s:gen-qka}.
Physical effects that are closely related to the formation of correlations are the  formation of the single-particle spectrum (density of states) or of the plasmon spectrum in a system with long-range interaction. This was first demonstrated for optically excited semiconductors theoretically and experimentally \cite{banyai_prl_98_PhysRevLett.81.882, leitenstorfer_nature_2001}, see also Ref.~\cite{haug_koch_2009}. More recently, femtosecond spectroscopic ellipsometry on highly excited ZnO, combined with first-principles modeling of Pauli blocking, band-gap renormalization, and free-carrier screening, resolved the transient dielectric function~\cite{richter_njp_2020,herrfurth_prr_2021}, i.e., the $q\to 0$ analog of the time-dependent loss function discussed in Sec.~\ref{ss:plasmon-buildup}. A first demonstration for dense plasmas will be presented in Sec.~\ref{ss:plasmon-buildup}, cf. Fig.~\ref{fig:G1G2_DynScreening}.


\subsection{Momentum orientation relaxation of electrons}\label{ss:momentum-orientation-eq}
This process describes the formation of an isotropic electron momentum distribution from an initially anisotropic distribution $f(\textbf{p},t)$. This relaxation is typically significantly faster than the thermalization of the momentum distribution, see Sec.~\ref{ss:momentum-eq}. This is well known for classical plasmas and was demonstrated for quantum plasmas as well (optically excited electron-hole plasmas in semiconductors) in Ref.~\cite{binder-etal.97prb} by Binder \textit{et al.}. More recently, femtosecond momentum isotropization and electron relaxation was studied in laser excited noble metals \cite{knorr_prb_25} and dielectrics \cite{rethfeld_prb_17}. Also, detailed studies of laser ablation of solids and liquids using subpicosecond lasers have been presented \cite{rethfeld_jpd_17}. While in solids the anisotropy of the band structure is a natural source for an anisotropy of the momentum distribution of laser excited electrons, the situation in plasmas is different. Here, the density of states of a fully ionized plasma is isotropic, so anisotropy may emerge only in case of strongly anisotropic excitation processes. This is a common situation in case of strong linear polarized electric fields or upon impact of particle beams - a scenario that is of high relevance for dense quantum plasmas. 
In this paper we will present new numerical results for the momentum orientation relaxation of electrons in dense plasmas upon the impact of energetic electrons. The results are based on solving generalized quantum kinetic equations and are included in Sec.~\ref{ss:t-dep-stopping}, in particular in Fig.~\ref{fig:GWStopping}.

\subsection{Momentum equilibration of electrons}\label{ss:momentum-eq}
%
Irradiation of matter with photons, be it in the infrared, optical, VUV, or x-ray range, can produce excited electrons within fractions of femtoseconds. Thus, the electrons are out of equilibrium and the electronic Wigner function shows deviations from the initial Fermi or Boltzmann shape. The quantum theory of the interaction of light with plasmas (or generally warm dense matter)~\cite{bornath_lpb_00,kremp_cpp_01,kremp_jpcs_06}
provides the kinetic equations that describe the excitation and relaxation processes of the electron distribution function during and after illumination. At intermediate laser intensities of up to $10^{14}$W/cm$^2$, collisional absorption, also called inverse bremsstrahlung is the most important mechanism that couples the photon energy into the target~\cite{Hilse_pre_2005,Grinenko_prl_2009,Moll_njp_2012,Turnbull_prl_2023,Sherlock_pre_2024}. If the (laser-)light is of the VUV or x-ray spectrum, one can expect ionization
of inner shells and ionization and recombination cascades~\cite{Nagler_nat_2009,xraypac,Mercadier2024}. Ultra-high intensity lasers with intensities beyond $10^{18}$W/cm$^2$ cause a number of acceleration effects of the electrons due to the relativistic nature of the light-matter interaction~\cite{RavindraKumar:26a,RavindraKumar:26b}.

It is usually a kinetic equation of Markovian type that is used for the description of the relaxation of the electron distribution (omitting other terms such as due spatial inhomogeneities or external fields)
\begin{align}
    \frac{\partial f(\textbf{r},\textbf{p},t)}{\partial t}=I(\textbf{r},\textbf{p},t)\,,
\end{align}
see Sec.~\ref{ss:kin-eq}. The electron-photon interactions responsible for the excitation of electrons and the electron-electron collision processes responsible for the relaxation that occur in the collision integral $I$ are included in a variety of different ways. The base equation is usually the Boltzmann kinetic equation (Sec.~\ref{ss:kin-eq:boltz}) in which simple matrix elements are inserted. Medvedev, Ziaja-Motyka and co-workers used a combination of Monte Carlo rates and a Boltzmann 
solver~\cite{medvedev2011short,Ziaja_trans_2023}. 
In dielectrics and metals, a collision matrix element of Debye-type has been used in Boltzmann equations with great success~\cite{Rethfeld_prb_2000,Rethfeld_2002,Rethfeld_2004,Mueller_prb_2013}. First-principles approaches developed for condensed matter replace such model matrix elements by ab initio electron--electron and electron--phonon matrix elements~\cite{bernardi_prl_2014,sangalli_epl_2015}. Apart from electron-electron collisions, electron-phonon interactions can be accounted for on the same level~\cite{Riffe_prb_2023}. As the equilibration of the electron distribution is a precursor to the total temperature relaxation and might even overlap when the system is pumped (e.g., via laser) for long enough, a coupling of the Boltzmann kinetics with a two-temperature model (TTM) might be appropriate~\cite{Maldonado_prb_2017,caruso_ultrafast_2022,Bezhanov_ijhmt_2022}. Alternatively, the coupling of a Fokker-Planck code with a separate treatment for the core electrons (using CCFly) has been attempted~\cite{shi_pop_2024}.

The results show that the relaxation of non-equilibrium features in the electron distribution, like high energy bumps or spikes (from core electron excitation) or high energy tails (from optical pumping) relax towards equilibrium on some $10$s of femtosecond time scales~\cite{Rethfeld_2004,faeustlin_prl10,shi_pop_2024}. This is consistent with the qualitative equilibration found in RT-TDDFT simulations with the LRC functional, Fig.~\ref{fig:tddft_thermalization}, and can be compared with the $GW$--G1--G2 relaxation of the electron momentum distribution shown in Fig.~\ref{fig:G1G2_DynScreening}a). However, depending on the system in question and the excitation level, high energy tails in the distribution can survive for a few hundred femtoseconds~\cite{Vorberger_PLA_2024}.

\subsection{Momentum equilibration of ions}\label{ss:momentum-eq-i}
%

The ion motion can be mostly described classical due to their high mass. However, quantum effects may arise indirectly via the quantum nature of the electrons and their influence on the effective interactions between the ions. Nonequilibrium phenomena within the ion subsystem are typically driven by the sudden changes of ion-ion interactions due to the breaking of bound states, strong ionization by an external driver, or modifications of the screening of ion charges by relaxing electrons \cite{vorberger_wdm_26}. Direct excitations of ions are mostly related to heating and compression via shock waves. In many cases, these changes are almost instantaneous compared to the typical relaxation time within the ion subsystem that can be estimated by the ion plasma frequency. In special cases, the electron properties may, however, change over longer periods of time and, thus, excitations and relaxation of the ions and electrons occur simultaneously. Examples for the latter scenario are often related to internal energy redistribution like slow Auger processes \cite{medvedev2011short} or recombination due to reduced 
temperatures \cite{Ndione_2022}. 

The relaxation of the ion component follows similar stages as the electron relaxation described above: firstly, the distribution becomes isotropic, especially, after directional pushes like in shock waves; secondly, the potential and kinetic energies of the ions find a new balance which may strongly change the spatial arrangements and temperature of the ions; and finally, the momentum distribution will approach its equilibrium form which is Maxwellian for classical particles like ions. 

Many studies modelling the interaction of intense short-pulse laser with solids use particle-in-cell simulations \cite{2015_Arber_et_al} as this method can follow the dynamics of the highly energetic electrons. However, they are only valid for the ion dynamics if the material is heated very rapidly and, thus, transformed into an ideal plasma state. If the excitation is less intense, the strong forces between the ion and the associated spatial arrangements remain important throughout the excitation and relaxation process. In this case, the directional and momentum relaxation of the ions in dense matter can be readily modelled by classical molecular dynamics simulations. There exist publicly available codes such as LAMMPS \cite{thompson2022}, that allow to treat the ion motion explicitly while including effects of the electron background via the ion-iion interaction potential. In this way, the dynamics of phase transitions can be followed \cite{Molina_2022}. New developments also allow for a dynamic treatment of the interaction that can model, e.g., the energy transfer from the electrons to the ions \cite{Mo_2026} within a two-temperature model, see also Sec.~\ref{ss:temp-eq}.

The build-up of ionic correlations can have a profound impact on the relaxation and final state of the plasma. Even relatively weak excitations can result in phase changes and strong ion heating as a response. The most extreme case for such processes is the creation of ultra-cold plasmas. Here, ultra-cold gases in magneto-optical traps are ionized by lasers \cite{Killian_2007}. Due to the sudden switch to Coulomb interaction both components heat up by multiple orders of magnitude and complex protocols are required to mitigate this heating and create more strongly coupled plasma \cite{Gericke_2003,Roberts_2004,Bannasch_2013}. Another example of strongly driven ions is non-thermal melting in semiconductors where the laser excitation breaks a significant number of bonds that define the lattice structure \cite{Stampfli1994,Silvestrelli_1996,Rousse_2001}. As the ions are then subject to a strongly changed energy landscape, they rearrange and heat in the process without thermal coupling to the hot electrons. This melting process has been studied both, statically, using the energy balance, and dynamically, following the ion motion directly. Interestingly, free-electron lasers provide nowadays the precision that allows to track the ion heating after short-pulse laser interactions
\cite{White2025}.

\subsection{Local ionization and recombination equilibrium }\label{ss:chem-eq}
%
Initial energy input into the system can alter the ionization degree in a variety of ways. 
Laser light might ionize valence electrons of solids directly, whereas x-rays can bring core electrons into the conduction band and follow-up Auger effects might take place. The heating of conduction band electrons might change the potential in which the remaining bound electrons sit, causing further ionization. Fast electrons might ionize other electrons via collisions. Shocks will alter the ionic structure of the target in such a way that the electronic structure is out-of-equilibrium with it, promptly ionizing the system.

Naturally, such fast ionization is followed by a rebalancing of energies and also by recombination towards a new ionization balance at (a) different temperature(s). At times of up to several tens of femtoseconds, such recombination is so fast, that a system of rate equations is needed to describe the dynamics. At later reaction stages of hundreds of femtoseconds to picoseconds, when the recombination overlaps with the temperature equilibration, the chemical composition changes only parametrically with the (electron) temperature and a coupling of the Saha equation with temperature relaxation models (see Sec.~\ref{ss:temp-eq}) gives good quality predictions.

The temporal evolution of the number density of free electrons, ions and atoms in a plasma, is given by the solution of a kinetic equation for the Wigner distribution $f(\textbf{r},\textbf{p},t)$~\cite{ohde_pop_95,ohde-etal.96pp,Bornath_pop_1998,Grubert_2005,Gericke_jpa_2006}, cf. Sec.~\ref{ss:kin-eq}
\begin{align}
    \frac{\partial n_a(\textbf{r},t)}{\partial t}=\int\frac{d\textbf{p}}{(2\pi\hbar)^3}\frac{\partial f_a(\textbf{r},\textbf{p},t)}{\partial t}\,.
\end{align}
Therefore, the change in densities is given by the sum of collision terms $W$
\begin{align}
    \frac{\partial n_a(\textbf{r},t)}{\partial t}&=W_a\,,\quad a=\{e,i\}\,,\\
    \frac{\partial n_{(ei)}(\textbf{r},t)}{\partial t}&=\sum_jW_{(ei)}^j\,,
\end{align}
where the first line contains the change of the densities of electrons and ions ($a=\{e,i\}$) and the second line contains the changes of the atomic densities with the sum $j$ running over the internal quantum states of the atoms. The collision contribution  $W_a$ is related to the collision integrals $I$ of the kinetic equation
\begin{align}
    W_e=W_i=-\sum_j W_{(ei)}^j=-\sum_j\int\frac{d\textbf{p}}{(2\pi\hbar)^3} \sum_{c=\{e,i\}}I_{(ei)c}\,,
\end{align}
where elastic binary collisions do not contribute, since they do not change the plasma composition. The final expression that can be derived then features the rate coefficients of impact ionization $\alpha_j^c$ and of three-body recombination $\beta_j^c$
\begin{align}
    W_e=\sum_{c=\{e,i\}}\sum_j \left( \alpha_j^c n_c n_{(ei)}^j - \beta_j^c n_c n_e n_i\right)\,.
\end{align}
Rate coefficients may strongly differ from those of an ideal plasma, due to the importance of quantum and Coulomb interaction effects~\cite{Turnbull_pop_2024}. The latter can be taken into account using, e.g., the T-matrix approach~\cite{Schlanges_pra_1988}, see also Sec.~\ref{ss:kin-eq:boltz}. The general form of the rate coefficients can be taken as
\begin{align}
\alpha_i^c={\alpha_i^c}^{\,id}
\exp\left(\left[\Delta_{i+1}-\Delta_i -\Delta_e\right]/k_BT_e\right)\,,\qquad \beta_i^c \approx {\beta_i^c}^{\,id}\,.
\end{align}
Here, the shift of the energy levels of isolated atoms due to the surrounding medium, i.e., the difference in atomic structure between an isolated atom and an atom embedded in a plasma, is described by the $\Delta$-quantities. These are the static limits of the true dynamic shifts of two-particle states in medium. Simple approximations include the Debye, Ion-sphere, Stewart-Pyatt or Ecker-Kr\"oll models, respectively~\cite{stewart-pyatt_66,ecker-kroell_63,kremp_quantum_2006}. More complete models are based on solutions of the two-particle Schr\"odinger equation in a medium~\cite{Seidel_pre_1995,Arndt_1996,Kraeft_1997,Fehr1998}. 

However, most, if not all, of these models have been derived for equilibrium. True non-equilibrium effective eigenstates, level shifts or the behavior of the continuum edge in non-equilibrium are not known. In the spirit of the lowest order static Debye shift
\begin{align}
    \Delta_e=-\kappa \frac{e^2}{2}\,,
\end{align}
one can generalize the screening parameter $\kappa$ to non-equilibrium distributions that are isotropic in momentum space, using the general definition \cite{bonitz_qkt}
\begin{align}\label{eq:kappa-noneq}
\kappa_a^2(\textbf{r},t)=\frac{4Z_a^2e^2m_a}{\pi\hbar^3}\int\limits_0^{\infty} dp \,f_a(\textbf{r},p,t)\,.
\end{align}

Isolated atom (molecule) x-ray cross sections and rate coefficients may be calculated using DFT or Hartree-Fock-Slater methods~\cite{xatom,xmolecule} and be applied in many-particle systems including collisional processes~\cite{xraypac,xatom,xmolecule,xmdyn}. These can also be coupled to kinetic Boltzmann solvers~\cite{medvedev2011short,Ziaja_trans_2023}. However, since the latter codes mainly concentrate on the interaction of atoms, molecules and plasmas with hard x-rays, they treat the electrons classically. Commonly used rate equation codes that can take into account thousands if not millions of different levels and configurations via the concept of super-configurations are FLYCHK and SCFLY~\cite{FLYCHK,SCFLY}.

The initial evolution of ionization and recombination has to be described using rate equations, in particular for as long as any driver (laser, x-ray source) is still active. $10$s to $100$s of femtoseconds after the driver has been switched off, the equilibration of the chemical composition will slow down and will only parametrically depend on the (now established) electron temperature~\cite{Grubert_2005}. In such case, the system of rate equations will be equal to the Saha equation and the ionization degree or fraction of atoms will be easier to calculate using it
\begin{align}
    \frac{n_i}{n_{i+1}}=\frac{g_i}{g_{i+1}}\exp\left(\beta\left[\mu_e^{id}+I_i^{\rm eff}\right]\right)\,,
\end{align}
with $\beta=1/k_BT_e$, $g_i$ being statistical weights, and $I_i^{\rm eff}=|E_i|+\Delta_{i+1}-\Delta_{i}+\Delta_{e}$, again describing the effective ionization energies. Attempts have also been made to use the Saha equation as a tool to ``reverse-engineer'' the effective ionization energies given some information from first principle simulations or experiment on the charge states of the system~\cite{Ciricosta2016,bellenbaum_25,bonitz_cpp_25}.

Since ionization requires substantial energy (from particles or radiation) and recombination releases energy (in form of kinetic energy or photons), it is in many cases appropriate to couple the relaxation of the charge states to a temperature or energy relaxation~\cite{ohde_pop_95,ohde-etal.96pp,Bornath_pop_1998,Gericke_jpa_2006}, see Sec.~\ref{ss:temp-eq}.
\subsection{Temperature equilibration and two-temperature relaxation}\label{ss:temp-eq}
%
Temperature equilibration is among the slower processes in dense plasmas and has recently attracted substantial experimental  and theoretical interest. We, therefore, provide a detailed overview on the existing theoretical concepts. An overview on current experiments will be given in Sec.~\ref{s:experiments}.
There is a large variety of situations in dense plasmas. One is the case of nonuniform temperature. The relaxation towards a uniform distribution proceeds on hydrodynamic scales and will be considered in Sec.~\ref{ss:density-eq}. Another case is that of an anisotropic temperature which arises, e.g., in a magnetic field. A detailed analysis of correlated classical plasmas with anisotropic temperature has been given by Ott \textit{et al.} \cite{ott_pre17}, and similar effects are expected to occur in quantum plasmas.

In the following we concentrate on two-temperature plasmas, i.e., cases of relaxation where the established electron and ion temperatures differ initially, and they will equilibrate and approach one another on a picosecond time scale~\cite{Dharma-wardana_1998,Dharma-wardana_pre_2001,Gericke_pre_02b,Rethfeld_2004}. There will be a redistribution of kinetic and potential energy between electrons and ions due to (binary) collisions and also via exchange of energy between collective degrees of freedom like plasmons, ion acoustic modes, or phonons~\cite{Gericke_2005,vorberger_pre_10}. It is prudent to keep in mind that, even though it is assumed to have two established temperatures in a workable model, the temperature equilibration between electrons and ions and the relaxation of the ionic degrees of freedom towards a Maxwell distribution may not be separated in time but take place simultaneously~\cite{Waldecker_prx_2016,Klett_prb_2018,Held_2025}. Also, if the initial and final temperatures differ by a considerable amount, the ionization balance will change according to the temperature evolution and a coupling of temperature equilibration and chemical equilibration takes place, see Sec.~\ref{ss:chem-eq}~\cite{ohde_pop_95,Grubert_2005}.

The energy transfer, usually described within simple or advanced two-temperature models~\cite{Kaganov1957RelaxationLattice,Anisimov1974,Waldecker_prx_2016}, is given by the energy transfer rate $Z_{ei}$ or alternatively by the electron-ion coupling rate $G_{ei}=Z_{ei}/(T_e-T_i)$. The transferred energy is converted into a temperature change via the heat capacities of electrons and ions $C_a$
\begin{align}
    C_{a}(t)\frac{dT_a}{dt}=\mp Z_{ei}(t)\;,
\end{align}
with $a=\{e,i\}$ and $\mp$ is for the electrons and ions, respectively. There are several challenges  inherent in this way of the description of the relaxation towards a common equilibrium temperature. In particular, this approach assumes that both, electron and ion momentum distributions are already in equilibrium.  Nevertheless, the simplicity of the two-temperature model and the ability to describe the relaxation in terms of equilibrium quantities makes it valuable and useful.

In general, it is not possible to strictly separate the internal energy into electronic and ionic parts which makes the definition and calculation of accurate heat capacities difficult~\cite{Dharma-wardana_1998, Gericke_2005,vorberger_pre_10}. This is also a problem occurring in hydrodynamic simulations of laser heating and shock compression where just such two-temperature states are common.
However, the general idea behind the two-temperature model is that the coupling between electrons and ions exists (in order to facilitate energy exchange) but is not so strong as to immediately and without delay equilibrate both species. Therefore, the heat capacities in the two-temperature model should be separable into electron and ion parts with small errors only. To what extend it then remains applicable to experiments and realistic scenarios remains to be studied in each individual case.

The energy transfer rates must account for strong coupling and quantum effects, such as Pauli blocking and exchange and also take into account dynamic effects, including  screening or collective modes. They can be derived from quantum kinetic equations like the quantum Boltzmann equation or the Lenard-Balescu equation (see Secs.~\ref{ss:kin-eq:boltz} and~\ref{ss:kin-eq:lb})~\cite{Gericke_pre_02b,Vorberger_pop_2009}. In these cases, the basic kinetic equations conserve kinetic energy only, which is a serious shortcoming for strongly coupled systems in which a lot of potential energy is stored. A general total energy conserving approach is given by the method of reduced density operators, which allows to derive advanced energy transfer rates of the sum of potential and kinetic energies~\cite{vorberger_pre_10,Vorberger_aip_2012}. 

Classical molecular dynamics (MD) methods can simulate energy transfer between electrons and ions directly and also include all interactions and potential energy contributions~\cite{Dimonte_prl_2008,Murillo_prl_2008,Glosli_pre_2008,Benedict_prl_2009,Benedict_pre_2012,Benedict_pre_2017}. However, the shortcoming of classical MD is the complete absence of quantum effects during the scattering process and also the inability to describe bound electrons. These limitations maybe overcome to some extent by using effective quantum pair potentials [cf. Sec.~\ref{ss:md}] that accurately reproduce thermodynamic properties and collective modes \cite{bonitz_pop_24,bonitz_pop_26}. Presently it is not known how accurately these simulations reproduce the energy transfer in a dense quantum plasmas.
\begin{figure}
    \centering
    \includegraphics[width=0.8\linewidth]{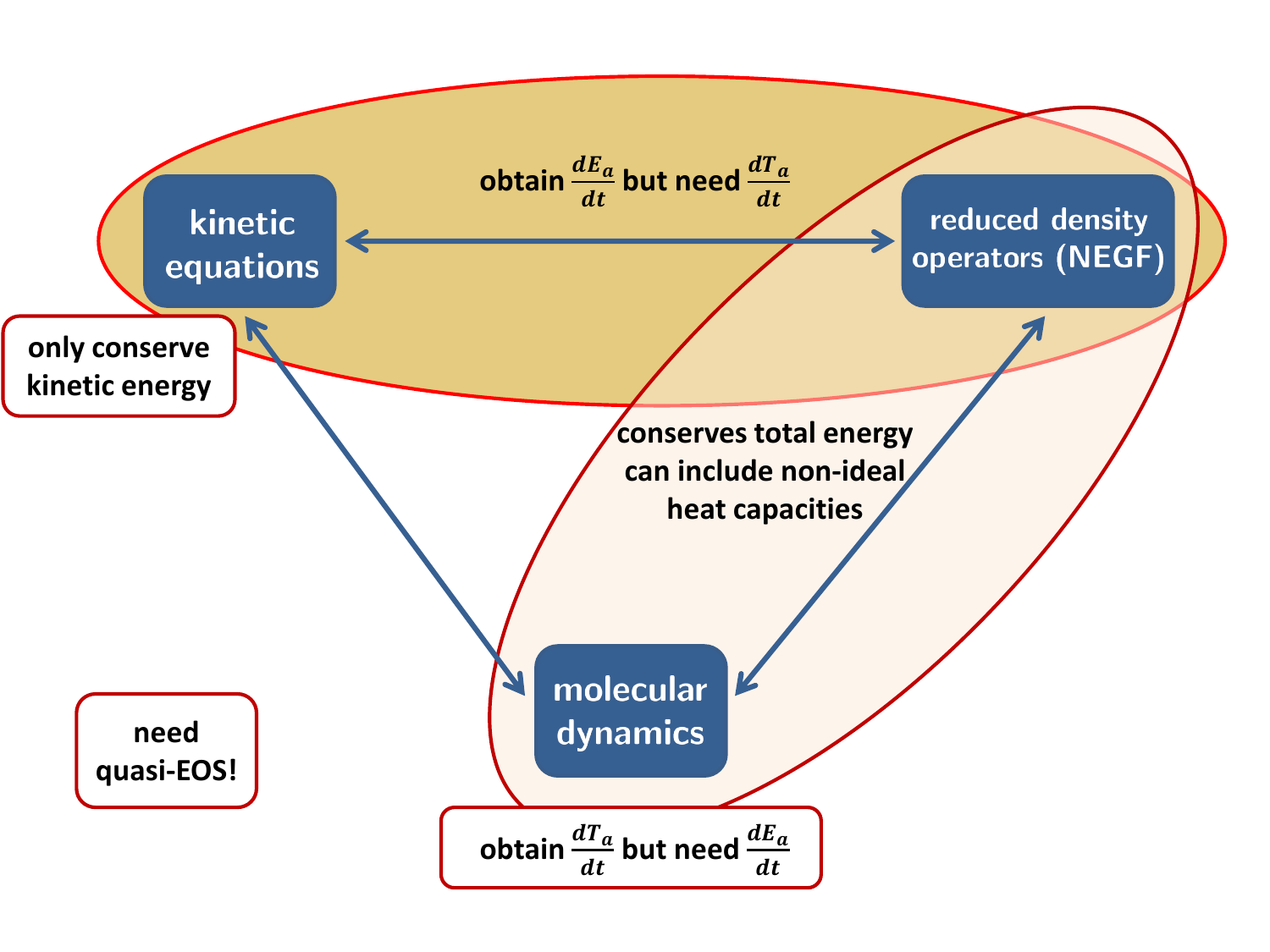}
    \caption{Methods to obtain electron-ion energy transfer rates and temperature relaxation rates and their relative advantages and disadvantages.}
    \label{fig:zei_scheme}
\end{figure}
Figure~\ref{fig:zei_scheme} illustrates how the capabilities of kinetic equations, reduced density operators and MD simulations differ and complement each other. A main problem is that the kinetic techniques obtain the energy transfer rate but the MD simulations a change of temperature over time. In each case, in order to relate the results to each other, one needs a quasi equation of state (quasi-EOS) that supplies the heat capacities.

Still, the evaluation of the available formulas for the energy transfer rates requires in many situations to choose between incorporation of strong binary collisions or collective modes. Modern DFT and TD-DFT methods however have opened up new possibilities to include correlations and quantum effects. These simulations are able to calculate the electron and ion density response functions that are input quantities for the energy transfer rates.

\subsubsection{Landau-Spitzer energy transfer rate}\label{sss:ls-rate}
In case of high temperature, low density plasmas, the assumption that the energy transfer happens mainly via small angle binary collisions of particles on hyperbolic orbits is valid. Thus, the energy transfer rate for this case, named after Landau \& Spitzer is given by~\cite{Landau_relax,Spitzer_book}
\begin{align}
    Z_{ei}^{LS}(t)=\frac{3}{2}n_ek_B\frac{T_e(t)-T_i(t)}{\tau_{ei}(t)}\,,
\end{align}
where the electron-ion relaxation time $\tau_{ei}$ depends on the masses of the particles $m_a$, their densities $n_a$, charge states $Z_a$, temperatures $T_a$, and the Coulomb logarithm $\ln L$~\cite{Gericke_pre_02b}
\begin{align}
    \tau_{ei}(t)=\frac{3m_im_e}{8\sqrt{2\pi}n_iZ_i^2e^4\ln L(t)}
    \left(
    \frac{k_BT_e(t)}{m_e}+\frac{k_BT_i(t)}{m_i}
    \right)^{3/2}\,,
\end{align}
The Coulomb logarithm is a remnant of the classical description of binary scattering without inclusion of screening and quantum effects. A reliable choice is the so-called HLS approximation~\cite{Gericke_pre_02b}
\begin{align}\label{eq:coulomb-log}
    \ln L=\frac{1}{2}\ln\left[
    1+\left(b_{\rm max}^2/b_{\rm ref}^2\right)
    \right]\,,
\end{align}
where $b_{\rm ref}$ is the reference impact parameter, $b_{\rm ref}^2=\lambdabar_e^2+\rho_{\perp}^2$, where $\lambdabar_e=\hbar/2m_ev_{th}$ is the electron thermal deBroglie wavelength, whereas $\rho_{\perp}=Z_ie^2/m_ev_{th}$ denotes the distance of closest approach in the collision with the electron thermal velocity $v_{th}^2=k_BT_e/m_e$. The maximum distance cutoff $b_{\rm max}^2=\lambda_{De}^2+a_i^2$ is given by the Debye length $\lambda_{De}^2=k_BT_e/4\pi e^2n_e$ and the ion sphere radius $a_i=(3/4\pi n_i)^{1/3}$.

The use of ad-hoc cutoff parameters in the description of the collision processes contributing to the energy and temperature relaxation does not work well for applications at stronger coupling, lower temperature, and higher densities, in particular when quantum effects become important. Therefore, more advanced models have been developed.

\subsubsection{T-matrix energy transfer rate}
An adequate description of the quantum mechanical scattering process between electrons and ions is possible using the quantum Boltzmann equation, see Sec.~\ref{ss:kin-eq:boltz}. Such a description naturally takes into account diffraction and other quantum effects during the scattering as well as the possibility of collision resulting in large scattering angles (large angle scattering, strong binary collisions)~\cite{Gericke_pre_02b}.

From the basic consideration that the change in the specific kinetic energy $\langle K\rangle$ of a species (due to energy transferred from/to the other species) is given by the temporal change of the Wigner distribution function $f$
\begin{align}
    Z_{ei}(t)=
    \frac{\partial\langle K_e\rangle}{\partial t}=\int\frac{d\textbf{p}}{(2\pi\hbar)^3}
    \frac{p^2}{2m_e}\frac{\partial f_e(\textbf{p},t)}{\partial t}\,,
\end{align}
where we have dropped the $\textbf{r}$-dependence assuming a homogeneous system, the T-matrix energy transfer rate is given by~\cite{Gericke_pre_02b}
\begin{align}
    Z_{ei}^{TM}(t)=\int\frac{d\textbf{p}}{(2\pi\hbar)^3}\frac{f_i(\textbf{p},t)}{n_i}
    \frac{n_e\Lambda_e^3}{(2\pi)^2\hbar^3m_e}\frac{k_BT_e(t)}{p}
    \int dk\; k^3 Q_{ei}^T(k,t)\left[
    k_-e^{-\frac{m_ev_-^2}{2k_BT_e(t)}}
    -k_+e^{-\frac{m_ev_+^2}{2k_BT_e(t)}}
    \right]\,,
\end{align}
with $k_{\pm}=k\pm p+m_ik_BT_e(t)/k$ and $v_{\pm}=k/m_e\pm p/m_i$. The transport cross section $Q_{ei}^T$ describes the two-particle scattering process and is connected to the differential cross section and the T-matrix, see Sec.~\ref{ss:kin-eq:boltz}. Here, due to the quantum description of the plasma that also takes into account screening self-consistently, no free parameters or ad-hoc cut-offs, such as the Coulomb logarithm (\ref{eq:coulomb-log}), Sec.~\ref{sss:ls-rate}, are required to obtain converged results. The present T-matrix result  is applicable to non-degenerate plasmas (due to the necessary approximations needed for technical reasons). Its advantage is the accurate description of strong Coulomb correlations. At the same time, this result does not account for dynamic screening and collective modes that could contribute to the energy transfer between electrons and ions. For such collective modes to appear, the electronic temperature (or the Fermi temperature) needs to be very much larger than the ion temperature~\cite{Vorberger_pop_2009}.
\subsubsection{Fermi's golden rule energy transfer rate}\label{sss:fgr}
A simple model to include the contribution of collective density modes to the energy transfer is given by Fermi's golden rule (FGR) formula~\cite{Dharma-wardana_1998,Gericke_2005}
\begin{align}
    Z_{ei}^{\rm FGR}(t)=-4\hbar\int\frac{d\textbf{p}}{(2\pi\hbar)^3}
    \int\limits_0^{\infty}\frac{d\omega}{2\pi}\;\omega
    \frac{\left|w_{ei}(p)\right|^2}
    {\left|\varepsilon_e(\textbf{p},\omega,t)\right|^2\left|\varepsilon_i(\textbf{p},\omega,t)\right|^2}
    \mbox{Im}\pi^{\rm RPA}_{e}(\textbf{p},\omega,t)\mbox{Im}\pi^{\rm RPA}_{i}(\textbf{p},\omega,t)
    \Delta n_B(\omega,t)\;.\label{eq:zei-fgr}
\end{align}
It can be obtained from the Lenard-Balescu kinetic equation, see Sec.~\ref{ss:kin-eq:lb}. The dielectric functions in RPA are given by $\varepsilon_a(\textbf{p},\omega)=1-w_{aa}(p)
\pi^{\rm RPA}_{a}(\textbf{p},\omega) $, whereas the functions $\pi^{\rm RPA}_{aa}$ are RPA polarization functions~\cite{kremp_quantum_2006}  introduced in Sec.~\ref{ss:screening}. The dielectric functions and ideal density response functions can be determined via Eq.~(\ref{eq:RPA}); they are time-dependent via the changing temperatures, and can be complemented by local field corrections to include correlation effects~\cite{vorberger_pre_10}. The difference of Bose functions is $\Delta n_B(\omega,t)=n_B(\omega,T_e(t))-n_B(\omega,T_i(t))$, with $g(\omega,T_a)=1/(\exp\{\hbar\omega/k_BT_a(t)\}-1)$, where the chemical potential of the plasmons is zero.  This is in essence a first Born approximation of the coupling of the spectrum of electronic single particle and collective excitations (plasmons) to the spectrum of ionic single particle and collective excitations (ionic plasmons) as contained in and described by the density response functions. Since the collective modes are bosons (statistically), their occupation is described by the Bose functions. The electron-ion interaction is screened by the dielectric functions on different scales of the frequency. The shortcoming of this formula for the energy transfer rate is naturally the first Born approximation for the two-particle scattering process but more so the neglect of the coupling between electronic and ionic collective degrees of freedom.
\subsubsection{Coupled modes (CM) energy transfer rate}\label{sss:coll-modes-e-transfer}
Once the coupling of the electronic and ionic density excitations in the system is taken into account, the coupled mode energy transfer rate can be derived from either kinetic equations or the reduced density operator formalism~\cite{Dharma-wardana_1998,Vorberger_pop_2009,vorberger_pre_10}
\begin{align}
    Z_{ei}^{CM}(t)=-4\hbar\int\frac{d\textbf{p}}{(2\pi\hbar)^3}
    \int\limits_0^{\infty}\frac{d\omega}{2\pi}\;\omega
    \frac{\mbox{Im}\varepsilon_e(p,\omega,t)
    \mbox{Im}\varepsilon_i(p,\omega,t)}
    {\left|\varepsilon(p,\omega,t)\right|^2}
    \Delta n_B(\omega,t)\;.\label{eq:zei-cm}
\end{align}
The form is similar to the FGR rate, Sec.~\ref{sss:fgr}, however, the denominator now features the total dielectric function $\varepsilon=1-\sum_a w_{aa} \pi^{\rm RPA}_{a}  $ such that the electrons and the electronic temperature influence the ionic collective modes. The first consequence of this is the screening of the ionic plasmon into the ion acoustic mode, as it is the physical reality in a realistic two-component system. In addition, depending on the electron temperature (that is the effective electron temperature that might be determined by the Fermi temperature in the partially or fully degenerate case), the ion acoustic mode might not occur and thus the energy transfer rate will be strongly reduced because energy transfer channels are closed due to absence of modes~\cite{Vorberger_pop_2009,Vorberger_hedp_2014}. As before, strong coupling within the subsystems might be included via electronic or ionic LFCs~\cite{Vorberger_prl_2012,Dornheim_PRL_2020_ESA}. The interspecies coupling between electrons and ions however remains described on the level of a first Born approximation.

The ion acoustic modes are the fluid or plasma equivalent of phonons. In this way, the CM formula shares physical and mathematical ideas and concepts with the electron-phonon energy transfer rates used in solid states physics. First-principles input for the response functions is discussed in Sec.~\ref{ss:lr-tddft}: the electronic response can be obtained from LR-TDDFT and the ionic response from DFT-MD simulations; Eqs.~\eqref{eq:zei-fgr} and \eqref{eq:zei-cm} are where these inputs enter.
\subsubsection{Electron-phonon energy transfer rate}\label{sss:e-ph-rate}
As there are many experiments on WDM starting from metals and semiconductors in the solid state while heating the electrons massively, one frequently encounters energy transfers from hot electrons to the cold or warm lattice of a solid. The relevant kinetic equation in this case is the electron-phonon Boltzmann equation that, from the start, assumes stable phonon quasi-particles~\cite{grimvall_1981,Allen1987TheoryMetals,giustino_rmp_2017,lin_prb_2008,Smirnov2020CopperCalculations,medvedev_prb_2020,Akhmetov_2023}
\begin{align}
    Z_{e-ph}(t)=2\pi\int d\epsilon d\omega\; \omega S\left[\epsilon,\omega,T_e(t),T_{ph}(t)\right]
    \alpha^2F(\epsilon,\epsilon+\omega,\omega,t)\,.
\end{align}
Here, the statistical factor is given by 
\begin{align}
S[\epsilon,\omega,T_e(t),T_{ph}(t)]=\left[f(\epsilon,T_e(t))-f(\epsilon+\omega,T_e(t))\right]\left[n_B(\omega,T_{ph}(t))-n_B(\omega,T_e(t))\right]\,,    
\end{align}
with the Fermi functions $f$ featuring the band energies $\epsilon$ and the Bose functions $n_B$ with the phonon energy $\omega$ as arguments. Phonon and band energies obey energy conservation such that $\hbar\omega_q=\epsilon_{k+q}-\epsilon_k$. The actual scattering process between electrons and phonons is contained in the Eliashberg function
\begin{align}
    \alpha^2F(\epsilon,\epsilon',\omega)=2\sum_{k,q,\nu n m}\left|g_{k,q}^{\nu n m}\right|^2
    \delta(\omega-\omega_{q,\nu})\delta(\epsilon-\epsilon_k)\delta(\epsilon'-\epsilon_{k+q})\,,
\end{align}
that contains the electron-phonon matrix element $g_{k,q}^{\nu nm}$. The sum runs over the band structures of electrons and phonons as encoded in the band indices $n, m$ and $\nu$. The electron-phonon matrix elements can be obtained using standard density functional perturbation theory~\cite{Zhang2022EnergyMetals,Akhmetov_2023,Verstraete2025}, combined with Wannier interpolation for dense Brillouin-zone sampling~\cite{ponce_cpc_2016,giustino_rmp_2017}. Such a formulation postulates stable, harmonic phonons, i.e., an ideal gas of phonons. Thus, coupling between phonons, anharmonic effects, a distortion of the lattice symmetry or even melting is not considered and cannot be described. This breakdown is directly visible in the measurement shown in Fig.~\ref{fig:Griffin2026}: before melting, the data are well described by a constant coupling $g_{ei}$, whereas a sharp jump appears immediately after melting. Moreover, strong electronic excitation modifies the interatomic forces of the lattice itself, leading, e.g., to phonon hardening~\cite{recoules_prl_2006,Descamps_Science_Advances}, large changes of the elastic constants~\cite{choping_mrsadv_2024}, and hot-electron-mediated ion diffusion~\cite{lee_nanolett_2019}, cf. Sec.~\ref{ss:lr-tddft}. The assumption of thermal phonon distributions in the statistical factor $S$ can also fail: for example, a carrier-specific hot-phonon bottleneck was observed in a hybrid perovskite~\cite{verkamp_jacs_2021}, and nonthermal phonon populations in laser-excited metals were discussed in Refs.~\cite{Waldecker_prx_2016,Klett_prb_2018,Held_2025}.
\subsubsection{Methods relying on numerical simulations}
As mentioned before, classical MD can simulate the energy transfer in high temperature classical plasmas as electrons and ions are treated on the same footing~\cite{Dimonte_prl_2008,Murillo_prl_2008,Glosli_pre_2008,Benedict_prl_2009,Benedict_pre_2012,Benedict_pre_2017}. Modern codes like lammps~\cite{LAMMPS} offer parallelization and efficiency to simulate millions of particles. The only difficulty lies in the proper choice of the interaction potentials to not artificially influence the electron-ion dynamics. 

DFT-MD calculates the electron-ion interaction self-consistently in every MD step but invokes the Born-Oppenheimer approximation to decouple electronic and ionic degrees of freedom. Therefore, it cannot be directly used to calculate the energy transfer and relaxation, even though it can provide structural and thermodynamic data for steady two-temperature systems, i.e., for system with different electron and ion temperatures. From such a DFT-MD run, one can extract friction coefficients between electrons and ions that then can be related to energy transfer rates~\cite{Daligault_PRE_2007,Simoni_PRL_2019,Daligault_PRE_2019,Simoni_pre_2020,Lavrinenko_cpp_2024}.

Ehrenfest dynamics using RT-TDDFT and classical ions goes beyond Born–Oppenheimer and allows transfers of energy between electrons and ions directly, see Sec.~\ref{ss:other-sims}. Sec.~\ref{ss:rt-tddft} covers RT-TDDFT in more detail. RT-TDDFT may also be coupled to a two-temperature model~\cite{lee_multiscale_2020}. However, standard mean-field Ehrenfest dynamics does not obey detailed balance, so it does not reach $T_e=T_i$~\cite{Parandekar_2006} but it can be extended to do so~\cite{Nijjar_2019}.
\subsection{Hydrodynamic relaxation. Density and temperature equilibration. Shocks}\label{ss:density-eq}
On macroscopic length scales $L$, the relaxation of density, momentum, and energy perturbations is described by the hydrodynamic equations~\cite{boon1991, balucani1995book}. For example, momentum and temperature relaxation are determined by the kinematic viscosity $\nu$ and thermal diffusivity $D_\text{T}$. The relevant time scales are $L^2/\nu$ and $L^2/D_\text{T}$, respectively. Sound waves propagate at the sound speed and are damped on a time scale $L^2/\Gamma_\text{s}$, where $\Gamma_\text{s}$ is the sound attenuation coefficient. The latter is determined by the viscosity and thermal diffusivity. Experimentally, these time scales can be probed using x-ray Thomson scattering, see Table~\ref{tab:xray-diagnostics}. The relevant quantity is the ion dynamic structure factor. Considering that typical values for $D_\text{T}$ and $\nu$ are $\mathcal O(10^{-1}\,\omega_\text{pi}a_i^2)$ in dense plasmas~\cite{daligault2006prl, daligault2014pre, kaehlert2020prr}, this translates into time scales $\sim 10\,\omega_\text{pi}^{-1} (L/a_i)^2$. Using $L/a_i\sim 10$ as a lower limit for the hydrodynamic description to apply, one finds that hydrodynamic time scales are in the ps range (meV energies) or above.

Application of hydrodynamic simulations to dense plasmas include the study of shock waves, e.g. \cite{Ryutovl_2019, graziani_cpp_21} and  various instabilities. Of particular recent interest is the modeling of more complex scenarios, such as inertial confinement fusion implosions~\cite{atzeni2004,castor2004,clark2019pop}, which requires ordinary fluid hydrodynamics to be complemented by additional physics modules, e.g., for laser absorption or radiation transport. For radiation hydrodynamics simulations a number of codes have been developed, including FLASH \cite{fryxell2000,schurtz2000} and HYDRA \cite{marinak2001}. Radiation hydrodynamics simulations 
played an essential role in improving the target design for experiments at the National Ignition Facility~\cite{marinak2024pop} leading, ultimately, to the recent successful ignition campaigns. At the same time, the accuracy and predictive capability of the current radiation hydrodynamic codes are difficult to assess when applied to dense quantum plasmas. Here the accuracy sensitively depends on the available input for equation of state, transport and opacity data. Further, during the initial compression phase the plasma is strongly correlated (in particular the ionic component) and the electrons are partially quantum degenerate. Therefore,  extensions of classical hydrodynamics to quantum hydrodynamics are currently actively developed, which attempt to include quantum effects of the electrons into a hydrodynamic description. These attempts are discussed in some detail in Secs.~\ref{ss:qhd}, \ref{ss:mqhd}, and \ref{ss:qhd-outlook}.

\subsection{Summary: Collective properties, length scales and coarse graining}\label{ss:coarse-graining}
In the sections above we considered different relaxation processes and their relevant time scales. We conclude by summarizing common features of the relaxation. Processes on the shortest time scales, typically, proceed on small length scales involving a limited number of particles. For the dynamics of correlations, cf. Sec.~\ref{ss:corr-eq}, this scale is given by the correlation length $l_{\rm cor}$ which, in a weakly coupled plasma, is typically the screening length $l_{\rm scr}$. On the other hand, the momentum equilibration time scale [Sec.~\ref{ss:momentum-eq}] is related to processes on length scales of the order of the mean free path, $\lambda_{\rm mf}$. Hydrodynamic processes leading to the establishment of a uniform density and temperature profile extend over much larger length scales [cf. Sec.~\ref{ss:density-eq}] that are determined by the external excitation but also intrinsic length scales such as characteristic wave lengths of collective excitations or the width of shock waves. Thus, for a theoretical description or experimental diagnostics of these processes dedicated methods are required that not only provide the needed temporal resolution but also the resolution of the relevant length scales. So to resolve correlation effects, such as the pair distributiuon function, $g(r)$, a resolution of the mean interparticle distance (or $l_{\rm cor}$) is required for which the most advanced methods are needed. On the other hand, methods that are sensitive to momentum relaxation -- such as kinetic equations -- need to resolve only substantially larger scales on the order of $\lambda_{\rm mf}$, but not pair correlations. This corresponds to a spatial averaging over the smallest scales or ``coarse graining'' procedure. Finally, when only hydrodynamic processes, such as diffusion, heat conductivity or shock waves are of interest, a further spatial and temporal averaging (and coarse graining) of the models is done leading to a hydrodynamic description that is associated with a loss of momentum resolution.
We will return to the issue of resolution of spatial and time scales at the end of this review, in Sec.~\ref{ss:q-sim-t-scales} and, in particular, in  Fig.~\ref{fig:methods-noneq-quant}.

\section{Time-resolved experiments in dense quantum plasmas}\label{s:experiments} 

\subsection{Generation and probing of transient dense plasmas}\label{ss:exp-generation}

The relaxation processes discussed in Sec.~\ref{ss:time-scales}ff. become experimentally accessible only if a dense plasma is generated, excited, or disturbed on a time scale comparable to, or shorter than, the microscopic relaxation and hydrodynamic expansion times. In the warm dense matter (WDM) regime this generally requires rapid deposition of a large energy density into initially condensed matter. High-power lasers are therefore the most common drivers for transient dense plasmas, although complementary approaches based on pulsed power, ion beams, gas guns, or dynamic compression in diamond anvil cells exist \cite{Kraus2026,vorberger_wdm_26}. In the present context we concentrate on laser-driven states for which a controlled pump--probe delay can be used to reconstruct the subsequent evolution, and we focus on probing these with femtosecond x-ray methods provided by modern x-ray Free Electron Laser facilities (XFELs)~\cite{tschentscher_photon_2017, Zastrau_2021}.

Considering excitations into a non-equilibrium state, three laser types are particularly relevant at XFELs~\cite{Kraus2026}. First, the XFEL pulse itself can act as the pump~\cite{zastrau2008bremsstrahlung, vinko2012creation, zastrau_resolving_2014}. The pulse duration of XFELs is typically in the range of 25-50~fs~\cite{tschentscher2023investigating}, and even hard x-ray terawatt attosecond pulses are now routinely generated~\cite{yan2024terawatt}. Absorption of such a monochromatic, short x-ray pulse deposits energy volumetrically into quasi-monochromatic photo electrons on timescales well before significant electron-ion equilibration or hydrodynamic expansion occurs. This produces an approximately isochoric state in which the electronic system is strongly excited while the ions initially remain comparatively cold. Given the controlled conditions of the initial energy deposition, the subsequent electron-electron, ion, and hydrodynamic cascades, as well as radiation transport~\cite{preston2017measurements}, can be studied with great precision~\cite{medvedev2011short, van2018clocking}. 

Femtosecond to picosecond optical lasers deposit energy through laser--matter interaction and energetic electrons. These experiments can generate highly non-equilibrium solid-density plasmas~\cite{Huang2026} with strong gradients in temperature and ionization~\cite{zastrau2010temperature} and, in suitable geometries, can also launch converging compression waves~\cite{LasoGarcia2024}. These plasmas are intrinsically far from equilibrium, but the dominant physics of relativistic particle acceleration and strong-field effects lies outside the present focus. 

In the context of high-pressure research, diamond-anvil-cell experiments~\cite{husband2026using} predominantly address equilibrium or metastable material properties and are not discussed in detail here, although pulsed laser heating and dynamic compression in diamond anvil cells can access transient states. Nanosecond high-energy lasers however produce shock or ramp compression~\cite{vorberger_wdm_26} and thereby access the high-density, relatively low-temperature part of the WDM regime. In this case, the material behind a well-established shock is approximately in local thermodynamic equilibrium, whereas the shock front and effects across interfaces remain dynamical processes.

The experimental challenge is that these states are simultaneously dense, small, and short lived. Optical probes are often restricted to surfaces or optical skin depths, while laser-generated x-ray backlighters typically trade temporal, spatial, or spectral resolution against photon number~\cite{redmer_glenzer_2009}. For condensed matter at lower excitation densities, table-top probes such as femtosecond spectroscopic ellipsometry~\cite{richter_njp_2020,herrfurth_prr_2021} and high-harmonic-based XUV transient absorption~\cite{verkamp_jacs_2021} complement XFEL probes; for a recent roadmap, see Ref.~\cite{lloydhughes_jpcm_2021}. XFELs combine hard x-ray penetration with femtosecond pulse duration, high spectral brightness, tunable photon energy, and a high degree of transverse coherence~\cite{Kraus2026,Zastrau_2021}. This permits both spectroscopic measurements of electronic and ionic correlations and imaging measurements of transient density structures. In pump--probe experiments, the XFEL pulse provides a snapshot at a well-defined delay after the drive pulse; repeating the experiment for different delays reconstructs the evolution from the initially excited state towards equilibration.

Femtosecond-excited systems are intrinsically driven out of equilibrium, since the excitation time can be shorter than the characteristic electron--ion equilibration time and, for sufficiently short and intense excitation, may even approach the timescale of electron--electron thermalization. On the other end of the spectrum, experiments performed at high density under quasi-static compression, such as in diamond-anvil cells (DACs), can generally be considered to probe systems close to thermodynamic equilibrium. Shock-compressed matter is more subtle. In a shock wave, the directed kinetic energy of the material is dissipated predominantly through the ion motion, while the electrons follow along. 

Nevertheless, the shock front itself constitutes a strong spatial discontinuity, across which density, pressure, temperature, and specific volume change over a very short distance and timescale. The microscopic processes by which a real material accommodates these steep gradients therefore represent a non-equilibrium problem, even when the material sufficiently far upstream and downstream of the shock front can be described by LTE.

Additional departures from equilibrium can arise from the experimental method used to generate the high-energy-density state. In laser-driven shock experiments, disturbances may precede the main shock. These include radiative preheating by electromagnetic radiation emitted from the hot ablation plasma, as well as preheating by suprathermal electrons generated during the laser--matter interaction. The characteristic energy of such electrons depends strongly on the laser intensity and wavelength through $I\lambda^2$, providing one motivation for lasers operating at ultraviolet wavelengths. Elastic and plastic precursor waves, material inhomogeneities, and other wave interactions can provide additional sources of spatial and temporal non-equilibrium.

Even in an initially homogeneous medium, the shock front itself represents a strongly inhomogeneous region~\cite{Laso_Garcia_2026}. Additional non-equilibrium effects arise at material interfaces and obstacles, where systems with different equations of state and transport properties are brought into contact. Heat and particle transport across such interfaces need not be sufficiently rapid to establish global thermodynamic equilibrium, even when each material is locally equilibrated.

Allen et al.~\cite{Allen_2025}, for example, measured the interfacial thermal resistance in high-energy-density matter. Their experiment provides an example of a non-equilibrium phenomenon that persists even though the plasma on either side of the interface locally equilibrates on much shorter timescales. In this case, the relevant non-equilibrium is not a two-temperature state with $T_e \neq T_i$, but a spatial thermal non-equilibrium between two materials that can individually be treated as locally equilibrated. A finite temperature discontinuity can therefore persist across an interface despite rapid microscopic equilibration within either material.

Another class of examples is provided by wire compression initiated by femtosecond-laser-driven plasmas~\cite{LasoGarcia2024,Huang2026}. In these experiments, rapid surface ablation launches cylindrically converging compression waves, producing transient states of high pressure and temperature near the wire axis. The compression and subsequent evolution occur on timescales that can be shorter than those required to establish global thermal and hydrodynamic equilibrium. Thus, although microscopic collision times may be short and local equilibration may be established, the system as a whole remains strongly spatially and temporally non-equilibrium during the compression.

\subsection{XFEL facilities for high-energy-density experiments}\label{ss:exp-facilities}

Many XFEL facilities provide optical pump--x-ray probe capabilities, but only three experiment stations at hard XFELs with optical drivers energetic enough to generate bulk high-energy-density states exist to-date: the Matter in Extreme Conditions (MEC) instrument at LCLS~\cite{nagler2015matter}, the high-power-laser platforms at SACLA~\cite{yabuuchi2019experimental, inubushi2020development}, and the HED--HiBEF instrument at European XFEL~\cite{Zastrau_2021}. Table~\ref{tab:xfel-hed-facilities} lists the relevant laser classes.

\begin{table}[ht]
    \centering
    \small
    \begin{tabular}{p{2.6cm}|p{4cm}|p{4cm}}
        \hline
        \textbf{Facility} & \textbf{short-pulse driver} & \textbf{long-pulse driver} \\
        \hline\hline
        LCLS / MEC~\cite{nagler2015matter} &
        SPL, 800~nm, 40~fs, up to 1~J on target, multi-TW class &
        LPL, 527~nm ($2\omega$), 5--35~ns, up to 100~J on target
        for a 10~ns pulse, pulse shaping \\
        \hline
        SACLA &
        Ti:Sa, 800~nm, 25~fs, up to 12.5~J per beam,
        500~TW, 1~Hz~\cite{yabuuchi2019experimental} &
        HERMES, 532~nm ($2\omega$), 5~ns, ${\sim}15$~J on target,
        flat-top beam shaping~\cite{inubushi2020development} \\
        \hline
        European XFEL / HED--HiBEF~\cite{Zastrau_2021} &
        ReLaX~\cite{garcia2021relax}, Ti:Sa, ${\sim}800$~nm,
        25--30~fs, up to 10~J on target, 5~Hz,
        optional plasma mirror &
        DiPOLE-100X, 515~nm ($2\omega$), 10~ns,
        up to 45~J on target, pulse shaping, 1--10~Hz \\
        \hline
    \end{tabular}
    \caption{Current hard-XFEL facilities with high-energy-density optical drivers.}
    \label{tab:xfel-hed-facilities}
\end{table}

LCLS was the first hard XFEL to establish a dedicated high-energy-density user programme in 2012, the large laser drivers at SACLA and European XFEL gradually became available to user experiments between 2018-2024. 

At European XFEL, the HED scientific instrument, complemented by the HiBEF user consortium, combines hard x rays with the ReLaX high-intensity short-pulse laser, the DiPOLE-100X nanosecond laser, diamond-anvil-cell platforms, and a broad suite of scattering, spectroscopy, and imaging diagnostics~\cite{Zastrau_2021}. The high pulse rate of the European XFEL and the repetition-rated DiPOLE architecture are particularly attractive for measurements in which the signal from many nominally equivalent pump--probe events can be accumulated. 

Typical pressures achieved by the nanosecond-class lasers at these XFELs are in the range of 300-400~GPa~\cite{morard2024structural}, comparable to the pressures found in the Earth's core. Higher pressures can be achieved but suffer from gradients in small compressed regions and pre-heating due to suprathermal electrons caused by high laser intensities.

The next generation of HED instruments is aimed at substantially increasing the optical driver energy while retaining the XFEL probe. Planned developments include the MEC upgrade at LCLS and, in China, the SHINE facility, while concepts at European XFEL envisage kilojoule-class nanosecond compression together with hundred-joule-class ultrashort-pulse drivers \cite{Kraus2026,vorberger_wdm_26, sinn2026}. Such upgrades are important not only because they extend the maximum pressure and temperature, but also because larger and longer-lived samples reduce gradients and permit more precise measurements of dense-plasma properties.

\subsection{Time-resolved x-ray diagnostics and representative experiments}\label{ss:exp-diagnostics}

\begin{table*}[t]
    \centering
    \small    
    \begin{tabular}{p{3cm}|p{3cm}|p{2.3cm}|p{4cm}}
        \hline
        \textbf{Method} &
        \textbf{Observable} &
        \textbf{Characteristic scale} &
        \textbf{Accessible quantities} \\
        \hline 
        \hline

        x-ray diffraction / wide-angle x-ray scattering
        (XRD/WAXS) &
        Atomic correlations &
        \AA ngstrom &
        Phase, lattice structure, density, strain, melting,
        liquid structure \\

        \hline
        Small-angle x-ray scattering
        (SAXS) &
        Density correlations &
        nm to 100~nm &
        laser-ablation, interfaces, voids,
        shock-front structure \\

        \hline
        X-ray phase-contrast imaging, Talbot imaging (XPCI) &
        Absorption / phase gradients &
        sub-$\mu$m to $\mu$m &
        Areal density, density gradients, shocks,
        interfaces, refractive index \\
        \hline
        eV x-ray Thomson x-ray scattering
        (XRTS/IXS) &
        Electron dynamic structure factor $S_{ee}(q,\omega)$ &
        \AA ngstrom, $q$-resolved &
        Electron temperature ($T_e$),
        electron density $n_e$, ionization, screening,
        Compton feature, Plasmons\\

                \hline
        meV x-ray inelastic x-ray scattering
        (hr-IXS) &
        Ion dynamic structure factor $S_{ii}(q,\omega)$ &
        \AA ngstrom, $q$-resolved &
        Ion temperature ($T_i$),
        sound speed, viscosity,
        phonons, ion acoustic modes \\

        \hline
        X-ray emission spectroscopy
        (XES) &
        Bound-state emission &
        Ion-state specific &
        electronic configuration,
        spin state \\

        \hline
        Resonant inelastic x-ray scattering
        (RIXS) &
        Resonant electronic excitations &
        \AA ngstrom, element and $q$ specific &
        Electronic structure, excitations,
        temperature \\

        \hline
    \end{tabular}
    \caption{Overview of time-resolved x-ray diagnostics for dense quantum
    plasmas. }
        \label{tab:xray-diagnostics}
\end{table*}

Spectrally resolved x-ray scattering and spectroscopy probe electronic and ionic energy distributions, charge states, and correlations, whereas x-ray diffraction (wide- and small angle) and coherent imaging probe atomic structure and density variations from the \AA ngstrom to the micrometre scale~\cite{Kraus2026,vorberger_wdm_26}. 

Material structure on atomic length scales is accessed by x-ray diffraction (XRD). An XFEL pulse is shorter than a phonon period and records a stand-still diffraction pattern with sufficient dynamic range to determine transient lattice structures, melting, phase transitions, and liquid short-range order~\cite{Kraus2026}. However, these states are typically in local-thermal equilibrium. 

At larger length scales, small-angle x-ray scattering (SAXS) and phase-contrast imaging (PCI) probe density gradients, interfaces, voids, shock fronts, and emerging hydrodynamic structures. SAXS is sensitive to nanometre-scale density variations~\cite{Huang2026}, whereas magnified PCI and Talbot imaging extend the range towards sub-micrometre and micrometre structures~\cite{Laso_Garcia_2026}. These structures can occur on matter-vacuum interfaces, or on interfaces between different materials inside dense matter~\cite{Allen_2025}.

X-ray Thomson scattering (XRTS) measures the electronic dynamic structure factor $S_{ee}(q,\omega)$ and can provide information on density, temperature, ionization, screening, and collective excitations~\cite{Fletcher2015,vorberger_wdm_26}, cf. Fig.~\ref{fig:plasmon_Al}. The measured spectrum contains bound--free and elastic (ion-feature) contributions in addition to the free-electron part; attributing the inelastic signal to free electrons relies on the Chihara decomposition~\cite{Chihara_1987,chihara_jpcm_2000}, i.e., on the chemical picture discussed in Sec.~\ref{ss:parameters}. RT-TDDFT allows one to compute the full dynamic structure factor without this decomposition~\cite{baczewski_prl_16}, cf. Sec.~\ref{ss:rt-tddft}. In equilibrium, detailed balance provides a direct temperature diagnostic. Out of equilibrium, however, a single temperature may not be well defined~\cite{Vorberger_PLA_2024} and XRTS can test the assumptions underlying equilibrium interpretations. In this case, the measured signal is determined directly by the correlation function $\chi^<$ rather than by $\mathrm{Im}\,\chi$ via the fluctuation--dissipation theorem~\cite{gericke_prl11,CHAPMAN2012175}, see Sec.~\ref{ss:qfa}.

In the non-collective, large-$q$ regime, XRTS accesses the Compton profile, whose Doppler broadening directly reflects the electron momentum distribution. In degenerate matter its width is governed predominantly by the Fermi momentum and hence the electron density, whereas in the non-degenerate limit it is determined primarily by the electron temperature, providing a sensitive probe across the transition from quantum-degenerate to classical plasma conditions~\cite{redmer_glenzer_2009}.

\begin{figure}
    \centering
    \includegraphics[width=0.9\linewidth]{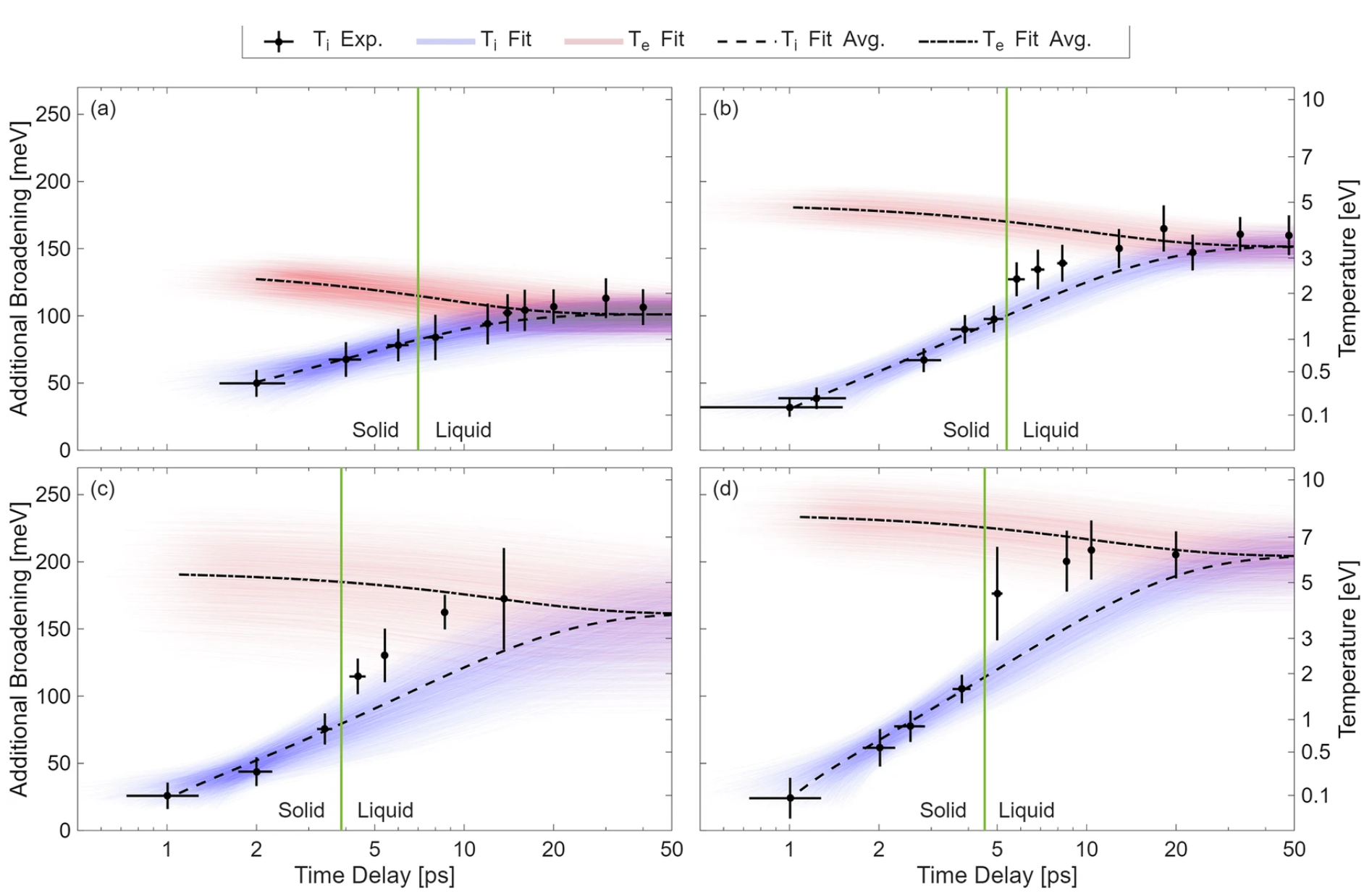}
    \caption{Electron-ion equilibration in super-heated gold~\cite{Griffin2026}. Panels \textbf{(a)}--\textbf{(d)} correspond to laser fluences of
$1.0 \pm 0.25~\mathrm{J/cm^2}$,
$1.9 \pm 0.5~\mathrm{J/cm^2}$,
$2.0 \pm 0.5~\mathrm{J/cm^2}$, and
$4.9 \pm 0.5~\mathrm{J/cm^2}$, respectively. The red and blue bands represent the posterior distributions for the
electron and ion temperatures, respectively.
Before melting, indicated by the vertical green line in each panel, the
temperature profiles are well described by a constant $g_{ei}$.
In all but the lowest laser-fluence case (a), the experimental broadening signal exhibits
a sharp jump immediately after melting, and the associated temperatures
deviate from the extrapolation of the solid-regime fit.}
    \label{fig:Griffin2026}
\end{figure}

Fletcher~\textit{et al.}~\cite{Fletcher2022} reported a picosecond-resolved collective and non-collective XRTS measurement of electron--ion temperature relaxation in warm dense hydrogen. The system was driven into a two-temperature state and probed at different pump--probe delays, allowing the relaxation of the electronic and ionic subsystems to be followed experimentally. Such measurements directly address the process discussed in Sec.~\ref{ss:temp-eq} and provide benchmarks for models of electron--ion energy transfer in a partially degenerate, strongly interacting plasma. At still higher spectral resolution, recent inelastic x-ray scattering measurements on laser-heated gold resolved the Doppler broadening caused by ionic motion and reconstructed the ion-temperature evolution from before the optical pump to tens of picoseconds afterwards~\cite{Griffin2026}. The resulting equilibration curve constrains the electron--ion coupling without inferring the ion temperature indirectly from structural observables as shown in Fig~\ref{fig:Griffin2026}. In the solid phase, this coupling corresponds to the electron--phonon energy transfer of Sec.~\ref{sss:e-ph-rate}, whose assumption of stable phonons breaks down upon melting. These experiments illustrate how increasing spectral resolution can turn the XFEL probe from a snapshot diagnostic into a quantitative measurement of a relaxation rate.

The electronic response of warm dense aluminium was recently probed by momentum-resolved collective XRTS, providing the first measurement of the plasmon dispersion in laser-shock-compressed matter and showing that the disordered ionic structure significantly modifies the electronic response compared with uniform-electron-gas predictions~\cite{bespalov2026experimentalevidencebreakdownuniformelectrongas}. These data are compared with LR-TDDFT and QHD predictions in Fig.~\ref{fig:plasmon_Al}, see Sec.~\ref{ss:plasma_oscillations}.

Time-resolved emission spectroscopy provide complementary access to electronic structure, charge-state kinetics, and spin dynamics. This is particularly important for the chemical equilibration discussed in Sec.~\ref{ss:chem-eq}: after rapid heating, the electronic temperature, the ionization balance, and the atomic level populations need not evolve synchronously. In Fe-bearing systems, a pressure-dependent spin transition is traceable via the detailed shape of the K$\beta$ emission line~\cite{kaa2022structural}. Resonant absorption imaging and x-ray emission spectroscopy can be achieved by tuning the XFEL to the K-L transition energy of a particular highly charged ion. By scanning the pump--probe delay, the temporal evolution of a specific charge-state population in dense Cu on the sub-picosecond was measured~\cite{Huang2026}. Further resonant methods include RIXS~\cite{rixs_RevModPhys.83.705}.

One powerful technique that is well-established at synchrotron facilities is x-ray absorption spectroscopy (XAS) with its subbranches XANES and EXAFS. It can determine the shape of the absorption edge and the local structure, is element specific and measures the ionization/electronic structure, local coordination, disorder, and temperature. However, the narrow spectrum of an XFEL is particularly unsuited to this broadband method.

\subsection{From dense-plasma experiments towards inertial fusion}\label{ss:exp-fusion}

In their early stages, all current inertial-fusion concepts pass through dense, partially degenerate plasma conditions~\cite{Kraus2026,vorberger_wdm_26}. The ablator and fuel are first compressed through the low-temperature part of the warm-dense-matter regime and subsequently towards much higher pressures before ignition. However, even the most powerful present XFEL driver lasers are too weak to reproduce a fusion implosion. Their role is instead to isolate individual pieces of the dense-plasma physics and measure them with substantially higher spatial, temporal, or spectral resolution than is usually available in full-scale implosion facilities~\cite{zylstra2022}. Examples include electron--ion equilibration, transient ionization, shock formation, phase transitions, opacity and transport, and the early evolution of density perturbations. 

Increasing the drive-laser energy at XFEL facilities would substantially broaden the range of conditions over which the properties and dynamics of matter can be experimentally tested. Kilojoule-class nanosecond drivers would generate larger, more homogeneous samples at higher pressures and for longer hydrodynamic times, while hundred-joule-class and eventually kilojoule-class short-pulse systems would extend access to alternative compression and particle-driven concepts~\cite{sinn2026}. In the longer term, the exceptionally high spectral brightness of an XFEL may also enable active probing of highly compressed targets in regimes where conventional laser-produced backlighters are limited by photon statistics, spatial resolution, or plasma self-emission. 

Until 2031, European XFEL will establish a dedicated research instrument for inertial-fusion-energy and high-energy-density physics. It will exploit
hard x-ray pulses over $5$--$30$~keV and combine them with two substantially more energetic optical laser drivers. The initial long-pulse system is
designed to deliver ${\sim}1$~kJ at the second or third harmonic with freely shaped $1$--$30$~ns pulses and a peak power of ${\sim}0.3$~TW,
with a later upgrade path towards ${\sim}5$~kJ, while the short-pulse system targets ${\sim}150$~J in ${\sim}150$~fs, with provision for a
future increase to the kJ level. The combination of these laser drivers with ultrafast XFEL probing is intended to extend present XFEL experiments from studies of individual aspects of fusion-relevant warm- and hot-dense matter towards experiments approaching the pressures, dimensions, and time scales relevant to inertial-fusion target physics.

\section{Common quantum plasma simulation methods}\label{s:simulations-old}

\subsection{Theoretical framework}\label{ss:theory}
We consider a dense plasma composed of $N$ electrons and $N_i$ ions with charge $Z_i$. The hamiltonian of the electrons is given by (we follow the presentation of Ref.~\cite{bonitz_pop_20})
\begin{eqnarray}
\hat H = \sum_{i=1}^N \left( -\frac{\hbar^2}{2m}\nabla^2_i + V(\textbf{r}_i) \right) + \frac{1}{2}\sum_{i\ne j} w_{ij}(\textbf{R}),
\label{eq:hamiltonian}
\end{eqnarray}
where $\textbf{R}=(\textbf{r}_1,\sigma_1;\textbf{r}_2,\sigma_2;\dots \textbf{r}_N,\sigma_N)$, $\textbf{r}_i$ are the particle coordinates and $\sigma_i$ their spin projections. Further, $V$ is an external potential, e.g., due to the plasma ions and $w$ is the Coulomb potential between electrons. 
If the electrons would be in a pure quantum state,  their dynamics would be governed by the N-particle Schr\"odinger equation,  supplemented by an initial condition and proper normalization condition
\begin{equation}
    i\hbar\frac{\partial \Psi(\textbf{R},t)}{\partial t} = \hat H \Psi(\textbf{R},t), \quad \Psi(\textbf{R},t_0) = \Psi_0(\textbf{R})\,,
    \quad \sum_{\sigma_1\dots \sigma_N}\int d^{3N}R\, |\Psi(\textbf{R},t)|^2=N\,.
    \label{eq:tdse}
\end{equation}
For particles with spin $s$, there are $g_s=2s+1$ different spin projections, and each spin sum (such as in the normalization) gives rise to a factor $g_s$  (in the following, we will not write the spin arguments and spin sums explicitly).
However, for plasma applications the pure state description in terms of wave functions has to be replaced by mixed states where the wave function is replaced by the $N$-particle  density operator \cite{bonitz_qkt},
\begin{equation}
    \hat \rho(t) = \sum_a p_a |\Psi^a(t)\rangle\langle \Psi^a(t)|\,, \quad {\rm Tr} \, \hat \rho(t) = 1\,,
\label{eq:rho-def}
\end{equation}
where the sum runs over projection operators on all solutions of the Schr\"odinger equation (\ref{eq:tdse}), and $p_a$ are real probabilities, $0\le p_a\le 1$, with $\sum_a p_a =1$. An example for these probabilities in thermal equilibrium will be presented in Sec.~\ref{ss:tdh-eq}. Here we used a general representation-independent form of the quantum states. It is directly related to the wave functions if the  coordinate representation is being applied: $\langle \textbf{R}|\Psi^a(t)\rangle=\Psi^a(\textbf{R},t)$ [$\langle \textbf{R}|$ are eigenstates of the coordinate operator in N-particle Hilbert space].  The previous case of a pure state is naturally included in definition (\ref{eq:rho-def}) by setting $p_k=1$ and all $p_{a\ne k}=0$. The second relation (\ref{eq:rho-def}) is the normalization condition of the N-particle density operator where the trace denotes the sum over the diagonal matrix elements of $\hat \rho$, see below.
The equation of motion of $\hat \rho$ is  the von Neumann equation supplemented by the initial condition,
\begin{equation}
i\hbar \frac{\partial}{\partial t}\hat \rho - [\hat H,\hat \rho] = 0,
\label{eq:von-neumann}
\qquad
\hat \rho(t_0) = \sum_a p_a |\Psi^a_0\rangle\langle \Psi^a_0|\,.
\end{equation}
For practical applications and computation of expectation values of relevant observable, the $N$-particle density operator is not needed and one concentrates on lower dimensional quantities.
Therefore, the starting point for the theoretical methods that are discussed below are the reduced one-particle and two-particle density operators \cite{bonitz_qkt},
\begin{align}
\hat F_1(t) &\equiv  N{\rm Tr}_{2\dots N} \hat \rho(t)\,, \qquad\qquad\qquad {\rm Tr}_1\hat F_1 = N\,,
\label{eq:f1-def}
\\
\hat F_{12}(t) &\equiv  N(N-1){\rm Tr}_{3\dots N} \hat \rho(t)\,, \qquad {\rm Tr}_{12}\hat F_{12} = N(N-1)\,,
\label{eq:f12-def}\\
\hat F_{12}(t) & = \hat F_{1}(t)\hat F_{2}(t) \pm \hat P_{12}\hat F_{1}(t)\hat F_{2}(t) + \hat g_{12}(t)\,,
\label{eq:cluster-exp}
\end{align}
where, in the last line, we split the two-particle operator into a Hartree part (first term), a Fock (exchange) part with the pair permutation operator $\hat P_{12}$, and a correlation part, $\hat g_{12}$, and the upper (lower) sign refers to bosons (fermions). The equations of motion for the reduced density operators follow from Eq.~\eqref{eq:von-neumann} by taking partial traces and yield a coupled system of equations -- the quantum BBGKY-hierarchy \cite{bonitz_qkt}. The first hierarchy equation, together with Eq.~\eqref{eq:cluster-exp}, directly yields quantum kinetic equations.

\subsection{Quantum kinetic equations}\label{ss:kin-eq}
The equation of motion for the one-particle distribution function (Wigner function) are derived from the equation of motion of the single-particle density operator $\hat F_1$ that follows from Eq.~\eqref{eq:von-neumann} after taking the partial trace over arguments $2, \dots N$ \cite{bonitz_qkt},
\begin{align}
    i\hbar \frac{\partial \hat F_1}{\partial t} &- 
    [\hat H_1 + \hat H_1^{\rm H} + \hat H_1^{\rm F},\hat F_1] = {\rm Tr}_2[\hat w_{12}\,, \hat g_{12}] \equiv \hat I_1\,,
    \label{eq:f1-equation}\\
    \hat H_1& = \frac{\hat p^2}{2m}+ \hat V,\,\qquad \hat H_1^{\rm H} = \mbox{Tr}_2 \hat w_{12}\hat F_2\,, \qquad  \hat H_1^{\rm F} = \pm \mbox{Tr}_2 \hat F_2 \hat P_{12}\hat w_{12}\,,
    \label{eq:hartree-fock}
\end{align}
where $\hat H_1^{\rm H}$ denotes the operator of the Hartree mean field, $\hat H_1^{\rm F}$ is the operator of the exchange potential, with $\hat P_{12}$ denoting the pair permutation operator, and $\hat I_1$ is the collision integral.

Kinetic equations follow from Eq.~\eqref{eq:f1-equation} by changing to the Wigner representation, the momentum representation or coordinate representation. To derive semiclassical kinetic equation one uses the Wigner representation 
and neglects in the commutators $[\hat V,\hat F_1]$, $[\hat w,\hat F_1]$ and $[\hat w,\hat g_{12}]$ corrections containing $\hbar$, e.g.~\cite{bonitz_qkt}
\begin{align}\label{eq:kin-eq}
    \left\{ \frac{\partial}{\partial t} + \textbf{v}\frac{\partial}{\partial \textbf{r}} + \textbf{F}(\textbf{r},t)\frac{\partial}{\partial \textbf{p}} \right\} f(\textbf{r},\textbf{p},t) &= I(\textbf{r},\textbf{p},t)\,,
\end{align}
where $f(\textbf{r},\textbf{p},t)=\langle \textbf{r}|\hat F_1(t)| \textbf{p}\rangle$ and $\textbf{F}$ is the force associated to the total potential $\hat V+\hat H^{\rm H}+\hat H^{\rm F}$.
This kinetic equation has been widely used in plasma physics. The collision integral can be written, with the help of the scattering rates $\Sigma^{\gtrless}$, 
as~\cite{Kremp1985,lipavsky_generalized_1986,Bornath_1996}
\begin{align}
     I(\textbf{r},\textbf{p},t)=
     -i\Sigma^{>}(\textbf{r},\textbf{p},t,\omega)\big|_{\hbar\omega=E}\,f(\textbf{r},\textbf{p},t)
     \pm i\Sigma^{<}(\textbf{r},\textbf{p},t,\omega)\big|_{\hbar\omega=E}\,\left[1\pm f(\textbf{r},\textbf{p},t)\right]\,.
\end{align}
Such a mathematical form of the kinetic equation can be derived based on the first order gradient expansion (going one step beyond the local approximation) in the decoupling of the convoluted macroscopic variables, $\textbf{r}$ \& $t$, and the microscopic variables, $\textbf{p}$ \& $\omega$. In addition, the reconstruction problem was solved in the (extended) quasi-particle approximation. More details on the underlying theory of nonequilibrium Green functions  and on the definition of the scattering rates will be given in Sec.~\ref{ss:kbe}.

The most important approximations for the collision integral that describe electron-electron collisions, are
\begin{enumerate}
    \item the Vlasov equation: complete neglect of correlations (collisions), i.e., $I \to 0$, corresponding to a mean field approximation,
    \item the Landau collision integral, corresponding to the weak coupling limit, i.e. lowest order in the interaction (Second order Born, SOA) approximation for collisions, cf. Eq.~\eqref{eq:kin-eq}. It corresponds to the static limit of the Lenard-Balescu collision integral.
    \item the Lenard-Balescu collision integral, which corresponds to the weak coupling limit but takes into account dynamic screening of the Coulomb interaction, cf. Secs.~\ref{ss:kin-eq:lb} and \ref{ss:ble}.
    \item the Boltzmann collision integral allows to capture strong correlation effects in the Coulomb interaction. At the same time, this collision integral negelects dynamical screening effects, cf. Sec.~\ref{ss:kin-eq:boltz}.
    \item the dynamically screened ladder approximation (DSL)  combines strong coupling and dynamical screening. This approximation has not been used in plasmas simulations. An approximate treatment of strong coupling and dynamical screening effects is achieved with the Gould-DeWitt approximation \cite{gould-etal.67,williams-etal.69} which uses \cite{bonitz_qkt}
    \begin{align}
        I\to I^{\rm LB} + I^{\rm B} - I^{\rm L}\,.
        \label{eq:gould-dewitt}
    \end{align}  
    Full DSL simulations became recently possible using the G1--G2 scheme \cite{schluenzen_prl_20}, for more details, see Sec.~\ref{ss:kbe}.
\end{enumerate}
All of the above collision integrals have a number of deficiencies. In particular, they neglect the correlation dynamics, i.e., they only apply to times larger than $\tau_{\rm cor}$, cf. Sec.~\ref{ss:time-scales}. Moreover, these collision integrals do not satisfy the correct conservation of total energy, but only of single-particle energy. This limitations are overcome with generalized quantum kinetic equations that will be derived within the framework of second quantization in Sec.~\ref{s:gen-qka}.

In the following we present explicit results for the Landau, Lenard-Balescu and Boltzmann collision integrals.

\subsubsection{Lenard-Balescu equation}\label{ss:kin-eq:lb}
If the scattering rates $\Sigma^{\gtrless}$ are taken in $V^s$-approximation (it corresponds to the GW-approximation of condensed matter physics)~\cite{kremp_quantum_2006,joost_prb_20}
\begin{align}
    \Sigma^{\gtrless}(\textbf{r},\textbf{p},t,\omega)&=
    i\int\frac{d\textbf{p}'}{(2\pi\hbar)^3}\int\frac{d\omega'}{(2\pi)}
    \int\frac{d\bar{\textbf{p}}}{(2\pi\hbar)^3}\int\frac{d\bar{\omega}}
    {(2\pi)}
    (2\pi\hbar)^3\delta(\textbf{p}-\textbf{p}'-\bar{\textbf{p}})\nonumber\\
    &\times2\pi\delta(\omega-\omega'-\bar{\omega})
    {V^s}^{\gtrless}(\textbf{r},\textbf{p}',t,\omega')
    g^{\gtrless}(\textbf{r},\bar{\textbf{p}},t,\bar{\omega})\,,
\end{align}
and the dynamic nature in the screened potential $V_s$ is retained, one obtains the Lenard-Balescu collision integral~\cite{kadanoff-baym,kremp_quantum_2006}, [a detailed derivation in the classical limit is presented in Sec.~\ref{ss:ble}]
\begin{align}
    I_a^{LB}(\textbf{r},\textbf{p},t)&=\frac{1}{\hbar}\sum_{b}
    \int\frac{d\textbf{p}_b}{(2\pi\hbar)^3}
    \int\frac{d\bar{\textbf{p}}_a}{(2\pi\hbar)^3}
    \int\frac{d\bar{\textbf{p}}_b}{(2\pi\hbar)^3}
    \left|\frac{w_{ab}(\textbf{p}_a-\bar{\textbf{p}}_a)}{\varepsilon^R(\textbf{r},\textbf{p}_a-\bar{\textbf{p}}_a,t, (E_a-\bar{E}_{a})/\hbar)}\right|^2\nonumber\\
    &\times (2\pi)\delta(E_{ab}-\bar{E}_{ab})
    (2\pi\hbar)^3\delta(p_a+p_b-\bar{p}_a-\bar{p}_b)\nonumber\\
    &\times \Big\{f_a(\textbf{r},\bar{\textbf{p}}_a,t) f_b(\textbf{r},\bar{\textbf{p}}_b,t) 
    \left[1\pm f_a(\textbf{r},\textbf{p}_a,t)\right]\left[1\pm f_b(\textbf{r},\textbf{p}_b,t)\right]
    \nonumber\\
    &\quad - f_a(\textbf{r},\textbf{p}_a,t) f_b(\textbf{r},\textbf{p}_b,t) 
    \left[1\pm f_a(\textbf{r},\bar{\textbf{p}}_a,t)\right]\left[1\pm f_b(\textbf{r},\bar{\textbf{p}}_b,t)\right]\Big\}\,.\label{eq:I_LB}
\end{align}
The collision integral $I_a^{LB}$ features the Coulomb potential between particles of different and same species, $w_{ab}$, which is dynamically screened by the retarded longitudinal dielectric function $\varepsilon^R$. Note that, even though the scattering rates are for a single species $a$ only, the correlations accounted for during the dynamic screening process result in contributions to the scattering from other species $b=\{e,i\}$, too. So, the formula accounts for e-e as well as e-i scattering. Due to the ideal quasi-particle dispersion used in the reconstruction problem, $g^{\gtrless}=2\pi\delta(\hbar\omega-E_a)f^{\gtrless}$, the energies in the scattering processes are all on-shell, i.e., only elastic scattering is considered, as represented in the energy conserving $\delta$-function~\cite{Kremp1985,Bornath_1996,kremp_quantum_2006} where we introduced the quasiparticle energy of a pair, $E_{ab}=E_a + E_b$. Momentum in the scattering process is conserved courtesy of the other $\delta$-function in line two. The products of Wigner functions in lines three and four of the equation are Pauli-blocking factors and account for the availability of free states and the blocking of outgoing scattering channels because of them being already occupied, resp., in the scattering event. 

This collision integral describes the influence of dynamical screening, as it is very important for quantum plasmas, on the scattering, the relaxation or the general plasma dynamics. Plasma density waves like plasmons and the screening of the long range Coulomb potential have a distinct influence on the physics and it is therefore paramount that such effects be included. Quantum effects are accounted for in the Pauli-blocking factors as well as in the dielectric function which enters on the level of the random phase approximation, cf. Eq.~\eqref{eq:pi_rpa}, which is extended here to multiple charged particle species and to a weak space dependence~\cite{kremp_quantum_2006}
\begin{align}
    \varepsilon^R(\textbf{r},\textbf{p},t,\omega)=1 -\sum_{a,\sigma_a}
    w_{aa}(\textbf{p})
    \int\frac{d\bar{\textbf{p}}}{(2\pi\hbar)^3}
    \frac{f_a(\textbf{r},\bar{\textbf{p}},t) - f_a(\textbf{r},\bar{\textbf{p}}+\textbf{p},t)}
    {E_a(\textbf{r},\bar{\textbf{p}},t) - E_a(\textbf{r},\bar{\textbf{p}}+\textbf{p},t) + \hbar\omega +i0^+}\,.
    \label{eq:RPA}
\end{align}
The scattering matrix element in the Lenard-Balescu equation $|w/\varepsilon|$, even though it includes many orders of the interaction potential in the dielectric function, is nevertheless of first order Born approximation in the direct interaction potential and therefore only capable of describing small angle scattering or weak coupling, respectively.

The Lenard-Balescu collision integral has successfully been used to predict the stopping power of fully ionized plasmas, see also Sec.~\ref{ss:t-dep-stopping}, it is an essential part of the Gould-DeWitt scheme (\ref{eq:gould-dewitt}) of the stopping power~\cite{Gericke_pre_99}, and it is also used to describe the energy (temperature) relaxation, in particular, via coupled collective modes, in dense plasmas~\cite{Vorberger_pop_2009}, cf. Sec.~\ref{sss:coll-modes-e-transfer}.

\subsubsection{Landau equation}\label{ss:kin-eq:landau}
The Landau kinetic equation is the limit of the Lenard-Balescu equation when screening is taken statically. 
Then the dielectric function and the screened potential become
\begin{align}
    \eps(\textbf{r},\textbf{p},t) &= \lim_{\omega\to 0} \varepsilon^R(\textbf{r},\textbf{p},t,\omega)=
\frac{p^2+\hbar^2\kappa^2(\textbf{r},t)}{p^2}\,,\\
W(\textbf{r},\textbf{p},t) &= \frac{w(p)}{\eps(\textbf{r},\textbf{p},t)} = \frac{4\pi e^2 }{p^2+\hbar^2\kappa^2(\textbf{r},t)}\,,\label{eq:stat-screened-pot}
\end{align}
where $\kappa$ is the inverse of the screening length.
The statically screened  Coulomb potential removes the divergence of the bare potential at zero momentum (i.e., large distances). The present definition can be extended to weakly inhomogeneous and slowly evolving plasmas, as indicated by the arguments via the definition \eqref{eq:kappa-noneq} that holds for isotropic momentum dependencies.

The Landau equation is also an improvement over the traditional Coulomb logarithm, Eq.~\eqref{eq:coulomb-log}, that arises when, in the electron-electron collision integral $I$, the unscreened Coulomb potential is used, i.e., $W(\textbf{p}) \to w(\textbf{p})\sim \frac{1}{p^2} $.
Then $I$ contains a momentum integration, $\int dp \,\frac{1}{p}$, that diverges logarithmically, both, at $zero$ and infinity. The traditional ``fix'' of the divergence is to introduce finite lower and upper limits for the p-integration, with the result $\ln\frac{p_{\rm max}}{p_{\rm min}}$ with an ``educated guess'' for the limits. Within the kinetic equations that are discussed above, this ambiguity is removed. In particular, in the frame of the Landau equation the minimum momentum naturally becomes $p_{\rm min} \to \kappa$, cf.~Eq.~\eqref{eq:stat-screened-pot}, whereas the maximum momentum (corresponding to the smallest length scales) is naturally set by quantum effects, such as the finite extension of the scattering particles determined by the deBroglie wavelength $\Lambda$. Both these limits are recognized in Eq.~\eqref{eq:coulomb-log}. Within more advanced collision integrals, such as the Lenard-Balescu or the Boltzmann collision integral, the Coulomb logarithm cannot be explicitly identified. The same is true for generalized quantum kinetic equations that are the subject of Sec.~\ref{ss:2nd-quant}.

\subsubsection{Boltzmann equation}\label{ss:kin-eq:boltz}
Large-angle scattering, that is strong binary collisions, can be taken into account via the quantum Boltzmann equation. The scattering rate needs to be taken in screened ladder approximation written here with the help of the T-matrix~\cite{Bornath_1999_a,Bornath_1999_b}
\begin{align}
\Sigma_a^{\gtrless}(\textbf{r},\textbf{p},t,\omega)&=\pm i \sum_b
    \int\frac{d\textbf{p}'}{(2\pi\hbar)^3}\int\frac{d\omega'}{2\pi}
    \langle \textbf{p} \textbf{p}'|T^{\gtrless}_{ab}(\textbf{r},t,\omega+\omega')|\textbf{p}\textbf{p}'\rangle^{\pm}g^{\gtrless}(\textbf{r},\textbf{p}',t,\omega')\,.
\end{align}
Similarly to the Lenard-Balescu equation, the scattering events that take part are on-shell (kinetic energy conserving), so the T-matrix needs only be evaluated for true elastic scattering processes. Taking similar steps for the reconstruction problem as before, it follows for the collision integral of the quantum Boltzmann equation~\cite{Danielewicz_1984,KSM_1986}
\begin{align}
    I_a^{B}(\textbf{r},\textbf{p},t)&=\frac{1}{\hbar}\sum_b
\int\frac{d\textbf{p}_b}{(2\pi\hbar)^3}
    \int\frac{d\bar{\textbf{p}}_a}{(2\pi\hbar)^3}
    \int\frac{d\bar{\textbf{p}}_b}{(2\pi\hbar)^3}
    \frac{1}{2!}\Big|\langle \textbf{p}_a \textbf{p}_b|T^R_{ab}(\textbf{r},t)|\bar{\textbf{p}}_b\bar{\textbf{p}}_a\rangle^{\pm}\Big|^2\nonumber\\
    &\times (2\pi)\delta(E_{ab}-\bar{E}_{ab})
    \Big\{f_a(\textbf{r},\bar{\textbf{p}}_a,t) f_b(\bar{\textbf{p}}_b,t) 
    \left[1\pm f_a(\textbf{r},\textbf{p}_a,t)\right]\left[1\pm f_b(\textbf{r},\textbf{p}_b,t)\right]
    \nonumber\\
    &\qquad\qquad\qquad\qquad\qquad
    - f_a(\textbf{r},\textbf{p}_a,t) f_b(\textbf{r},\textbf{p}_b,t) 
    \left[1\pm f_a(\textbf{r},\bar{\textbf{p}}_a,t)\right]\left[1\pm f_b(\textbf{r},\bar{\textbf{p}}_b,t)\right]\Big\}\,.
    \label{eq:boltzmann}
\end{align}
The T-matrix describes a true quantum mechanical scattering process and is given by a non-relativistic Bethe-Salpeter equation that needs to account for screening and quantum statistics in its evaluation. Again, the factors of Fermi or Bose functions in the curly brackets account for the quantum statistics of the initial and final states. There is a kinetic energy conserving $\delta$-function. 

The T-matrix can be determined from a Bethe-Salpeter type equation similarly to the equation of motion for the two-particle Green's function~\cite{wierling_phd,kremp_quantum_2006}
\begin{align}
    \langle\textbf{p}_1\textbf{p}_2|T(z_{12})|\bar{\textbf{p}}_1\bar{\textbf{p}}
    _2\rangle&=
    \langle\textbf{p}_1\textbf{p}_2|V^{\rm eff}(z_{12})|\bar{\textbf{p}}_1\bar{\textbf{p}}
    _2\rangle\nonumber\\
    \MoveEqLeft[4] +\int\frac{d\textbf{k}_1d\textbf{k}_2d\bar{\textbf{k}}_1d\bar{\textbf{k}}_2}{(2\pi)^{12}}
    \langle\textbf{p}_1\textbf{p}_2|V^{\rm eff}(z_{12})|\textbf{k}_1\textbf{k}
    _2\rangle
    \langle\textbf{k}_1\textbf{k}_2|G_2^0(z_{12})|\bar{\textbf{k}}_1\bar{\textbf{k}}
    _2\rangle
    \langle\bar{\textbf{k}}_1\bar{\textbf{k}}_2|T(z_{12})|\bar{\textbf{p}}_1\bar{\textbf{p}}
    _2\rangle\,.
\end{align}
Here, the kernel $G_2^0$ is given by~\cite{wierling_phd,kremp_quantum_2006}
\begin{align}
     \langle\textbf{k}_1\textbf{k}_2|G_2^0(z_{12})|\bar{\textbf{k}}_1\bar{\textbf{k}}
    _2\rangle&=
    \frac{1-f(k_1)-f(k_2)}{\hbar z_{12}-E_1(k_1)-E_2(k_2)-\Delta^{\rm eff}(\textbf{k}_1,\textbf{k}_2,z)}
    \delta_{\textbf{k}_1,\bar{\textbf{k}}_1}
    \delta_{\textbf{k}_2,\bar{\textbf{k}}_2}\,,
\end{align}
and accounts for the statistics in the in-channel, whereas the shift $\Delta^{\rm eff}$ of the eigenstates is due to the surrounding medium. The level shift (self energies) can be computed from the effective (screened) potential $V^{\rm eff}$~\cite{Kraeft_1997}
\begin{align}
    \Delta^{\rm eff}(\textbf{p}_1,\textbf{p}_2,z)=-\int\frac{d\textbf{q}}{(2\pi)^3}\frac{1-f(\textbf{p}_1-\textbf{q})-f(\textbf{p}_2+\textbf{q})}{1-f(\textbf{p}_1)-f(\textbf{p}_2)}
    \Delta V^{\rm eff}(\textbf{q},\textbf{p}_1,\textbf{p}_2,z)\,,
\end{align}
that has been expressed here via the relative and center-of-mass momenta. The effective, or screened, potential accounts for the change in the interaction between a pair of particles due to the surrounding medium. Its deviation from the Coulomb potential $w$, $\Delta V^{\rm eff}=V^{\rm eff}-w$, reads~\cite{Kraeft_1997}
\begin{align}
    \Delta V^{\rm eff}(\textbf{q},\textbf{p}_1,\textbf{p}_2,z)&=
    w(\textbf{q}) \int\frac{d\hbar\omega}{\pi}
    \mbox{Im}\varepsilon^{-1}(\textbf{q},\omega)\left[1+n_B(\omega)\right]\nonumber\\
    &\left[
    \frac{1}{\hbar z-\hbar\omega-E(\textbf{p}_1)-E(\textbf{p}_2+\textbf{q})}
    +\frac{1}{\hbar z-\hbar\omega-E(\textbf{p}_1-\textbf{q})-E(\textbf{p}_2)}
    \right]\,.
\end{align}
The screening is taken dynamically in RPA. If the static limit is used, a Debye potential is obtained, cf. Sec.~\ref{ss:kin-eq:landau}. In this latter case, the self energy shift of the one-particle eigenstates is also given by the static limit of $\kappa e^2$. Between the effects of screening and self-energy shifts, there is a strong effect of compensation. In fact, there are two such compensations, one between Pauli-blocking and the Hartree-Fock self energy and the just mentioned one, between screening and higher order self energies~\cite{Kraeft_1997}. Note that this in-medium Bethe--Salpeter equation, with Pauli blocking and a dynamically screened kernel, has the same structure as the Bethe--Salpeter equation used in condensed-matter physics to describe excitons in optical spectra~\cite{strinati_1988,rohlfing_electron-hole_2000,RevModPhys.74.601}. Dynamical screening in its kernel~\cite{marini_prl_2003,zhang_prb_2023} and the interplay of Pauli blocking and free-carrier screening in excited or doped semiconductors, which governs the Mott transition of excitons~\cite{schleife_prl_2011,haug_koch_2009}, are directly analogous to the effects discussed here. The particle--hole T-matrix (TPH) in Fig.~\ref{fig:sigmas} corresponds to this excitonic ladder, and its two-time generalization for the density response is discussed in Sec.~\ref{ss:qfa}.

The solution of the T-matrix equation, in the statically screened case, is possible via matrix inversion. It is also possible to average the Pauli-blocking and the kernel $G_2^0$ over the angles which makes it possible to separate the center-of-mass momentum. A partial wave expansion allows to reduce the dimensionality of the integral and leads to a set of coupled integral equations of Fredholm type (2nd kind) with regular kernel that can be solved using the Nystr\"om method~\cite{wierling_phd}.

In case one is not interested in the time evolution of the Wigner function but rather wants to compute stopping power or energy transfer rates in linear response (see Sec.~\ref{ss:temp-eq}) that depend on an integral over the Wigner function, some simplifications are available~\cite{Gericke_pre_99, Gericke_pre_02a,Gericke_pre_02b,Gericke_pre_03}. In this case, one can define a transport cross section, a considerably less complicated quantity than the T-matrix. One starts by identifying the sought after on-shell T-matrix with the differential scattering cross section $d\sigma/d\Omega$
\begin{align}
    \left|\langle\textbf{p}|T|\bar{\textbf{p}}\rangle\right|_{|\textbf{p}|=|\bar{\textbf{p}}|}^2=\frac{(2\pi\hbar)^6}{(2\pi)^4\hbar^2 m_{ab}^2}
    \frac{d\sigma_{ab}(p,\Omega)}{d\Omega}\,,
\end{align}
and is then able to define the transport cross section $Q^T$
\begin{align}
    Q^T_{ab}(p)=\int\limits_0^{2\pi}d\phi\int\limits_{-1}^1d\cos\vartheta
    (1-\cos\vartheta)\frac{d\sigma_{ab}(p,\Omega)}{d\Omega}\,.
\end{align}
This can be related to the scattering phase shifts $\delta_l$
\begin{align}
    Q^T_{ab}(p)=\frac{4\pi\hbar^2}{p^2}\sum\limits_{l=0}^{\infty}(l+1)
    \sin^2(\delta_l-\delta_{l+1})\,,
\end{align}
than can be computed via the Numerov algorithm from an effective Schrödinger equation that takes into account the self-energies and the screened potential~\cite{kremp_quantum_2006}. In general, such a procedure is only possible in the non-degenerate case, since it neglects Pauli blocking and exchange. In conclusion, we mention that recently there has been progress in evaluating the Bethe-Salpeter equation and the dynamically screened ladder approximation with the novel G1--G2 scheme and the quantum fluctuations approach, cf. Secs.~\ref{ss:gkba} and \ref{ss:qfa}.

\subsection{Fluctuations approach to the classical Lenard-Balescu equation}\label{ss:ble}
Collision integrals that are derived by expanding to finite order in the bare pair potential diverge for the Coulomb interaction. For large spatial scales (at small wave numbers) there appears a logarithmic divergence. In a plasma, however, the charges rearrange in response to a perturbation and screen the interaction, removing this divergence. The Landau collision integral, cf.\ Sec.~\ref{ss:kin-eq:landau}, takes this effect into account phenomenologically, either by a cutoff of the Coulomb potential at the Debye length or by replacing the Coulomb potential by a statically screened potential. Screening in a plasma is, however, a dynamical process. The charges respond to a perturbation on the time scale of the plasma period, and the effective interaction, therefore, depends on the frequency of the perturbation.  The kinetic equation that accounts for dynamical screening self-consistently is the Lenard-Balescu equation (LBE) \cite{balescu60,lenard60}, Sec.~\ref{ss:kin-eq:lb}. In this equation, the bare Coulomb potential, $w_{ab}(\mathbf k)$, is replaced by the dynamically screened potential $w_{ab}(\mathbf k)\,\eps^{-1}(\mathbf k,\omega)$, where $\eps$ denotes the dielectric function. 

Due to the long-range nature of the interparticle potential in a plasma the Lenard-Balescu kinetic equation plays a central role in the theory of dense plasmas, and it has been rederived in different variants using different theoretical concepts. 
In diagrammatic terms of nonequilibrium Green functions, this corresponds to a resummation of the polarization (``bubble'') diagrams to infinite order, cf. the $GW$ approximation of Sec.~\ref{ss:gw}. The Markovian version of this approximation was already given above in Sec.~\ref{ss:kin-eq:lb}. Due to its fundamental role it is worth re-analyzing the physical content and the properties of this equation in more detail. Therefore, in the following, we derive the LBE for a classical plasma using the fluctuations approach of Klimontovich \cite{klimontovich_method_1958,klimontovich_83}, following Ref.~\cite{schroedter_cpp_24}. This formulation connects directly to the quantum fluctuations approach of Sec.~\ref{ss:qfa} and can also be extended to short time scales.

We consider the classical limit of the plasma introduced in Sec.~\ref{ss:theory}, treating all species $a$, with mass $m_a$ and charge $Z_a e$, on the same footing. The microscopic state of the system is described by the microscopic phase-space densities that was introduced by Klimontovich \cite{klimontovich_method_1958}
\begin{equation}
  N_a(x,t):=\sum_{i=1}^{N_a}\delta\big[x-x_i^a(t)\big],  \qquad x:=(\mathbf r,\mathbf p), \label{eq:ble-N}
\end{equation}
where $x_i^a(t)$ denotes the trajectory of particle $i$ of species $a$. In terms of $N_a$, the Hamiltonian takes the form of the Hamiltonian in second quantization, cf.\ Eq.~(\ref{eq:h-coordinates}), which is why this approach is also referred to as second quantization in phase space \cite{klimontovich_method_1958, dufty_jpcs_05,bonitz_cpp_24}. The equation of motion (EOM) for the microscopic phase-space density follows directly from Hamilton's equations,
\begin{equation}
  \left\{\frac{\partial}{\partial t}+\frac{\mathbf p}{m_a}\cdot\frac{\partial}{\partial\mathbf r}
  +Z_a e\,\mathbf E^{\rm M}(\mathbf r,t)\cdot\frac{\partial}{\partial\mathbf p}\right\}N_a(x,t)=0,
  \label{eq:ble-klimontovich}
\end{equation}
where we introduced the microscopic electric field
\begin{equation}
  \mathbf E^{\rm M}(\mathbf r,t):=\mathbf E_{\rm ext}(\mathbf r,t) +\sum_b Z_b e\int \frac{\mathbf r-\mathbf r'}{|\mathbf r-\mathbf r'|^3}\,N_b(x',t)\,dx', \label{eq:ble-EM}
\end{equation}
and the unphysical self-force of a particle is excluded throughout. Equation (\ref{eq:ble-klimontovich}) is exact and has the form of the Vlasov equation, cf.\ the kinetic equation of Sec.~\ref{ss:kin-eq}. However, $N_a$ contains the complete microscopic information, i.e., the positions and momenta of all particles, and is a random quantity because the exact initial conditions $x_i^a(t_0)$ are generally unknown. Since the trajectories are uniquely determined by Hamilton's equations, we describe the system statistically by averaging over the initial $N$-particle distribution function. Averaging Eq.~(\ref{eq:ble-klimontovich}) over this distribution yields the kinetic description. The first moment of $N_a$ is the single-particle distribution function, $\overline{N_a(x,t)}=f_a(x,t)$, and the deviation from the average,
\begin{equation}
  \delta N_a(x,t):=N_a(x,t)-\overline{N_a(x,t)},  \label{eq:ble-dN}
\end{equation}
defines the single-particle fluctuations. Averages of products of single-particle fluctuations give rise to higher-order fluctuations. The second-order correlation function is referred to as the two-particle
fluctuations,
\begin{equation}
  \gamma_{ab}(x,x',t):=\overline{\delta N_a(x,t)\,\delta N_b(x',t)}. \label{eq:ble-gamma}
\end{equation}
Their relation to the two-particle correlations follows from the second moment of the microscopic phase-space density,
$\overline{N_a(x,t)N_b(x',t)}=f_{ab}(x,x',t)+\delta_{ab}\delta(x-x')f_a(x,t)$, where $f_{ab}=f_af_b+g_{ab}$ denotes the two-particle distribution function and $g_{ab}$ the pair correlation function of the BBGKY hierarchy. Thus,
\begin{align}
  \gamma_{ab}(x,x',t)&=\gamma^{\rm S}_{ab}(x,x',t)+g_{ab}(x,x',t),  \label{eq:ble-gamma-decomp}\\
  \gamma^{\rm S}_{ab}(x,x',t)&:=\delta_{ab}\,\delta(x-x')\,f_a(x,t),  \label{eq:ble-gammaS}
\end{align}
where $\gamma^\mathrm{S}$ denotes the (two-particle) source fluctuations that are present even in an uncorrelated system, i.e., for $g_{ab}=0$.

Averaging Eq.~(\ref{eq:ble-klimontovich}) yields the kinetic equation of Sec.~\ref{ss:kin-eq}, with the mean force $\mathbf F_a=Z_a e\,\overline{\mathbf E^{\rm M}}$ and the collision integral
\begin{equation}
  I_a(x,t)=-Z_a e\,\frac{\partial}{\partial\mathbf p}\cdot  \overline{\delta N_a(x,t)\,\delta\mathbf E(\mathbf r,t)},  \label{eq:ble-I}
\end{equation}
where $\delta\mathbf E:=\mathbf E^{\rm M}- \overline{\mathbf E^{\rm M}}$ denotes the fluctuating electric field. Thus, the collision integral is linear in $\gamma_{ab}$ and determined by the correlations between particle and field fluctuations. The EOM for $\delta N_a$, obtained as the difference between Eq.~(\ref{eq:ble-klimontovich}) and its average, contains a term quadratic in the fluctuations, so that the EOMs for $\gamma_{ab}$ and the higher-order fluctuations form a hierarchy equivalent to the classical BBGKY hierarchy \cite{klimontovich_83,schroedter_cpp_24}.

In the polarization approximation (PA), weak coupling is assumed, i.e., pair correlations are small compared with the product of the single-particle distributions, $|g_{ab}|\ll f_af_b$, and three-particle correlations are neglected, $g_{abc}\approx0$. In the EOM for $\delta N_a$, this corresponds to neglecting the term quadratic in the fluctuations while retaining the linear response of the plasma to the field fluctuations, which gives rise to collective screening \cite{schroedter_cpp_24}. It is then useful to decompose the fluctuations into a source part and an induced part, $\delta N_a=\delta N^{\rm S}_a+\delta N^{\rm ind}_a$. The source fluctuations $\delta N^{\rm S}_a$ are constructed to satisfy $\overline{\delta N^{\rm S}_a}=0$ and $\overline{\delta N^{\rm S}_a(x,t)\delta N^{\rm S}_b(x',t)} =\gamma^{\rm S}_{ab}(x,x',t)$. During the correlation dynamics, they obey the homogeneous mean-field EOM, with the equal-time correlation as the initial condition, i.e., they describe independent particles moving along their unperturbed trajectories. The response of the plasma is contained in the induced fluctuations, which in the PA obey
\begin{equation}
  \left\{\frac{\partial}{\partial t}+\frac{\mathbf p}{m_a}\cdot\frac{\partial}{\partial\mathbf r} +\mathbf F_a\cdot\frac{\partial}{\partial\mathbf p}\right\}  \delta N_a^{\rm ind}(x,t) =-Z_a e\,\delta\mathbf E(\mathbf r,t)\cdot\frac{\partial f_a(x,t)}{\partial\mathbf p},  \label{eq:ble-PA}
\end{equation}
i.e., the linearized Vlasov equation driven by the fluctuating electric field, which, through Poisson’s equation, is generated by both source and induced fluctuations. Only the fluctuations are linearized, whereas $f_a$ remains an arbitrary nonequilibrium distribution.

To describe dynamical screening, we consider correlations of fluctuations at different times, e.g.,
$\overline{\delta N_a(x_1,t_1)\,\delta\mathbf E(\mathbf r_2,t_2)}$. They depend on the relative coordinates $\tilde{\mathbf r}=\mathbf r_1-\mathbf r_2$ and $\tau=t_1-t_2$, which vary on the correlation length $l_{\rm cor}$ and the correlation time $\tau_{\rm cor}$, cf.\ Sec.~\ref{ss:coarse-graining}, and on the center-of-mass coordinate $(\mathbf r_1+\mathbf r_2)/2$ and time $T=(t_1+t_2)/2$, cf.\ Eq.~(\ref{eq:com-rel-times}), which vary on the scales $L$ and $t_{\rm
rel}$ of the single-particle distribution. We now assume $l_{\rm cor}\ll L$ and $\tau_{\rm cor}\ll t_{\rm rel}$, cf.\ Table~\ref{tab:nonequilibrium-overview}, so that $f_a$ can be considered stationary and homogeneous when computing the correlations, and the fluctuations do not depend on the center-of-mass coordinate or on $T$. On the scale of the fluctuations, we additionally neglect the mean force and introduce a small damping $\eta\to+0$ into Eq.~(\ref{eq:ble-PA}). This realizes Bogolyubov's condition of weakening of initial correlations, $t_0\to-\infty$, and the fluctuation spectrum is then determined by the source fluctuations alone. Solving Eq.~(\ref{eq:ble-PA}) by Fourier transformation with respect to $\tilde{\mathbf r}$ and $\tau$ and using Poisson's equation \cite{schroedter_cpp_24}, we obtain the relation between the field fluctuations and the source field fluctuations,
\begin{align}
  \delta\mathbf E(\mathbf k,\omega) &=\eps^{-1}(\mathbf k,\omega)\,\delta\mathbf E^{\rm S}(\mathbf k,\omega),  \qquad \eps(\mathbf k,\omega) :=1-\sum_a w_{aa}(\mathbf k)\,\pi_a(\mathbf k,\omega),  \label{eq:ble-eps}\\\pi_a(\mathbf k,\omega) &:=\int
  \frac{\mathbf k\cdot\partial f_a(\mathbf p)/\partial\mathbf p}  {\mathbf k\cdot\mathbf p/m_a-\omega-\mathrm{i}\eta}\,d\mathbf p, \qquad w_{ab}(\mathbf k):=\frac{4\pi Z_aZ_be^2}{k^2}. \label{eq:ble-pi}
\end{align}
Here, $\pi_a$ denotes the classical polarization function -- the Vlasov polarization [classical limit of the Lindhard polarization, Eq.~\eqref{eq:pi_rpa}] and $\eps$ the longitudinal retarded dielectric function in the Vlasov approximation, i.e., correlation corrections to the polarization are neglected, cf. Sec.~\ref{ss:kin-eq}. Both quantities are evaluated with the nonequilibrium distributions $f_a(\mathbf p)$. Further, $w_{ab}(\mathbf k)\,\eps^{-1}(\mathbf k,\omega)$ is the dynamically screened potential, cf.\ Eq.~(\ref{eps_ra_dyn}), and Eq.~(\ref{eq:ble-eps}) shows that the field generated by the source fluctuations is modified by the collective response of the plasma. For the source fluctuations, the homogeneous equation gives the spectral density \cite{schroedter_cpp_24}
\begin{equation}
  \gamma^{\rm S}_{ab}(\mathbf k,\mathbf p,\mathbf p',\omega)  =2\pi\,\delta_{ab}\,\delta(\mathbf p-\mathbf p')\, \delta(\omega-\mathbf k\cdot\mathbf p/m_a)\,f_a(\mathbf p),  \label{eq:ble-source-spectrum}
\end{equation}
i.e., a freely moving particle generates fluctuations only when their phase velocity $\omega/k$ matches its velocity component along $\mathbf k$, which is the resonance condition associated with Landau damping.

The kinetic equation describes the evolution of the single-particle distribution on time and length scales much larger than the correlation time and length. We may therefore restore the space and time dependence of the distribution functions and the collision integral. Since the collision integral contains the equal-time correlation, we integrate over $\omega$. Inserting the fluctuation spectra into Eq.~(\ref{eq:ble-I}), we obtain the classical Lenard-Balescu collision integral
\begin{align}
  I_a(x,t)=\frac{1}{8\pi^2}\sum_b\int\!\!\int&\left|\frac{w_{ab}(\mathbf k)}{\eps(\mathbf k,\mathbf k\cdot\mathbf p/m_a)}\right|^2 \delta\big[\mathbf k\cdot(\mathbf p/m_a-\mathbf p'/m_b)\big]
  \nonumber\\
  &\times\left(\mathbf k\cdot\frac{\partial}{\partial\mathbf p}\right) \mathbf k\cdot  \left[\frac{\partial f_a(\mathbf p)}{\partial\mathbf p}\,f_b(\mathbf p') -\frac{\partial f_b(\mathbf p')}{\partial\mathbf p'}\,f_a(\mathbf p)\right]  d\mathbf p'\,d\mathbf k,\label{eq:ble-BL}
\end{align}
where the distribution functions are understood as nonequilibrium distribution functions, $f_a(\mathbf p)\equiv f_a(\mathbf r,\mathbf p,t)$,  and $\mathbf k$ is the wave vector of the fluctuations. The delta function expresses that both particles are in resonance with the same fluctuation, $\omega=\mathbf k\cdot\mathbf p/m_a=\mathbf k\cdot\mathbf p'/m_b$, which also reflects kinetic energy conservation. As in the Landau equation,
scattering is treated in (first) Born approximation, i.e., to second order in the interaction. However, the Coulomb potential is replaced by the dynamically screened potential, which removes the small-$k$ divergence without phenomenological corrections and includes collective effects. For example, weakly damped plasmons, for which $|\eps(\mathbf k,\omega)|$ becomes small, strongly enhance the scattering rates. If the frequency dependence of screening is neglected, $\eps(\mathbf k,\omega\rightarrow 0)=1+\kappa^2/k^2$ for a Maxwellian, where $\kappa$ is the inverse Debye length, one recovers the Landau integral with a Debye-screened Coulomb potential, cf. Sec.~\ref{ss:kin-eq:landau}. Applications of the LBE to the stopping power and to electron-ion energy relaxation are discussed in Secs.~\ref{ss:kin-eq:lb} and \ref{ss:temp-eq}. A divergence at large $k$ remains. It is unrelated to screening and reflects the perturbative treatment of close collisions. Classically, it requires a cutoff or a treatment of strong binary scattering, whereas in quantum plasmas it is removed by quantum effects, as discussed below.

The LBE is a Markovian kinetic equation, i.e., the dielectric function is evaluated with the instantaneous distribution, $\eps[\mathbf k,\omega;f(t)]$, and the build-up of screening is assumed to be complete. Its applicability therefore requires weak coupling, stability, and the separation $\tau_{\rm cor}\ll t_{\rm rel}$. In particular, it does not describe the formation of correlations after a rapid excitation, cf.\ stage I in Table~\ref{tab:nonequilibrium-overview} and Sec.~\ref{ss:qke-limitations}, which includes the build-up of screening, cf.\ Fig.~\ref{fig:G1G2_DynScreening}. The Markovian character (together with reversibility \cite{bonitz_cpp18}) originates mathematically from the limit $t_0\to-\infty$. For the proper description of ultrafast processes on the correlation time scale, $t-t_0\sim\tau_{\rm cor}$, by contrast, $t_0$ must remain finite. The EOM for the fluctuations, or equivalently for $g_{ab}$, must then be propagated together with the kinetic equation, with initial correlations, i.e. the initial condition $g_{ab}(t_0)$ as additional input \cite{bonitz_qkt,schroedter_cpp_24}. The quantum counterpart of this coupled dynamics is the G1--G2 scheme in the $GW$ approximation, cf.\ Sec.~\ref{ss:gkba}, and the quantum fluctuations approach of Sec.~\ref{ss:qfa}.

The quantum Lenard-Balescu equation of Sec.~\ref{ss:kin-eq:lb} follows along the same lines \cite{kadanoff-baym,bonitz_qkt,blue-book}. Quantum effects enter via the Pauli blocking (or Bose enhancement, in case of bosons) factors in the scattering rates, via the finite momentum transfer $\hbar\mathbf k$, which is retained in the occupations and the energy conservation rather than expanded to lowest order and thereby removes the divergence at large $k$, and via the Lindhard polarization, which replaces $\pi_a$. In the nondegenerate limit and for small momentum transfer, $\hbar k\ll p$, the quantum collision integral and dielectric function reduce to Eqs.~(\ref{eq:ble-BL}) and (\ref{eq:ble-eps}), once the occupation numbers are converted to phase-space densities. The Lindhard polarization, in turn, corresponds to the polarization of the $GW$ approximation, cf. Eq.~(\ref{pira-tt_p_dyn}), evaluated with free propagators and the nonequilibrium occupation numbers.

\subsection{Time-dependent Hartree equation}\label{ss:tdh-eq}
Another approach to the quantum many-body problem on the mean-field level is the time-dependent Hartree approximation. Similar to the quantum Vlasov approximation this neglects correlations, $\hat g_{12}\to 0$, and $I \to 0$. This approach is advantageous if the single-particle orbitals, $\phi_i$ are available. Then the single-particle density operator can be expanded as 
\begin{align}
\hat F_1(t; \beta,\mu) 
&= \sum_{i=0}^{\infty} f^{\rm eq}_i(\beta,\mu)|\phi_i(t)\rangle \langle \phi_i(t)|\,,
\label{eq:f1}
\\
f^{\rm eq}_i &= f^{\rm eq}(\epsilon_i)=\frac{1}{\text{exp}[\beta(\epsilon_i-\mu)]+1} \,,\;\;\quad \beta=\frac{1}{k_BT}\,,   \label{eq:fermi-function}
\end{align}
where we consider the system initially in thermodynamic equilibrium represented by the grand canonical ensemble (specified by the inverse temperature $\beta$ and chemical potential $\mu$). According to Fermi statistics, the mean occupation numbers of the orbitals are  given by the Fermi function (\ref{eq:fermi-function}).
From Eq.~(\ref{eq:f1}) we obtain the density matrix by multiplying with coordinate eigenstates $\langle \textbf{r}'|$ and $|\textbf{r}''\rangle$:
\begin{eqnarray}
f(\textbf{r}',\textbf{r}'',t;\beta,\mu) = \sum_{i=1}^{\infty} f^{\rm eq}_i(\beta,\mu)\phi_i(\textbf{r}',t)\phi^*_i(\textbf{r}'',t)\,. 
\label{eq:f1matrix}
\end{eqnarray}
Inserting the ansatz (\ref{eq:f1matrix}) into the coordinate representation of Eq.~(\ref{eq:f1-equation}),
the solution of the latter requires that the orbitals obey the following single-particle Schr\"odinger equation ($i=1\dots N$)
\begin{align}
i\hbar\frac{\partial}{\partial t}\phi_i(\textbf{r},t) &= \left\{-\frac{\hbar^2}{2m}\nabla^2_{\textbf{r}} 
+ V + U^{\rm H}(\textbf{r},t)\right\}\phi_i(\textbf{r},t)\,,\quad
\label{eq:td-ks}\\
U^{\rm H}[n(\textbf{r},t)] &= g_s\int d\textbf{r}_2\, w(\textbf{r}-\textbf{r}_2) n(\textbf{r}_2,t;\beta,\mu),
\label{eq:tdks-hartree}\\
n(\textbf{r},t;\beta,\mu) &= g_s\sum_{i=1}^\infty f^{\rm eq}_i(\beta,\mu) |\phi_i(\textbf{r},t)|^2\,,
\label{eq:density_finite-t}
\end{align}
where the Hartree mean field, $U^{\rm H}[n(\textbf{r},t)]$, is the solution of Poisson's equation; it is the coordinate representation of the operator $\hat H^{\rm H}$ and contains the densities of all occupied orbitals where $g_s=2s+1$ is the spin degeneracy factor. 

This set of equations is the starting point for the development of time-dependent density functional theory, Sec.~\ref{s:tddft}, where one goes beyond the mean field approximation by replacing
\begin{align}
    U^{\rm H}[n(\textbf{r},t)] & \to 
    U^{\rm H}[n(\textbf{r},t)] + V^{\rm xc}[n(\textbf{r},t);\beta,\mu]\,,
    \label{eq:xc-potential}
\end{align}
where the time and density dependence of $V^{\rm xc}$ is, in general, non-local.
Equations \eqref{eq:td-ks}--\eqref{eq:density_finite-t} will also serve as the starting point for derivation of the 
 quantum hydrodynamics equations in Sec.~\ref{ss:qhd}, and of their improved versions, in Sec.~\ref{s:qhd}.

\subsection{Hydrodynamics for quantum plasmas}\label{ss:qhd}
Manfredi and Haas \cite{manfredi_prb_01} considered an N-particle system with electrons occupying the single-particle orbitals $\phi_i$ that is equivalent to the time-dependent Hartree equations \eqref{eq:td-ks}--\eqref{eq:tdks-hartree}.
Applying the Bohm/Madelung ansatz \cite{madelung_27,bohm_pr_52_i}, they introduced, for each orbital, real amplitudes and phases, $\phi_i(\textbf{r},t)=A_i(\textbf{r},t)e^{\frac{i}{\hbar}S_i(\textbf{r},t)}$, leading to coupled ``hydrodynamic'' equations  \cite{manfredi_fields_05},
\begin{align}
\frac{\partial n_i}{\partial t} + \nabla \cdot (\textbf{v}_in_i) &= 0,
\label{eq:density-balance-fermions_i}
\\
\frac{\partial \textbf{p}_i}{\partial t} + (\textbf{v}_i\nabla) \textbf p_i &= -\nabla \left(U_{\rm tot}[n(\textbf{r},t)]+Q_i[n_i(\textbf{r},t)]\right)\,,
\label{eq:momentum-balance-fermions_i}
\\
Q_i[n_i(\textbf{r},t)] &= - \frac{\hbar^2}{2m}\frac{\nabla^2 \sqrt{n_i(\textbf{r},t)}}{\sqrt{n_i(\textbf{r},t)}}\,,\quad  U_{\rm tot}[n(\textbf{r},t)]=V(\textbf{r})+U^{\rm H}[n(\textbf{r},t)]\,,
\label{eq:qpot-fermions_i}
\end{align}
where $n_i=A_i^2$, $\textbf{p}_i=\nabla S_i$, $U_{\rm tot}$ is the total potential energy, and $U^{\rm H}$ denotes the Hartree potential \eqref{eq:tdks-hartree}. Here $Q_i$ denotes the so-called Bohm potential that results from the quantum kinetic energy term in Schrödinger's equation. The authors of Ref.~\cite{manfredi_prb_01} proceeded by averaging Eqs.~(\ref{eq:density-balance-fermions_i}) and (\ref{eq:momentum-balance-fermions_i}) over $i$, assuming that all amplitudes are equal,  which allowed them to close the system of equations by the replacement
\begin{align}
     n_i(\textbf{r},t) & \equiv n(\textbf{r},t)\,,\quad \forall i\,,\\
     \overline{Q_i[n_i(\textbf{r},t)]} & \to Q(\textbf{r},t) \equiv - \frac{\hbar^2}{2m}\frac{\nabla^2 \sqrt{n(\textbf{r},t)}}{\sqrt{n(\textbf{r},t)}}\,,
     \label{eq:meqn-bohm}
\end{align}
where the total density is given by Eq.~\eqref{eq:density_finite-t}. The
result is the ``quantum hydrodynamic'' (QHD) equations that have been broadly used in recent years in parts of the plasma physics community
\begin{align}
\frac{\partial n}{\partial t} + \nabla (\textbf{v} n) &= 0,
\label{eq:density-balance-fermions}
\\
\frac{\partial \textbf{p}}{\partial t} + \textbf{v}\nabla \textbf p &= -\nabla \left\{U^{\rm H}[n(\textbf{r},t)]+Q[n(\textbf{r},t)] \right\}\,.
\label{eq:momentum-balance-fermions}
\end{align}
Applications include ion-acoustic modes \cite{HaasGarcia2003}, linear and nonlinear waves \cite{HaasMahmood2016linear}, and waves in magnetized quantum plasmas \cite{HaasMahmood2016mag, HaasMahmood2018magnetosonic}, for an overview, see \cite{HaasMahmoodReview2022} and references therein.
To explore the accuracy and validity range of QHD, 
the results for the simplest case of linear plasma oscillations have been critically analyzed by comparison to kinetic theory in Refs.~\cite{moldabekov_pop15,zhandos_pop18, bonitz_pop_19,haas-book}, the main results are summarized in Sec.~\ref{ss:plasma_oscillations}. We also note astonishing predictions derived from QHD, such as the existence of attractive forces between ions in dense quantum plasmas \cite{shukla_prl_12}. These predictions were critically discussed in Refs.~\cite{bonitz_pre_13,bonitz_pre_13_rep} and ruled out by comparison to ab initio DFT simulations. 
We will discuss the accuracy and validity range of QHD, as well as  improved approaches below, in Sec.~\ref{s:qhd}.

\subsection{Molecular dynamics}\label{ss:md}
Molecular dynamics (MD) simulations solve classical equations of motion to obtain the time-dependent trajectories of the plasma particles. Equipped with this microscopic information, various quantities of interest can be computed, such as macroscopic ionic transport coefficients. This includes the diffusion coefficient~\cite{daligault2012prl}, viscosity~\cite{daligault2014pre}, or thermal conductivity~\cite{ott2015pre}, which directly follow from the integration of microscopic correlation functions (Green-Kubo relations). The transport properties then enter hydrodynamic codes to simulate large-scale processes that cannot be accessed by microscopic MD methods. Other notable quantities are the ion-ion static and dynamic structure factor $S_{ii}(q,\omega)$ (see Table~\ref{tab:xray-diagnostics}), which offer deep insight into structural properties and the collective modes. 

A major difficulty for classical MD simulations in the warm dense matter and dense plasma regime is the quantum nature of the electrons, which no longer behave as classical point particles, and thus have to be treated differently from the heavier ions. We may distinguish between MD methods that treat electrons dynamically and others that use an adiabatic approximation and only propagate the ions. The former consider a genuine two-component system of electrons and ions and also resolve the fast electron time scale. Adiabatic methods, on the other hand, exploit the fast relaxation of the electron subsystem and compute the electronic forces on the ions by assuming that electrons adjust instantaneously to the ionic positions. An overview on recent developments, including machine learning methods, can be found in Ref.~\cite{vorberger_wdm_26}. Here, we briefly discuss a few selected methods and their applications.

Wave packet molecular dynamics simulations~\cite{angermeier2021pla, svensson2024pre, svensson2025pre, plummer2026pre} and the electron force field method~\cite{goddard_PhysRevLett.99.185003, davis2020prr,angermeier2023ptrs} are among the methods that treat electrons dynamically, usually based on a parametrized ansatz for the electronic wavefunction. Smooth-particle hydrodynamics~\cite{campbell2025prr}, which uses the Bohmian formulation of quantum mechanics, is another scheme that avoids the adiabatic approximation. In this context, we also mention effective quantum potentials~\cite{kelbg_ap_63,kelbg_ap_63_2,kelbg_ap_64, deutsch1978pla,minoo1981,ebeling_jpa_06}, which include quantum effects for the electron-electron or electron-ion interaction via a regularized Coulomb potential. An improved version of the potential originally developed by Kelbg~\cite{kelbg_ap_63,kelbg_ap_63_2,kelbg_ap_64} was derived by Filinov \textit{et al.}~\cite{filinov_jpa03, filinov_pre04} based on the exact solution of the quantum two-body problem in thermodynamic equilibrium. Recently, this was extended to high $Z$ elements by Whitley \textit{et al.}~\cite{whitley2026}.  Quantum statistical potentials can be employed directly in classical MD simulations~\cite{Hansen1978prl, Hansen1981pra} and have been used to study electron-ion temperature equilibration~\cite{murillo2008prl,benedict2012pre,lavrinenko2024cpp}, electrical and thermal conductivity~\cite{whitley2015cpp}, or the dynamic structure factor of dense plasmas~\cite{zwicknagel2003cpp, kaehlert2026pop}.

Resolving ionic time scales with non-adiabatic methods often requires substantial approximations. A more accurate treatment of the electronic structure is possible within DFT based MD simulations using the adiabatic Born-Oppenheimer approximation. MD simulations based on effective potentials instead attempt to capture the effect of the electrons on the ion motion through the use of an effective potential. Compared to DFT-MD methods, they are computationally much cheaper and allow one to simulate larger systems for extended time periods. Examples include pseudoatom MD methods, which extract effective potentials from an average-atom model~\cite{starrett2015pre,harbour2018pre}, or simpler models such as the Yukawa one-component plasma (YOCP)~\cite{donko2008pre,ott_pop_14,ott2015pre,kaehlert2020prr}, which only accounts for electron screening. Mapping schemes, such as the effective one-component plasma concept~\cite{clerouin2016prl}, have also been successful in reproducing structural and transport properties of dense plasmas. As a particular application to non-equilibrium physics in the WDM regime, we mention recent work by Keenan \textit{et al.}~\cite{keenan2023pop}, who studied a strong steady-state plasma shock using the YOCP model.




\section{Time-dependent density functional theory (TDDFT)}\label{s:tddft}
Over the recent three decades, density functional theory (DFT) simulations have emerged as a key tool to study quantum plasmas from first principles. The standard version of DFT solves the ground state or equilibrium problem for the electrons (Kohn-Sham equations) and couples this to a solution of the classical equations of motion for the ions (DFT-MD or Born-Oppenheimer MD). The application of this approach to quantum plasmas was discussed in paper I \cite{bonitz_pop_26}, for further recent overviews, see Refs.~\cite{bonitz_pop_20, bonitz_pop_24, vorberger_wdm_26}. Here we concentrate on nonequilibrium applications that can be studied with time-dependent versions of DFT. For textbook introductions to TDDFT, see Refs.~\cite{ullrich_book_2012,marques_lnp_2012}; recent reviews of RT-TDDFT for extended systems and for high-energy-density physics are given in Refs.~\cite{kononov2022electron,kononov2026real}. A seminal real-time implementation was presented in Ref.~\cite{yabana_prb_1996}. A computationally cheaper variant is time-dependent orbital-free DFT, which has been applied, e.g., to stopping in warm dense matter~\cite{PhysRevLett.121.145001}; it is closely related to the quantum hydrodynamics of Sec.~\ref{s:qhd}, since the Bohm potential is the functional derivative of the von Weizs\"acker kinetic-energy functional.


\subsection{General formulation}\label{ss:general-tddft}
For zero temperature, the Hohenberg--Kohn theorems show that the electron density $n(\textbf{r})$ contains enough information to determine the energy of the electronic ground state. For a given arrangement of nuclei and a fixed number of electrons, the ground-state density is the one that gives the lowest total energy~\cite{hohenberg_inhomogeneous_1964}. Mermin extended this principle to finite temperatures~\cite{Mermin_1965}, where the equilibrium density minimizes the electronic free energy. In the standard Kohn--Sham (KS) approach, the electron density is calculated using an auxiliary system of independent electrons moving in a local effective potential. This potential accounts for the attraction to the nuclei and the effects of interactions among the electrons. The formulation of KS-DFT that allows nonlocal exchange--correlation (XC) operators is referred to as generalized KS-DFT (GKS-DFT)~\cite{PhysRevX.10.021040, Seidl1996}. An important example is the nonlocal exchange operator in a hybrid functional that uses Hartree--Fock exchange. GKS-DFT accommodates orbital-dependent XC functionals by allowing non-multiplicative operators in the single-particle equations~\cite{Seidl1996}. In a hybrid functional, a fraction of Hartree--Fock exchange acts on each orbital through a nonlocal integral operator. In a meta-generalized gradient approximation (meta-GGA), that depends on the orbital kinetic-energy density~\cite{r2SCAN}, this dependence gives rise to a differential operator. Both classes of functionals, multiplicative and non-multiplicative,  are well established and have been applied to equilibrium properties of warm dense matter and dense plasmas~\cite{Vorberger_pop_2026, Moldabekov_JCTC_2024, Ellaboudy_PRB_2025, Karasiev_pop_2026, Karasiev_JPCL_2026}.

Time-dependent DFT (TDDFT) extends the DFT description to time-dependent systems. It is based on the Runge--Gross theorem~\cite{RungeGross}, which establishes a correspondence between the density history and the external scalar potential for a given initial state, and on the van Leeuwen theorem~\cite{Leeuwen1999}, which provides the mapping to a noninteracting system. These theorems are formulated for pure initial states, whereas plasma applications typically start from a thermal ensemble. For linear response, the mapping has been generalized to thermal ensembles~\cite{Pribram_Jones_PRL_2016}, whereas the nonlinear finite-temperature case relies on a thermal (Mermin) initial state~\cite{Mermin_1965}. TDDFT can describe linear and nonlinear response, stopping power, and spectral features arising from collective excitations, bound--bound transitions, bound--free transitions, and excitations within the electron--hole continuum. A state-of-the-art review of recent developments in TDDFT for quantum systems at low temperatures can be found in Refs.~\cite{Lacombe2023, Ullrich_2025_APL}. In contrast to the equilibrium case, the application of GKS-DFT to time-dependent simulations of quantum plasmas remains less explored~\cite{moldabekov2026} since there are a number of complications when GKS-DFT is applied to the time-dependent case.  

For hybrid functionals, real-time propagation is substantially more expensive than for local or semilocal density functionals because the Hartree--Fock exchange operator must be updated as the orbitals evolve and repeatedly applied to them. Orbital dependence of an XC functional also affects the formulation of linear response. The induced change in the Hartree--Fock exchange operator depends on the off-diagonal elements of the perturbed one-particle density matrix. The instantaneous density perturbation provides only the diagonal elements. A direct GKS-DFT treatment therefore requires the response of the orbitals or, equivalently, of the one-particle density matrix~\cite{Furche_jcp_2001, Furche_JCTC_2023, moldabekov2026}. For Hartree--Fock exchange evaluated from the instantaneous density matrix, the functional derivative with respect to that matrix is local in time. An effective kernel that expresses the resulting response in terms of the density alone can nevertheless inherit finite memory effects and depend on frequency~\cite{Mundt_PRA_2006}. The usual adiabatic local density and generalized gradient approximations, by comparison, yield frequency-independent density kernels. For meta-GGAs, an additional consideration is that the conventional orbital kinetic-energy density changes under a spatially varying phase transformation of the orbitals, leading to a violation of gauge invariance~\cite{Richter_JCP_2023, Furche_JCP_2022}.

In the next two subsections, we discuss linear-response TDDFT (Sec.~\ref{ss:lr-tddft}) and real-time TDDFT (Sec.~\ref{ss:rt-tddft}), separately, in the context of their applications for quantum plasma simulations.

\subsection{Linear-response TDDFT}\label{ss:lr-tddft}

Linear-response TDDFT (LR-TDDFT) is a powerful tool for modeling the dynamic response of equilibrium electrons to a weak external perturbation. It is widely used to compute dynamic response properties in the optical limit and at finite wavenumbers~\cite{vorberger_wdm_26}, using various approximations to the XC kernel, formally defined as the second-order functional derivative of the XC functional with respect to the density~\cite{ullrich2014time, Moldabekov_JCTC_2023, MOLDABEKOV2025104144}.

In the optical limit, the most commonly used approximation neglects the induced Hartree and XC response altogether, i.e., it uses the independent-particle Kohn--Sham current response, leading to the Kubo--Greenwood approximation~\cite{kubo_statistical-mechanical_1957,greenwood_1958,desjarlais_pre_2002}. This approximation has proved useful in regimes where transport and spectral properties are dominated by electron--ion interactions (collisions in plasma physics terminology)~\cite{French_2022}. Note that XC effects are still included in the calculation of the Kohn--Sham orbital eigenenergies. Electron--electron scattering, on the other hand, is not captured by the Kubo--Greenwood approach. It can be included via many-body perturbation theory: $GW$ self-energies, cf. Sec.~\ref{ss:gw}, were recently shown to significantly reduce the DC conductivity of warm dense beryllium, through improved transition energies at low temperatures and electron--electron scattering at high temperatures~\cite{robinson_arxiv_2026}. Promising developments in nonlocal and orbital-dependent XC functionals, such as range-separated hybrid XC functionals~\cite{HSE, Riemelmoser2026, Karasiev_PRB_2025} and meta-GGA functionals (e.g., variants of SCAN~\cite{SCAN, r2SCAN, Karasiev_metaGGA}), for both low- and high-temperature applications can lead to accurate electronic band structure predictions, which are relevant for, e.g., dynamic conductivity and opacity. Such spectral and transport properties are required to model plasma dynamics on long length and time scales, for example, in radiation-hydrodynamics simulations of capsule implosion in inertial confinement fusion experiments.

The application of nonlocal orbital-dependent XC functionals in LR-TDDFT requires a closure at the level of the density-matrix response formalism~\cite{Furche_jcp_2001, Epstein_JCP_1965, moldabekov2026}. For applications involving strong thermal excitations, standard LR-TDDFT calculations become challenging~\cite{moldabekov2026_tddft}, as increasing the temperature into the regime $\Theta>1$ requires a large number of partially occupied orbitals~\cite{Blanchet_POP_2020}. The density-matrix response framework is computationally much more expensive and, in fact, is not used in plasma simulations. Applying nonlocal orbital-dependent XC functionals within the dynamic density-response formalism (without involving information from density-matrix response), standard practice in plasma physics and warm dense matter modeling, has recently been shown to produce a substantial nonphysical shift in the plasma frequency, leading to large deviations from experiment~\cite{moldabekov2026}. This issue is resolved at practically no additional computational cost by using a nonlocal dynamic correction to the XC kernel, derived by Moldabekov et al.~\cite{moldabekov2026} from the exact first-moment result for the KS-DFT Hamiltonian with nonlocal orbital-dependent potentials.

Another application of LR-TDDFT in the context of non-equilibrium plasmas is modeling 
of the spectrum of isochorically heated plasmas using x-ray free-electron lasers (XFEL)~\cite{Ciricosta2016}. This leads to interesting physics of transient states with hot electrons in the crystal lattice of ions, which, e.g., leads to phonon hardening~\cite{recoules_prl_2006,Descamps_Science_Advances}, large changes of the elastic constants~\cite{choping_mrsadv_2024}, hot-electron-mediated ion diffusion~\cite{lee_nanolett_2019} (cf. the stable-phonon assumption in Sec.~\ref{sss:e-ph-rate} and the behavior across melting in Fig.~\ref{fig:Griffin2026}) and substantial changes in collective and single-particle excitations \cite{Moldabekov_PRR_2024, Moldabekov_ACS_Omega}. In addition, because isochoric heating provides a well-defined, uniform material density (in contrast to shock-compression experiments), XFEL experiments offer a testbed for benchmarking theoretical models. Relatedly, temperature relaxation modeling is an important topic in non-equilibrium plasma physics \cite{PhysRevLett.110.135001}.
For hot electrons, the electron-ion energy exchange rate needed to compute temperature relaxation is given in terms of electron and ion dynamic response properties, assuming the electronic and ionic components have well-defined temperatures. For this problem, LR-TDDFT can provide accurate results for the dynamic density response function, while ionic dynamic response can be modeled using KS-DFT-MD simulations; these are the inputs of the energy transfer rates in Eqs.~\eqref{eq:zei-fgr} and \eqref{eq:zei-cm}, see Sec.~\ref{ss:temp-eq}. Because LR-TDDFT is computationally expensive, it is not usually used for such tasks. Still, one can test computationally cheaper models by comparing them to LR-TDDFT data at a few relevant intermediate conditions. Similarly, interpreting optical probes of two-temperature states, such as the ac conductivity~\cite{PhysRevLett.110.135001}, requires accounting for the dependence of the optical response on the lattice temperature, including phonon-assisted intraband absorption, which can be computed from first principles~\cite{kang_prb_2026}.

\subsection{Real-time TDDFT}\label{ss:rt-tddft}
\begin{figure}
    \centering
    \includegraphics{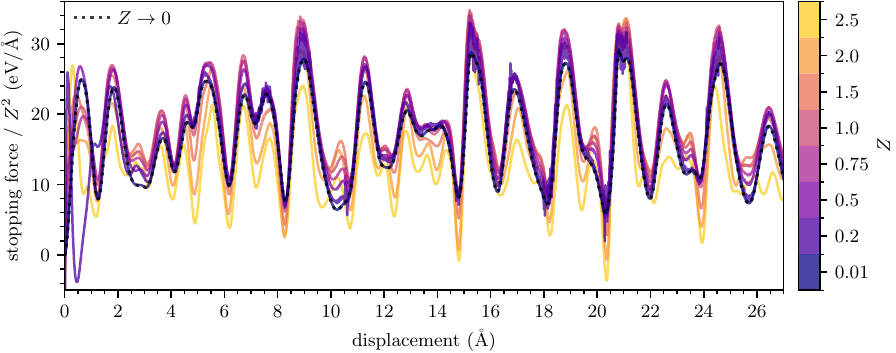}
    \caption{Dynamic response of warm dense carbon (10 g/cm$^3$, 2 eV) to test charges $Z$ moving with 1 atomic unit of velocity within an RT-TDDFT simulation.
    The instantaneous stopping force on each charged particle is normalized by $Z^2$ and plotted as a function of the distance traveled.
    The $Z=1$ and $Z=2$ cases represent a proton and an alpha particle, respectively, while the dotted black curve corresponds to the linear-response limit computed using $Z=0.001$.
    }
    \label{fig:tddft_excitation}
\end{figure}

%
Real-time TDDFT (RT-TDDFT)~\cite{runge-gross,ullrich2014time,kononov2026real} is particularly well suited for modeling dynamic excitation processes, both within the linear-response regime near equilibrium and nonlinear regimes where the plasma is driven far from equilibrium.
For example, RT-TDDFT reliably predicts electronic stopping power~\cite{correa2018calculating,kononov2024reproducibility}, the rate at which electrons absorb energy from an energetic ion, with numerous computational studies reproducing empirical data for ambient materials~\cite{schleife:2015,lee_epjb_2018,kononov_anomalous_2021,kononov2023trajectory} and relatively good agreement with scarce experimental data for warm dense matter~\cite{malko:2022}. Large-scale plane-wave implementations~\cite{schleife_jcp_2012,draeger_jpdc_2017} have enabled many of these studies, RT-TDDFT also captures pre-equilibrium stopping and charge capture in thin targets~\cite{kononov_prb_2020}, and machine-learning models trained on RT-TDDFT data extend such predictions to multiscale applications~\cite{ward_npj_2024}.
Linear-response theory~\cite{lindhard:1964,mermin1970prb} can produce accurate results for fast and/or low-Z ions~\cite{hentschel2023improving}, where the perturbation remains weak and stopping power scales as $Z^2$.
However, nonlinear behavior significantly affects stopping powers for high-Z ions~\cite{lee_multiscale_2020} or ion velocities comparable to the thermal velocity of the electrons~\cite{kononov2026nonlinear}, where the ion captures electrons~\cite{kononov_prb_2020,kononov_anomalous_2021} and generates a dynamic screening cloud such that the ion interacts with a non-equilibrium plasma.
Figure~\ref{fig:tddft_excitation} shows an example of nonlinear behavior in RT-TDDFT stopping power simulations, where increasing the charge of the incident particle pushes the system further out of equilibrium and beyond the linear-response regime.
While some nonlinear corrections can be described by treating the ion together with its captured electrons as an effective charge, this model breaks down when more complex nonlinear processes occur at velocities near the stopping power maximum~\cite{kononov2026nonlinear}.

\begin{figure}
    \centering
    \includegraphics[width=0.4\linewidth]{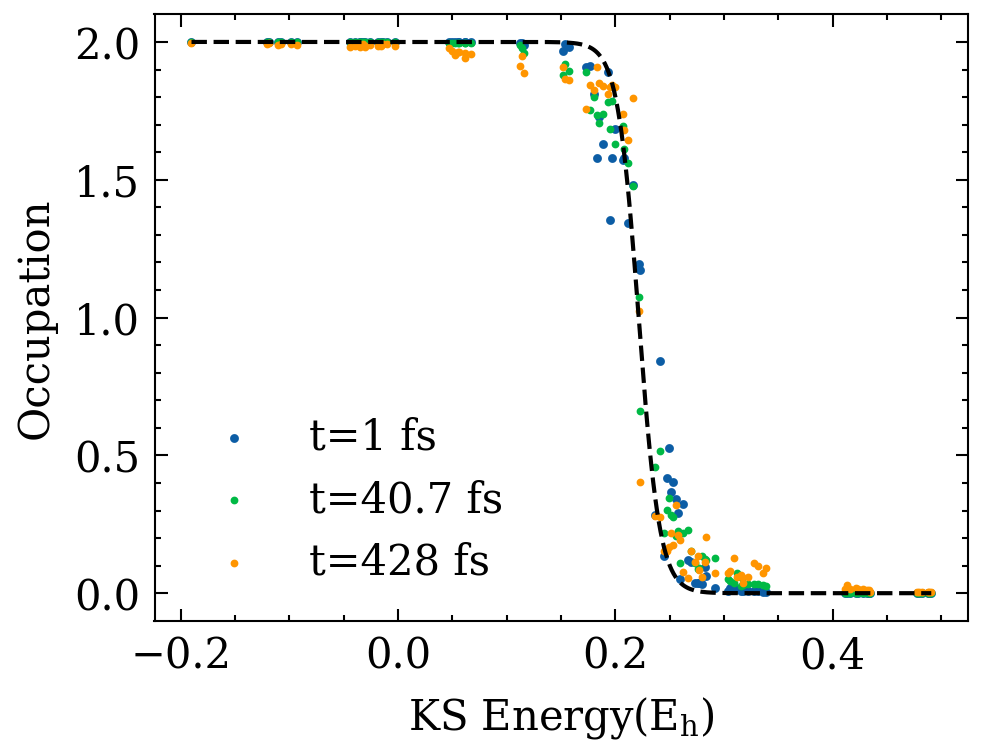}
    \hspace{0.5cm}
    \includegraphics[width=0.4\linewidth]{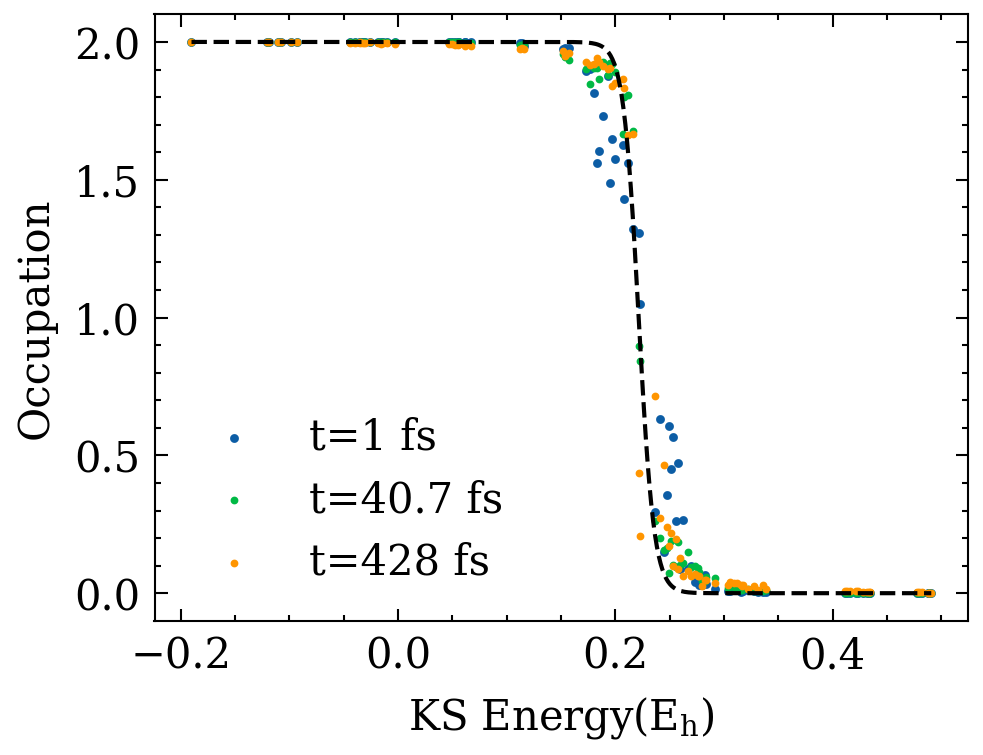}
    \caption{Exemplary long-time deviations from Fermi statistics within RT-TDDFT simulations.
    Time-dependent Kohn-Sham occupations during free evolution after an initial perturbation (uniform vector potential delta kick of magnitude $0.005\,$au at $t=0$) in crystalline aluminum (density $\rho=2.7$ gcm$^{-3}$ and temperature $T=300\,$K) were computed using the ALDA (left) and LRC (right) XC functionals. $\alpha = 10^{-4}$ is used in the LRC. 
    Fits to the Fermi function are shown in black.
    }
    \label{fig:tddft_thermalization}
\end{figure}

Despite its success describing dynamic excitation out of equilibrium, RT-TDDFT generally does not capture dissipative processes occurring as a non-equilibrium system relaxes~\cite{ullrich2014time}.
Additionally, unphysical long-time behavior within RT-TDDFT simulations has been attributed to the adiabatic approximation~\cite{modine_jcp_2015,Lacombe2023,kononov2022electron}, where the XC functional is local in time.
A promising option for overcoming the adiabatic approximation and incorporating so-called memory effects [see also Sec.~\ref{s:gen-qka}] is the Vignale-Kohn functional~\cite{vignale1996current,vignale1997time}, which involves an XC vector potential that depends on the entire history of the electron and current densities.
In Figure~\ref{fig:tddft_thermalization}, we consider the qualitative influence of a simpler treatment, the long-range-corrected (LRC) functional~\cite{reining2002excitonic,botti2004long,sun2021real}, which similarly involves a current-dependent XC vector potential.
The electronic distribution computed using the adiabatic local density approximation (ALDA) fails to reach thermal equilibrium, with deviations from the Fermi function increasing over time similarly to the findings of Ref.~\cite{kononov2022electron}.
Results computed using the LRC functional appear more reasonable, showing qualitative equilibration on the expected time scale of tens of femtoseconds~\cite{kononov2026sand}. 
The projected occupation number, which is the projection of the time-dependent KS orbitals onto ground-state KS states, shown in Fig.~\ref{fig:tddft_thermalization} is defined as $f_i(t) = \sum_j f_j \left|\left<\psi_i(t=0)|\psi_j(t)\right>\right|^2$. 
The coefficient of the LRC potential is chosen as $\alpha = 10^{-4}$, for details of the potential, see Ref.~\cite{sun2021real}. 
Note, however, that the LRC kernel was originally designed to describe excitonic effects in semiconductors and insulators~\cite{reining2002excitonic,botti2004long,sun2021real}, so its application to a metal in the context of thermalization is heuristic. Moreover, time-dependent KS occupations are not physical occupation numbers: even exact TDDFT only guarantees the correct density and the observables derived from it, not Fermi--Dirac KS occupations after thermalization~\cite{modine_jcp_2015}. 
Future work is needed to rigorously investigate the ability of the Vignale-Kohn functional to describe thermalization dynamics in RT-TDDFT, and more sophisticated approaches that model open system dynamics~\cite{simoni2025first} may be necessary to describe relaxation processes in dense plasmas. One promising approach is the comparison to quantum kinetic theory which is discussed in the following.

\section{Generalized quantum kinetic equations}\label{s:gen-qka}
\subsection{Problems of Markovian quantum kinetic equations}\label{ss:qke-limitations}
As was discussed in Sec.~\ref{ss:kin-eq}, traditional kinetic equations carry a number of shortcomings that limit their range of applicability. This includes \cite{blue-book,bonitz_qkt}
\begin{enumerate}
    \item Violation of total energy conservation \cite{morawetz_pre_1}. Markovian kinetic equations conserve only the kinetic energy (quasiparticle energy) of the plasma.
    \item Incorrect equilibrium momentum distribution: the stationary momentum distribution that leads to vanishing of the collision integral is a Maxwellian or Fermi function, i.e. the equilibrium distribution of an ideal gas. This entirely neglects correlation effects of the plasma which lead to a power law decay instead, cf. Ref. \cite{hunger_pre_21} and references therein.
    \item Markovian kinetic equations apply only to time scales larger than the correlation time $\tau_{\rm cor}$. They assume the initial correlations have decayed to zero.
\end{enumerate}
These problems were understood already in the 1960s and led to the development of generalized quantum kinetic equations in the frame of density operator theory (reduced density matrices) or nonequilibrium Green functions (NEGF), e.g. \cite{kadanoff_quantum_1962,keldysh65}. In the following we will discuss the NEGF approach.

\subsection{Second quantization. Nonequilibrium Green functions}\label{ss:2nd-quant}
The hamiltonian of a plasma containing electrons and ions with charge $Z_a$ in coordinate representation is given by \cite{blue-book,bonitz_qkt}
\begin{align}
    \hat H = &\sum_a -\frac{\hbar^2}{2m_a} {\int d^n r \,\hat\psi^\dagger_a(\mathbf r)\nabla^2\hat\psi_a(\mathbf r)}
    + \frac{1}{2}\sum_{a,b} \int d^n \mathbf{r} d^n \mathbf{r}'\,\hat\psi^\dagger_{b}(\mathbf r')\hat\psi^\dagger_a(\mathbf r) \frac{Z_a Z_{b}e^2}{|\mathbf{r}-\mathbf{r}'|}\hat\psi_a(\mathbf r)\hat\psi_{b}(\mathbf r')\,,
    \label{eq:h-coordinates}
\end{align}
where the indices $a, b$ label particle species as well as spin projection, e.g. $a=(e,\uparrow)$, for an electron in the up-state, and $n \in 1, 2, 3$ is the dimensionality of the system. The first term in Eq.~\eqref{eq:h-coordinates} denotes the kinetic energy operator and the second the Coulomb energy of the plasma expressed in terms of field operators $\hat \psi$ and $\hat \psi^\dagger$. The properties of $\hat \psi$ and $\hat \psi^\dagger$ coincide with those of $\hat a$ and $\hat a^\dagger$ which we discuss below in more detail. The coordinate representation is the most general starting point for the development of a quantum kinetic theory. 

In cases where the plasma is spatially uniform (or the properties change on scales much larger than the mean interparticle distance, which is typically the case in dense quantum plasmas) which we will assume throughout this section, it is advantageous to transform Eq.~\eqref{eq:h-coordinates} to the momentum representation:
\begin{align}
    \hat{H}= &\sum\limits_{\textbf{p},a}\frac{\textbf{p}^2}{2m_a}
    \hat{a}_{\textbf{p}a}^{\dagger}
    \hat{a}_{\textbf{p}a}
   + \frac{1}{2}\sum\limits_{\textbf{p}\textbf{p}',\textbf{q}\neq 0\atop a,b}w^{ab}_\mathbf{q}
    \hat{a}_{\textbf{p}+\textbf{q},a}^{\dagger}
    \hat{a}_{\textbf{p}'-\textbf{q},b}^{\dagger}
    \hat{a}_{\textbf{p}'b}^{}
    \hat{a}_{\textbf{p}a}^{}\,,
    \label{eq:h}
\end{align}
 where $w^{ab}_\mathbf{q}$ denotes the momentum representation matrix element of the Coulomb potential between particles of species $a$ and $b$. In 3D, this is the usual Fourier transform, $w^{ab}_\mathbf{q}=\tfrac{Z_a Z_{b}e^2}{q^2/\hbar^2+\kappa^2}\equiv Z_a Z_{b}w_\mathbf{q}$, and $\kappa=1/r_{scr}$ denotes the inverse of the screening length. In quasi-1D or quasi-2D systems, the $q$-dependence of the potential depends on the confinement geometry \cite{bonitz_qkt}. The operators $\hat{a}_{\mathbf{p}a}^{\dagger}$ and $\hat{a}_{\mathbf{p}a}$ create and annihilate a particle of type $a$ in momentum state $|\textbf{p}\rangle$, respectively, and satisfy the (anti-)commutation relations
\begin{align}
    [\hat{a}_{\mathbf{p}a},\hat{a}_{\mathbf{k}b}]_\mp &= 0\,,\\
    [\hat{a}_{\mathbf{p}a}^\dagger,\hat{a}_{\mathbf{k}b}^\dagger]_\mp &= 0\,,\\
    [\hat{a}_{\mathbf{p}a},\hat{a}_{\mathbf{k}b}^\dagger]_\mp &= \delta_{\mathbf{k},\mathbf{p}}\delta_{a,b}\,,
\end{align}
where the lower sign holds for fermions and the upper sign for bosons. 

Both the nonequilibrium Green functions theory and the quantum fluctuations approach that we consider below are built upon the single-particle correlator of two field operators
\begin{align}
    \hat{G}_{\mathbf{p}a, \mathbf{p'}a'}(z,z') := \frac{1}{\mathrm{i}\hbar}\mathcal{T}_\mathcal{C} \left\{ \hat{a}_{\mathbf{p}a}(z) \hat{a}^\dagger_{\mathbf{p'}a'}(z') \right\}\,,
    \label{eq:1p-correlator}
\end{align}
where the ladder operators are time dependent according to the Heisenberg picture, with times $z,z'$ on the \textit{Keldysh contour} \cite{keldysh65}. Finally, the time ordering operator $\mathcal{T}_\mathcal{C}$ arranges the operators along the contour  such that operators with later times appear to the left of earlier times.

Note that the field operators and, therefore, also $\hat G$, are random quantities and cannot be directly evaluated. For this reason one computes ensemble averages of these quantities choosing as the weight the equilibrium density operator.
In particular, the single-particle nonequilibrium Green function (1p-NEGF) is the ensemble expectation value of the correlator \eqref{eq:1p-correlator},
\begin{align}
    G_{\mathbf{p}a, \mathbf{p'}a'}(z,z') := \left\langle \hat{G}_{\mathbf{p}a, \mathbf{p'}a'}(z,z') \right\rangle\,.
\end{align}
For spatially homogeneous system, the index structure simplifies and it holds
\begin{align}
    G_{\mathbf{p}a,\mathbf{p'}a'}(z,z') &= G_{\mathbf{p}a,\mathbf{p}a}(z,z') \delta_{\mathbf{p}\mathbf{p'}}\delta_{a,a'}
    \equiv  G_{\mathbf{p}a}(z,z') \delta_{\mathbf{p}\mathbf{p'}}\delta_{a,a'}. 
\end{align}
The NEGF gives access to expectation values of time-dependent observables $\hat O$ as well as to spectral properties, as will be shown later in this section.

\subsection{Martin-Schwinger hierarchy and Keldysh-Kadanoff-Baym equations}\label{ss:kbe}

$G(z,z')$ obeys two ordinary integro-differential equations. Differentiation with respect to the first time argument yields
\begin{align}
    \mathrm{i}\hbar\frac{\partial}{\partial z}G_{\mathbf{p}a}(z,z')&- h^{(0)}_{\mathbf{p}a}(z)\,G_{\mathbf{p}a}(z,z') \nonumber
    \\
    &=\delta_C(z,z')\,\pm \mathrm{i}\hbar\sum\limits_{\mathbf{kq},b}w_{\mathbf{q}} \,G^{(2)}_{\mathbf{k}+\mathbf{q}b,\mathbf{p}-\mathbf{q}a,\mathbf{k}b,\mathbf{p}a}(z,z,z',z^+)\,,\label{eq:msh}
\end{align}
and an analogous equation exists for the derivative with respect to $z'$. These equations are the first members of the \textit{Martin--Schwinger hierarchy} \cite{martin-etal.59}, i.e., the dynamics of $G$ couple to the \textit{two-particle-NEGF} (2p-NEGF) $G^{(2)}$, which is defined analogously to the 1p-NEGF,
\begin{align}
   & G^{(2)}_{\mathbf{p}a, \mathbf{k}b, \mathbf{p'}a', \mathbf{k'}b'}(z_1,z_2,z'_1,z'_2)
    := -\frac{1}{\hbar^2} \left\langle \mathcal{T}_\mathcal{C} \left\{\hat{a}_{\mathbf{p}a}(z_1)\hat{a}_{\mathbf{k}b}(z_2)\hat{a}^\dagger_{\mathbf{k'}b'}(z'_2)\hat{a}^\dagger_{\mathbf{p}'a'}(z'_1)\right\} \right\rangle\,.
\end{align}
The dynamics of $G^{(2)}$ in turn couple to $G^{(3)}$ and so on.

Only 'momentum-conserving' index combinations are relevant in uniform systems, therefore,
\begin{align}
    &G^{(2)}_{\mathbf{p}a, \mathbf{k}b, \mathbf{p'}a' \mathbf{k'}b'}(z_1,z_2,z'_1,z'_2) 
    = G^{(2)}_{\mathbf{p}a, \mathbf{k}b, \mathbf{p'}a \mathbf{k'}b}(z_1,z_2,z'_1,z'_2) {\delta_{a,a'} \delta_{b,b'}} \delta_{\mathbf{k+p},\mathbf{k'+p'}}\,.
\end{align}
Therefore, we introduce generalized momentum coordinates for the relevant sub-manifold,
\begin{align}
    G^{(2),\alpha\beta}_{\mathbf{kpq}}(z_1,z_2,z'_1,z'_2) := G^{(2)}_{\mathbf{k},\alpha, \mathbf{p+q},\beta, \mathbf{k+q}\alpha, \mathbf{p}\beta}(z_1,z_2,z'_1,z'_2)\,.
\end{align}
It is advantageous to decompose the 2p-NEGF into a mean-field (Hartree--Fock) and a correlation part, because the latter, i.e.,  $\mathcal{G}$, is responsible for scattering processes,
\begin{align}
    G^{(2)} &= G^{(2),\mathrm{H}} +G^{(2),\mathrm{F}}+\mathcal{G}\,,\label{eq:g2_decomposition}\\
    G^{(2),\mathrm{H},ab}_{\mathbf{kpq}}(z_1,z_2,z'_1,z'_2) & := G_{\mathbf{k}a} (z_1,z'_1) G_{\mathbf{p}b}(z_2,z'_2) \delta_{\mathbf{q},0}\,,\\
    G^{(2),\mathrm{F},ab}_{\mathbf{kpq}}(z_1,z_2,z'_1,z'_2) & := \pm G_{\mathbf{p}b}(z_1,z'_2) G_{\mathbf{k}a}(z_2,z'_1) \delta_{ab} \delta_{\mathbf{k}, \mathbf{p}}\,.
\end{align}
The Martin-Schwinger hierarchy can be formally decoupled by introducing the selfenergy which eliminates $G^{(2)}$ from Eq.~\eqref{eq:msh} which results in the Keldysh-Kadanoff-Baym equations  \cite{kadanoff-baym,keldysh65,bonitz_pss_19_keldysh}
\begin{align}
    \mathrm{i}\hbar\frac{\partial}{\partial z}G_{\mathbf{p}a}(z,z')-& h^{(0)}_{\mathbf{p}a}(z)\,G_{\mathbf{p}a}(z,z')
    =\delta_C(z,z')+\int d\bar{z}\,\Sigma_{\mathbf{p}a}(z,\bar{z})G_{\mathbf{p}a}(\bar{z},z')\,,
    \label{eq:kbe}
\end{align}
and the adjoint equation. 
The selfenergy is a functional of $\mathcal{G}$ which is defined by identifying the integral term with the last term in Eq.~\eqref{eq:msh}.
Note that the time-integral makes these equations non-Markovian, i.e., the dynamics of $G$ depend on its whole past, not just the current value of $G$.

\begin{figure}[ht]
    \centering
    \includegraphics[width=0.7\linewidth]{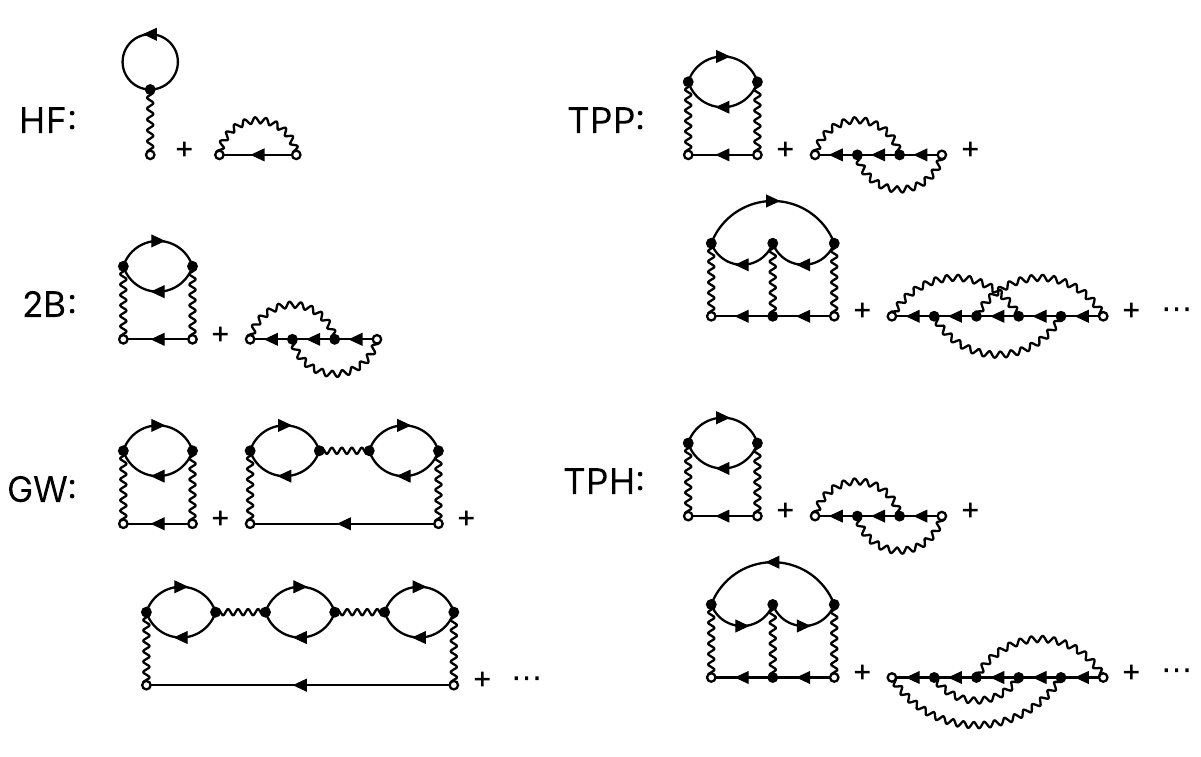}
    \caption{Feynman diagrams of the main selfenergy approximations used in NEGF simulations of charged particle systems, such as quantum plasmas. The left column contains approximation of a fixed order (power) in the interaction (wiggly line) whereas the right column comprises infinite diagram summations.
    HF: Hartree-Fock, 2B: second Born approximation (SOA), GW: Hedin's dynamically screened potential approximation, TPP: particle-particle T-matrix, and TPH: particle-hole T-matrix approximation.}
    \label{fig:sigmas}
\end{figure}
Let us briefly comment on the relation to the quantum kinetic equations that were discussed in Sec.~\ref{ss:kin-eq}. The scattering rates $\Sigma^\gtrless$ of that section follow from the correlation components of the Keldysh matrix $\Sigma_{\mathbf{p}a}(z,\bar{z})$ in the limiting case of the local approximation, e.g., \cite{green-book,blue-book}. In the present section we will not use these approximations and obtain more general and more accurate results.

The main selfenergy approximations that describe electron-electron correlations in quantum plasmas are the following (they are depicted in Fig.~\ref{fig:sigmas} via Feynman diagrams):
\begin{itemize}
\item \textbf{Hartree-Fock approximation (HF)}: it contains all diagrams with one interaction line and describe mean field effects. It corresponds to the sum $G^{(2),\mathrm{H}} +G^{(2),\mathrm{F}}$ in Eq.~\eqref{eq:g2_decomposition} and to the Vlasov equation in classical plasma physics, cf. Sec.~\ref{ss:kin-eq}.
    \item \textbf{Second-order approximation (SOA)}: it contains all diagrams up to second order in the interaction $w$, i.e., this is the lowest order approximation for correlations that is valid for weak coupling. This is a non-Markovian generalization of Landau's equation, Sec.~\ref{ss:kin-eq:landau}.
    \item \textbf{GW-approximation (GWA)}: This is the non-Markovian quantum generalization of the Lenard--Balescu equation \eqref{eq:I_LB}, it describes time-dependent dynamical screening and plasmon dynamics. This approximation excels at weakly coupled systems with long-range interactions, see Sec.~\ref{ss:gw}.
    \item \textbf{Particle-particle T-matrix (TPP) approximation}: This is the non-Markovian quantum generalization of the Boltzmann equation \eqref{eq:boltzmann}, and describes multiple two-particle scattering between two particles (binary collision approximations), and is applicable to  strongly coupled plasmas;
    \item \textbf{Particle-hole T-matrix (TPH) approximation}: This is analogous to TPP, but describes multiple scattering between a particle and a hole.
    \item \textbf{Dynamically Screened Ladder (DSL) approximation} \cite{Bornath_1999_a,joost_prb_22}: This is the selfconsistent combination of GWA, TPP, and TPH and accounts for both dynamical screening and strong coupling. It significantly improves on the Gould-DeWitt approximation, Eq.~\eqref{eq:gould-dewitt}, but is computationally  expensive and only feasible in the G1--G2 scheme,  Sec.~\ref{ss:gkba}).
\end{itemize}

For more information on the relevant selfenergy approximations, see Refs.~\cite{kadanoff-baym,stefanucci_nonequilibrium_2013,schluenzen_jpcm_19}.

For practical applications one needs the Green functions with real time arguments. The commonly used single-particle quantities are the correlation functions, $G^\gtrless$, and the retarded and advanced functions, $G^{\mathcal{R}/\mathcal{A}}$,
\begin{align}
    G^<_{\mathbf{p}a}(t,t')&=G_{\mathbf{p}a}(t_-,t_+')=\pm \tfrac{1}{\mathrm{i}\hbar}\left\langle \hat{a}_{\mathbf{p}a}^\dagger(t') \hat{a}_{\mathbf{p}a}(t) \right\rangle\,, \label{eq:gless}\\[1ex]
    G^>_{\mathbf{p}a}(t,t')&=G_{\mathbf{p}a}(t_+,t_-')=\tfrac{1}{\mathrm{i}\hbar}\left\langle \hat{a}_{\mathbf{p}a}(t) \hat{a}^\dagger_{\mathbf{p}a}(t') \right\rangle\,, \label{eq:ggreater} \\[1ex]
      G^{\mathcal{R}/\mathcal{A}}_{\mathbf{p}a}(t,t') &=\pm \Theta[\pm(t-t')]\{ G^>_{\mathbf{p}a}(t,t')-G^<_{\mathbf{p}a}(t,t') \}\,,  \label{eq:gra}
\end{align}
where $t_+$ and $t_-$ indicate that the time $z$ is on the upper or lower branch of the Keldysh contour, respectively. Even though the Green functions depend on the two times in a symmetric way, for physical applications, it is often convenient to introduce the center of mass and relative times, $T$ and $\tau$,
\begin{align}
    T &= \frac{t + t'}{2}\,,\quad \tau = t - t'\,,
    \label{eq:com-rel-times}
\end{align}
where $T$ describes the dependence on the real physical time in nonequilibrium, whereas $\tau$ reflects spectral properties (Fourier transform with respect to $\tau$ yields the frequency dependence).
The correlation functions on the time diagonal are directly related to the momentum distributions according to 
\begin{align*}
    f_{\mathbf{p}a}(t)&=\pm \mathrm{i}\hbar\,G^<_{\mathbf{p}a}(t,t)\,,\\
    1\pm f_{\mathbf{p}a}(t)&= \mathrm{i}\hbar\,G^>_{\mathbf{p}a}(t,t)\,.
\end{align*}
More generally, the correlation function gives access to expectation values of time-dependent single-particle observables $\hat O$ by the formula
\begin{align}
    \langle\hat{O}\rangle(t)&=\sum\limits_{\mathbf{p}a}O_{\mathbf{p}a,\mathbf{p}a}\langle \hat{a}_{\mathbf{p}a}^\dagger(t)\hat{a}_{\mathbf{p}a}(t)\rangle =  i\hbar\sum\limits_{\mathbf{p}a} \pm O_{\mathbf{p}a,\mathbf{p}a}(t)G^<_{\mathbf{p}a}(t,t)\,. \label{eq:1p-averages}\\
    O_{\mathbf{p}a,\mathbf{p}a}(t) &=\left\langle \mathbf{p}a|\hat{O}(t)| \mathbf{p}a\right\rangle\,.
\end{align}
Similarly, expectation values of two-particle observables are obtained from the two-particle Green function 
\begin{align}
G^{(2),\alpha\beta}_{\mathbf{kpq}}(t_{+},t_{+},t_{-},t_{-})
&\equiv
\left(\frac{1}{\mathrm{i}\hbar}\right)^2
\left\langle
\hat{a}^{\dagger}_{\mathbf{k+q},\alpha}(t_{-})
\hat{a}^{\dagger}_{\mathbf{p},\beta}(t_{-})
\hat{a}_{\mathbf{p+q},\beta}(t_{+})
\hat{a}_{\mathbf{k},\alpha}(t_{+})
\right\rangle\,,
\end{align}
where $t_\pm$ denotes contour time variants on the forward and backward branch of the physical time $t$.

On the other hand, the two-time structure of the single-particle Green functions yields information on the single-particle spectrum via the spectral function
\begin{align}
    A_{\mathbf{p}a}(t,t')&= G^>_{\mathbf{p}a}(t,t')-G^<_{\mathbf{p}a}(t,t') = \nonumber\\
    &= G^{\mathcal{R}}_{\mathbf{p}a}(t,t')-G^{\mathcal{A}}_{\mathbf{p}a}(t,t')\,,
\end{align}
that gives access, among others, to the density of states, ionization energies, and electron affinities. 

In similar manner as for $G$, correlation and retarded/advanced components are defined for the selfenergy, the screened potential $W$ of the GW approximation, cf. Sec.~\ref{ss:gw}, or the T-matrix of the T-matrix selfenergy.

\subsection{Dynamical screening. GW selfenergy}\label{ss:gw}
As in the classical case, we devote special attention to electron-electron scattering with dynamical screening effects included, as this is of particular importance for plasmas, see also Sec.~\ref{ss:screening}.  For quantum plasmas this corresponds to the quantum Lenard-Balescu equation (LBE), cf. Sec.~\ref{ss:ble} which, however, applies only to weakly nonideal plasmas. The generalization to nonideal plasmas requires to restore total energy conservation which is achieved with non-Markovian quantum kinetic equations \cite{bonitz_qkt}. The corresponding improvment of the LBE is given by GW selfenergies. The $GW$ approximation goes back to Hedin~\cite{hedin_new_1965} and is the standard approach to quasiparticle band structures in condensed-matter physics, for reviews see Refs.~\cite{aryasetiawan_lessbgreaterlessigreatergwlessigreaterlessbgreatermethod_1998,RevModPhys.74.601,martin_reining_ceperley_2016}. Equilibrium $GW$ self-energies were recently also used to improve Kubo--Greenwood conductivities of warm dense matter by including electron--electron scattering~\cite{robinson_arxiv_2026}, cf. Sec.~\ref{ss:lr-tddft}. The screened potential $W$ obeys an integral equation (Dyson equation), Eq.~\eqref{eq:dyson-eq} and can be decomposed into a singular (bare Coulomb potential) and a non-singular (induced potential) part, $W_\mathbf{q}(z,z')\equiv w_\mathbf{q}\delta_C(z,z') + \tilde{W}_\mathbf{q}(z,z')$. The complete set of equations for the time-evolution of $G$ in the $GW$ approximation, for a uniform quantum plasma, is given by (the equation is defined on the Keldysh contour)
\begin{align}
    \mathrm{i}\hbar \frac{\partial}{\partial z}G_{\mathbf{p}a}(z,z')&-h^F_{\mathbf{p}a}(z)G_{\mathbf{p}a}(z,z')\,
    = \delta_C(z,z')+\int d\bar{z}\, \Sigma^{\rm GW}_{\mathbf{p}a}(z,\bar{z})G_{\mathbf{p}a}(\bar{z},z')\,,\\
    h^\mathrm{F}_{\mathbf{p}a}(z)&=\tfrac{p^2}{2m_a}\pm \mathrm{i}\hbar \sum_{\mathbf{q}}w_\mathbf{q}Z_a^2 G_{\mathbf{p}-\mathbf{q},a}(z,z^+)\,,\\
    \Sigma^{\rm GW}_{\mathbf{p}a}(z,z')&=\mathrm{i}\hbar Z_a^2\sum_{\mathbf{q}}G_{\mathbf{p}-\mathbf{q},a}(z,z'^+)\,\tilde{W}_\mathbf{q}(z,z')\,,\\
    \tilde{W}_{\mathbf{q}}(z,z')&=\pi_{\mathbf{q}}(z,z')(w_{\mathbf{q}})^2 + w_\mathbf{q}\int_C d\bar{z} \,\pi_\mathbf{q}(z,\bar{z})\,\tilde{W}_\mathbf{q}(\bar{z},z')\,,
    \label{eq:dyson-eq}
    \\
    \pi_\mathbf{q}(z,z')&=\mathrm{i}\hbar\sum\limits_{\mathbf{k},b}\pm \,Z_b^2G_{\mathbf{k}+\mathbf{q},b}(z,z')\,G_{\mathbf{k}b}(z',z)\,.
\end{align}
All momentum sums are convolutions allowing for efficient computation using fast Fourier transform routines. 
The Dyson equation \eqref{eq:dyson-eq}
 directly incorporates screening dynamics, such as the build-up of the inverse dielectric function $\epsilon^{-1}$ on the time-scale of a few plasma periods which can be observed when the plasma is rapidly created or excited, e.g. by a short laser pulse \cite{banyai_prl_98_PhysRevLett.81.882,PhysRevB.62.7179,kwong_prl_00}, and was confirmed experimentally for electron-hole plasmas in semiconductors \cite{leitenstorfer_nature_2001}.
The GW approximation reduces to the direct Second-Order Approximation (SOA, 2B in Fig.~\ref{fig:sigmas}) if, in Eq.~\eqref{eq:dyson-eq}, the time integral is neglected. 

The screened potential $W$ is directly related to the dynamically screened potential and the dielectric function of plasma theory \cite{bonitz_qkt} that was discussed in Sec.~\ref{ss:ble}. To establish the relevant relation we consider the equation of motion (Dyson equation) of the retarded component of Eq.~\eqref{eq:dyson-eq}, using relations (\ref{eq:gless}), (\ref{eq:ggreater}) and  (\ref{eq:gra}),
\begin{align}
   W_{\mathbf{k}}^{\mathcal{R}/\mathcal{A}}(t_1, t_2) &= w_{\mathbf{k}} \delta(t_1-t_2) +
w_{\mathbf{k}}\,\int_{-\infty}^{\infty} d{\bar t}
\, \pi_{\mathbf{k}}^{\mathcal{R}/\mathcal{A}}(t_1,{\bar t})\,
W_{\mathbf{k}}^{\mathcal{R}/\mathcal{A}}({\bar t},t_2),\quad
\label{vsra-tt_p_dyn}
\\
\pi_{\mathbf{k}}^{\mathcal{R}/\mathcal{A}}(t_1, t_2) &= \pm \Theta\Big(\pm(t_1-t_2)\Big)\,
\{\pi_{\mathbf{k}}^>(t_1, t_2)-\pi_{\mathbf{k}}^<(t_1, t_2)\},
\label{pira-tt_p_dyn}
\\
\pi_{\mathbf{q}}^{\gtrless}(t_1, t_2) &=i\hbar\sum\limits_{\textbf{k}'\,b} \pm Z_b^2
G^{\gtrless}_{\textbf{k}'+\textbf{q},b}(t_1, t_2)\,
G^{\lessgtr}_{\textbf{k}',b}(t_2, t_1).
\label{pi>/<_p_dyn}
\\
\varepsilon_{\mathbf{k}}^{-1,\mathcal{R}/\mathcal{A}}(t_1, t_2) &= \frac{ W_{\mathbf{k}}^{\mathcal{R}/\mathcal{A}}(t_1, t_2) }{w_{\mathbf{k}}} = \delta(t_1-t_2) + \frac{\tilde{W}^{\mathcal{R}/\mathcal{A}}_\mathbf{k}(t_1,t_2)}{w_\mathbf{k}}\,.
\label{eps_ra_dyn}
\end{align}
To establish the connection to the Lindhard (RPA) polarization \eqref{eq:pi_rpa} and dielectric function \eqref{eq:eps_rpa}, we introduce center of mass and relative times, as defined in Eq.~\eqref{eq:com-rel-times}. If the plasma is in equilibrium or only slowly evolving (on the scale of a plasma period $2\pi/\omega_{pl}$), the dependence on $T$ can be neglected. Then, only the $\tau$-dependence remains, and Eq.~\eqref{vsra-tt_p_dyn} can be solved by Fourier transformation yielding
\begin{align}
   W_{\mathbf{k}}^{\mathcal{R}/\mathcal{A}}(\omega) &=\frac{w_\mathbf{k}}{1-w_\mathbf{k}\pi^{\mathcal{R}/\mathcal{A}}_\mathbf{k}(\omega)} \equiv \frac{w_\mathbf{k}}{\varepsilon^{\mathcal{R}/\mathcal{A}}_\mathbf{k}(\omega)}=
w_{\mathbf{k}}\, \varepsilon_{\mathbf{k}}^{-1,\mathcal{R}/\mathcal{A}}(\omega) \,,
\end{align}
in agreement with the definitions of Sec.~\ref{ss:screening}.
If the two-time Green function is approximated using the free GKBA (cf. Sec.~\ref{ss:gkba}), one recovers, for the retarded polarization (\ref{pira-tt_p_dyn}) Lindhard's formula, Eq.~\eqref{eq:pi_rpa} \cite{lindhard54}. Going beyond this limit, the full two-time structure gives access to the plasmon spectrum of a correlated, nonequilibrium plasma \cite{kwong_prl_00}.

\subsection{Generalized Kadanoff-Baym ansatz and G1--G2 scheme}\label{ss:gkba}
The two-time KBE have been successfully solved for dense plasmas, e.g. \cite{bonitz-etal.97pre, semkat_99_pre} providing important insight into quantum and many-body effects on short time scales. However, propagating the equations for $G^\gtrless(t,t')$ in the two-time plane and evaluating the memory integrals in the collision terms of Eq.~\eqref{eq:kbe} results in an unfavorable cubic scaling of the CPU time with the number of time steps $N_{\rm t}$. This computational overhead of the KBE for the two-time Green functions $G^\gtrless(t,t')$ can be significantly reduced when the simulations are restricted to the time diagonal, $t=t'$. However, the collision integrals still involve Green functions depending on two times,
\begin{align}
    \mathrm{i}\hbar\frac{d}{dt}G^\gtrless_{\mathbf{p}a}(t,t)&=I_{\mathbf{p}a}(t)+I^*_{\mathbf{p}a}(t)\,,\\
    I_{\mathbf{p}a}(t)&=\int_{t_0}^t \Sigma^>_{\mathbf{p}a}(t,\bar t)G^<_{\mathbf{p}a}(\bar t,t)-\Sigma^<_{\mathbf{p}a}(t,\bar t)G^>_{\mathbf{p}a}(\bar t,t)d\bar t\,,
\end{align}
which need to be reconstructed from their values on the time diagonal. While $\mathrm{Re}(I)$ determines the changes of the distribution, $\mathrm{Im}(I)$ determines the correlational interaction energy,
  
A successful approximate solution for the two-time dependence of $G^\gtrless$ is
 the Generalized Kadanoff Baym ansatz (GKBA) proposed by Lipavsky \textit{et al.} \cite{lipavsky_generalized_1986}, 
\begin{align}
    G^\gtrless_{\mathbf{p}a}(t,t')=\mathrm{i}\hbar\left(G^\mathrm{R}_{\mathbf{p}a}(t,t')G^\gtrless_{\mathbf{p}a}(t') - G^\gtrless_{\mathbf{p}a}(t)G^\mathrm{A}_{\mathbf{p}a}(t,t')\right)\,,\label{eq:gkba}
\end{align}
where we denoted $G^\gtrless_{\mathbf{p}a}(t) \equiv G^\gtrless_{\mathbf{p}a}(t,t)$. Equation \eqref{eq:gkba} still involves Green functions depending on two times, so the next step, is to compute them approximately. 

The decoupling finally is achieved by approximating $G^{\mathrm{R}/\mathrm{A}}$ by noninteracting propagators (this leads to the free GKBA) or by Hartree--Fock propagators which results in the HF-GKBA,
\begin{align}
    G^{\mathrm{R}/\mathrm{A}}_{\mathbf{p}a}(t,t') &=\pm\frac{1}{\mathrm{i}\hbar}\Theta[\pm(t-t')]\exp\left(\frac{1}{\mathrm{i}\hbar}\int_{t'}^t d\bar{t}\, h^\mathrm{F}_{\mathbf{p}a}(\bar{t})\right)\,,\label{eq:fock-prop}\\
    h^\mathrm{F}_{\mathbf{p}a}({t}) &= \frac{p^2}{2m_a} \pm \mathrm{i}\hbar Z_a^2\sum_{\mathbf{q}} w_\mathbf{q}G^<_{\mathbf{p}-\mathbf{q},a}(t)\,.
    \label{eq:fock-energy}
\end{align}
For spatially uniform plasmas the Hartree mean field vanishes and only the Fock term remains in the propagator. The free GKBA corresponds to neglecting the second term in Eq.~\eqref{eq:fock-energy}. The reduction of the dynamics to the time diagonal reduces the CPU time scaling significantly, from $\mathcal{O}(N_{\rm t}^3)$ to $\mathcal{O}(N_{\rm t}^2)$. This is important, in particular, for long simulations. 

The GKBA concept was broadly applied to uniform systems, such as dense plasmas \cite{kremp_99_pre,kremp_cpp_01,bonitz_99_cpp,haberland_01_pre} and semiconductors, e.g.,  \cite{bonitz-etal.96jpcm,banyai_prl_98_PhysRevLett.81.882,kwong-etal.98pss}, to strongly correlated lattice systems \cite{balzer-book, hermanns_hubbard_2014}, transient photoabsorption of atoms and charge migration in molecules \cite{perfetto_pra_15,perfetto_jctc_19} and small Hubbard clusters \cite{bonitz_cpp13,balzer_jpcs13}, for a recent overview, see Ref.~\cite{bonitz_pssb23}. NEGF-based first-principles approaches for realistic band structures of solids and molecules have also been developed~\cite{Attaccalite_2011,sangalli_epl_2015,perfetto_cheers_2018}; they bring GKBA and related ideas to real materials and are complementary to the TDDFT approaches of Sec.~\ref{s:tddft}.

However, the CPU time gain mentioned above is only achieved for second order Born selfenergies. In contrast, the GW or T-matrix selfenergies involve additional time integrations (e.g., in the Dyson equation or in the Lippmann-Schwinger equation), so there the scaling remains $\mathcal{O}(N_{\rm t}^3)$. This strongly restricts the use of the GKBA to cases where strong coupling effects or/and dynamical screening are not important.

\begin{figure}
    \centering
    \includegraphics[width=0.7\linewidth]{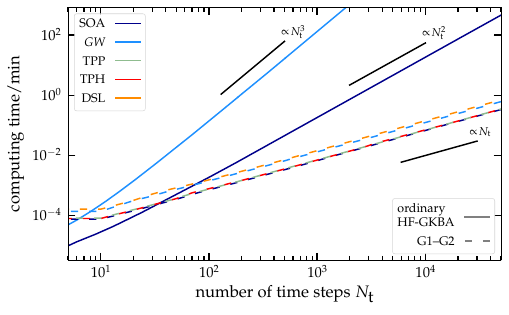}
    \caption{CPU time scaling of various quantum kinetic equations and selfenergy approximations. Two-time KBE scale cubically, the standard (``ordinary'') HF-GKBA (full lines) scales quadratic for SOA selfenergy but cubically for GW. Remarkably, the G1--G2 scheme (dashes) achieves linear scaling for all selfenergies, including GW, T-matrix and DSL. Figure 
 reproduced with permission from Joost et al., Phys. Rev. B \textbf{101}, 245101  (2020). Copyright 2020 Authors, licensed under a Creative Commons Attribution (CC BY) license.}
    \label{fig:time-scaling}
\end{figure}

This CPU time scaling bottleneck has recently been solved by eliminating the memory integral. This is achieved by avoiding the use of the selfenergy in the collision integral of the KBE (\ref{eq:kbe}), and by re-introducing the two-particle Green function, as in Eq.~\eqref{eq:msh}. Together with the HF-GKBA this leads to two coupled time local equations for $G^<(t)$ and $\mathcal{G}(t)$ -- the G1--G2 scheme \cite{bonitz_qkt,schluenzen_prl_20}. It could be verified that the G1--G2 scheme exhibits linear CPU time scaling with the number of time steps, except for a very short initial phase \cite{joost_prb_20}, as is illustrated in Fig.~\ref{fig:time-scaling}. Remarkably, this is achieved not only for SOA selfenergies but also for infinite diagram summations, such as GW and T-matrix. And even the dynamically screened ladder approximation has become feasible under nonequilibrium conditions, for the first time \cite{joost_prb_20,joost_prb_22} and scales linearly as well.

\subsection{GW-G1--G2 approach for a quantum plasma}
Within the G1--G2 scheme, the equations of motion in the $GW$ approximation have the form (we omit the time arguments; all quantities are evaluated at the same time $t$)
\begin{align}
    I_{\mathbf{p}a}(t)&=\pm \mathrm{i}\hbar \sum\limits_{\mathbf{kq}}\sum\limits_{b} w_\mathbf{q}^{ba}\mathcal{G}^{ba}_{\mathbf{kpq}}(t)\,,\\
    \mathrm{i}\hbar \frac{d}{dt}\mathcal{G}^{ba}_{\mathbf{kpq}}&-\hbar\omega_{\mathbf{kpq}}^{ba}\mathcal{G}^{ba}_{\mathbf{kpq}}=\Psi^{ba}_{\mathbf{kpq}}+\Pi^{ba}_{\mathbf{kpq}}\,,\label{eq:G2eom}
\end{align}
where the single-particle energy contribution is given by
\begin{align*}
    \hbar\omega_{\mathbf{kpq}}^{ba}&=\hbar\omega^a_{\mathbf{pq}}-\hbar\omega^b_{\mathbf{kq}}\,,
    \quad \mbox{with}\quad
    \hbar\omega^{a}_{\mathbf{pq}}=h^\text{F}_{\mathbf{p}+\mathbf{q},a}-h^\text{F}_{\mathbf{p},a}\,.
\end{align*}
The source term involves the polarization ``bubble'' (electron-hole pair excitation) $G^{F,\gtrless}$
\begin{align*}
    \Psi^{ba}_{\mathbf{kpq}}&=(i\hbar)^2 w_{|\mathbf{q}|}^{ba}\left(\Phi_{\mathbf{kpq}}^{>,ba}-\Phi_{\mathbf{kpq}}^{<,ba}\right)\,,\\[1ex]
    \Phi^{\gtrless,ba}_{\mathbf{kpq}}&={G}^{\mathrm{F},\gtrless}_{\mathbf{kq}a} {G}^{\mathrm{F},\lessgtr}_{\mathbf{pq}b}\,,\quad \mbox{with}\quad
    {G}^{F,\gtrless}_{\mathbf{kq}a}=G^\gtrless_{\mathbf{k}a}G^\lessgtr_{\mathbf{k}+\mathbf{q},a}\,,
\end{align*}
and the polarization term is given by
\begin{align*}
    \Pi^{ba}_{\mathbf{kpq}}&=\pi_{\mathbf{kpq}}^{(2),ba}-\pi_{\mathbf{kpq}}^{(1),ba}\,,\\[1ex]
    \pi^{(1),ba}_{\mathbf{kpq}}&=\pm(i\hbar)^2 Z_b w_q\left[{G}^{\mathrm{F},>}_{\mathbf{kq}b}-{G}^{\mathrm{F},<}_{\mathbf{kq}b}\right]\sum_{\tilde{\mathbf{k}}\tilde{b}}Z_{\tilde{b}} \mathcal{G}_{\tilde{\mathbf{k}}\mathbf{pq}}^{\tilde{b}a}\,,\\
    \pi^{(2),ba}_{\mathbf{kpq}}&=\pm(i\hbar)^2 Z_a w_q\left[{G}^{\mathrm{F},>}_{\mathbf{pq}a}-{G}^{\mathrm{F},<}_{\mathbf{pq}a}\right]\sum_{\tilde{\mathbf{p}}\tilde{a}}Z_{\tilde{a}} \mathcal{G}_{{\mathbf{k}}\tilde{\mathbf{p}}\mathbf{q}}^{b\tilde{a}}\,.
\end{align*}
The GKBA also offers an alternative to the integral equation \eqref{eq:dyson-eq} for $\tilde{\epsilon}^{-1,\mathcal{R}}=\tilde{W}^{\mathcal{R}}_q/w_q$, by propagating a density response function $\chi^\mathcal{R}$ which depends on two momenta \cite{schroedter_cmp_22,schroedter_23,schroedter_pssb23}, for a discussion and the three-momenta version, see Sec.~\ref{ss:qfa}:
\begin{align} 
\label{eq:g1g2eps}
    \mathrm{i}\hbar\frac{d}{dt}\chi^{\mathcal{R}}_{\mathbf{kq}a}(t\geq t') 
    = -\hbar\omega_{\mathbf{kq}a}\, \chi^{\mathcal{R}}_{\mathbf{kq}a}(t, t') 
    \mp (\mathrm{i}\hbar)^2\, Z_a w_q \left[ G^{\mathrm{F},>}_{\mathbf{kq}a}(t)-G^{\mathrm{F},<}_{\mathbf{kq}a}(t) \right] \sum_{\mathbf{r}b}Z_b \chi^{\mathcal{R}}_{\mathbf{rq}b}(t,t')\,,
\end{align}
from which the standard inverse dielectric function is recovered via 
\begin{align*}
    \tilde{\varepsilon}^{-1,\mathcal{R}}_\mathbf{q}(t,t')=w_q\sum_{\mathbf{k}a} Z^2_a\chi^{\mathcal{R}}_{\mathbf{kq}a}(t,t')\,.
\end{align*}
These equations also hold for the $\gtrless$-components, but their initial value at $t=t'$ requires knowledge of $\mathcal{G}(t)$. For the retarded component, the initial value is given by
\begin{align*}
    \chi^{\mathcal{R}}_{\mathbf{kq}a}(t,t)
    &=\pm i\hbar\, \left[{G}^{\mathrm{F},>}_{\mathbf{kq}a}(t)-{G}^{\mathrm{F},<}_{\mathbf{kq}a}(t)\right]\,.
\end{align*}
This approach is, just as the G1--G2 scheme, advantageous for long time propagations.

\begin{figure}[ht]
    \centering
    \includegraphics[width=\textwidth]{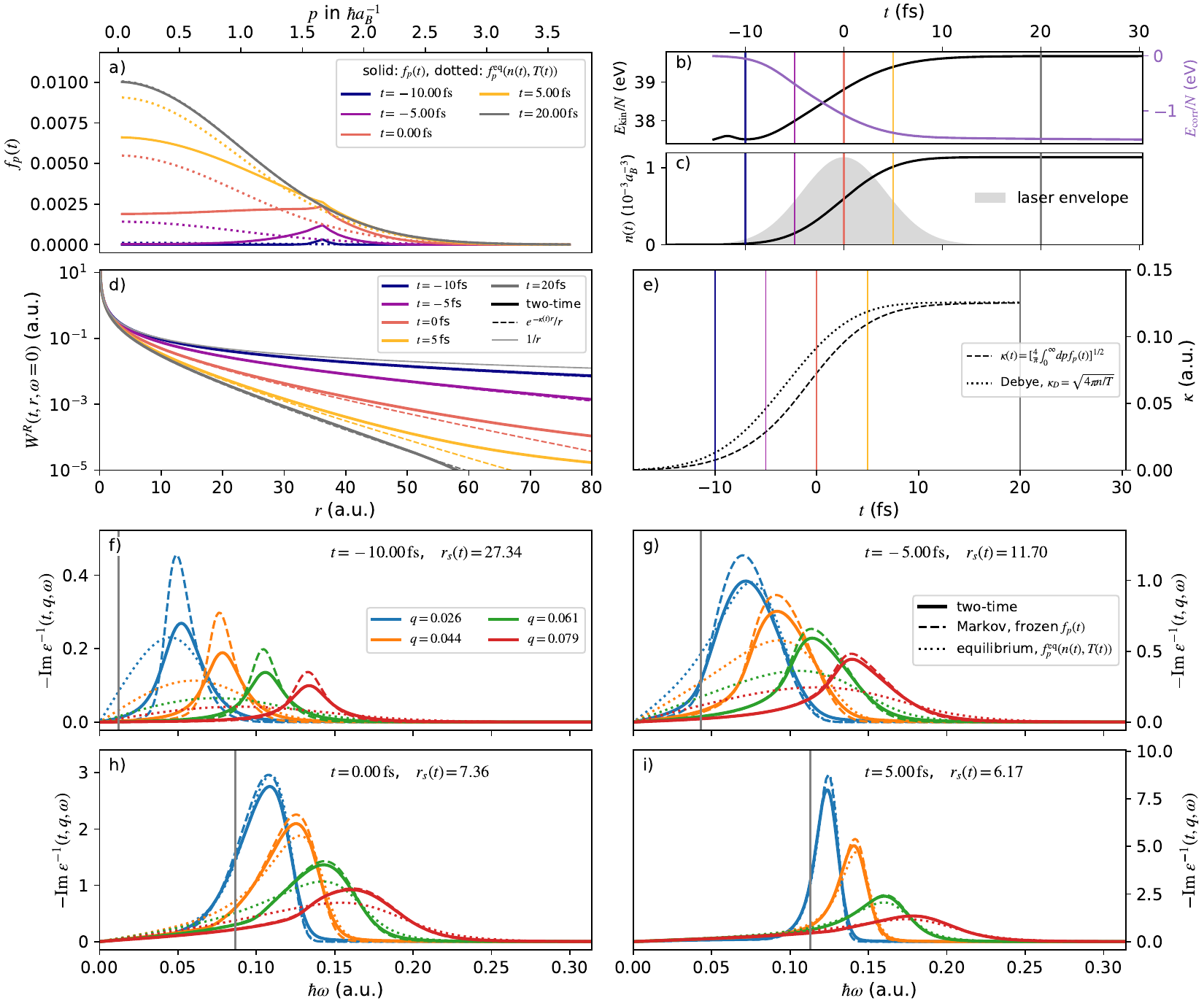}
    \caption{Laser excitation and heating of cryogenic hydrogen with a pulse [the envelope is shown in part c)] of photon energy $50\,\mathrm{eV}$, FWHM of $10\,\mathrm{fs}$, and peak intensity of $1\cdot 10^{15}\,\mathrm{W}\,\mathrm{cm}^{-2}$. a) time-dependent electron distribution function $f_{\mathbf{p}}$ -- the electrons are ``born'' with a finite momentum and quickly relax towards a Fermi-like distribution. b): time-dependent kinetic and correlation (right axis) energy, c): time-dependent density. d): instantaneous screened potential at $\omega=0$ for different times compared  to the nonequilibrium Debye potential (dashed) and Coulomb potential (grey).  e): Time evolution of the screening parameter - Debye vs. nonequilibrium screening, Eq.~\eqref{eq:kappa_neq}. f-i) time evolution of the loss function (plasmon spectral function) $-\mathrm{Im}\,\varepsilon^{-1}(T,q,\omega)$ obtained via Eq. \eqref{eq:epsGauss}. The figures show the build up of the plasmon spectrum (peaks) over time [see also Sec.~\ref{ss:corr-eq}]. The different line styles highlight different computational methods: full two-time, Eq. \eqref{eq:g1g2eps}, RPA using the nonequilibrium distribution $f(t)$, and RPA using the Fermi distribution with the same particle density and kinetic energy. The three methods differ most at early times, where the system changes rapidly and agree more with each other as the system approaches equilibrium Fermi distribution.}
    \label{fig:G1G2_DynScreening}
\end{figure}

\subsection{Numerical illustration: Electron thermalization and buildup of plasmon spectrum}\label{ss:plasmon-buildup}
An example calculation employing the equations from the previous sections\footnote{Stabilized with a diffusion term, cf. Ref. \cite{makait_cpp_25}} that illustrates the formation of correlations and of the plasmon spectrum [the fastest time scale that was discussed in Sec.~\ref{ss:corr-eq}]
is demonstrated in Fig.~\ref{fig:G1G2_DynScreening}, where the setup roughly resembles the FLASH experiment performed by U. Zastrau \textit{et al.} in 2014, cf. \cite{zastrau_resolving_2014}. There, liquid cryogenic hydrogen was heated up by a laser pulse of photon energy $\hbar \omega_0=92\,\mathrm{eV}$ and FWHM $\sim 300\,\mathrm{fs}.$ Earlier Thomson scattering measurements at FLASH under similar
conditions had already shown that the hydrogen is driven into a strongly nonthermal state,
with electron and ion temperatures differing by more than two orders of magnitude
\cite{faeustlin_prl10}, which calls for a nonequilibrium description of the electron dynamics. An accurate quantum kinetic description would require a cylinder symmetric simulation (to account for the electric field direction of the laser) and the DSL selfenergy ($T$-matrix part for the initial bound states between electrons and protons, $GW$ part for the screening dynamics in the generated plasma). Current technical limitations only allowed an isotropic $GW$ modeling. However, earlier quantum kinetic simulations with Second-Order selfenergy have shown that isotropization of the distribution function happens on a shorter time scale than the radial relaxation \cite{binder-etal.97prb}, partly justifying isotropic modeling of the carrier generation. We model a laser pulse of the form
    \begin{align*}
        E(t)&=E_0\cos(\omega_0 t)\exp\left(-\frac{(t-t_0)^2}{2\tau^2}\right)\,,\\
        I(t)&=\frac{1}{2}I_0\exp\left(-\frac{(t-t_0)^2}{\tau^2}\right)\,,
    \end{align*}
by adding to the kinetic equation a  carrier generation term that is  given by
\begin{align*}
        \left.\frac{\partial f_p}{\partial t}\right|_\mathrm{laser} = & \;\tilde{\sigma}n_0 I_0 (1-f_p) \frac{1}{2\hbar^2\omega_0 \sqrt{\pi}}\times\\
        &\times \tau\exp(-[\{\epsilon_p+E_b\}/\hbar-\omega_0]^2\tau^2)\exp(-[t-t_0]^2/\tau^2)\,,
    \end{align*}
where $n_0$ is the density of hydrogen atoms in the sample, which is depleted over time, and $E_b$ is the binding energy. Here, we consider a laser pulse of photon energy $50\,\mathrm{eV}$, intensity FWHM of $10\,\mathrm{fs}$ and peak cycle-averaged intensity of $10^{15}\,Wcm^{-2}$. The absorption cross section is assumed to be $0.158\,\mathrm{Mb}$ at this photon energy, taken from Ref. \cite{verner_aas_95}, and using the definition of $\tilde{\sigma}$ in this formula, $\sigma=\tilde{\sigma}(\omega_0)\rho(\hbar\omega_0-E_b)$, yielding $\tilde{\sigma}=0.03413\,a.u.$. For these laser parameters, the Keldysh parameter \cite{keldysh_ionization_1965} at the peak is $\gamma=10.9$, indicating that the single-photon ionization picture is justified, and that strong-field effects do not yet matter.

Figure \ref{fig:G1G2_DynScreening} summarizes the result of this simulation. The electrons are excited with an initial kinetic energy of $50\,\mathrm{eV}-13.6\,\mathrm{eV}=37.4\,\mathrm{eV},$ corresponding to a peak in the momentum distribution at $1.636\,\hbar a_B^{-1}$. Given enough time, the peak relaxes towards a monotonous distribution. The relaxation becomes faster as more electrons are excited: the collision rate grows with the density $n$ at an almost constant mean energy, so that the relaxation time, obtained from the collision integral, scales as $t_\mathrm{rel}\sim 1/n$. It decreases from at $t_\mathrm{rel}\approx 10\,\mathrm{fs}$ at $t=-6\,\mathrm{fs}$ to $t_\mathrm{rel}\approx 3.6$ at the pulse maximum, and reaches $t_\mathrm{rel}\approx 3\,\mathrm{fs}$ after the pulse. In comparison to adiabatic TDDFT, cf. Fig. \ref{fig:tddft_thermalization}, the kinetic equations treat electron-electron collisions and therefore their relaxations, explicitly. TDDFT, on the other hand, gives a more realistic description of the material [e.g. band structure, ionic potential]. Both methods are therefore complementary. During the relaxation, negative correlation energy is built up while increasing the kinetic energy (correlational heating, \cite{bonitz-etal.97pre, gericke_jpa03}).

The loss function (negative imaginary part of $\varepsilon^{-1}$) builds up over time, as carriers are generated and relax towards a Fermi distribution. Three methods with different degrees of generality are shown: the full two-time result, RPA with the nonequilibrium distribution $f_{\mathbf p}(t)$ as input to Lindhard's formula, Eq.~\eqref{eq:RPA} (Markov, frozen), cf. Refs. \cite{gericke_prl11,CHAPMAN2012175}, and RPA with a Fermi distribution of the same density and kinetic energy (equilibrium). To mimic a measurement with a fully coherent Gaussian probe pulse centered at $t$, cf. Ref. \cite{freericks_09}, the two-time result is evaluated as
\begin{align}
    \varepsilon^{-1}(t,q,\omega) = 1 + \int_0^\infty \mathrm{d}\tau\, e^{-i\omega\tau}\, e^{-\frac{\tau^2}{4\tau_\mathrm{pr}^2}}
    \int \frac{\mathrm{d}T}{\sqrt{\pi}\,\tau_\mathrm{pr}}\, e^{-\frac{(T-t)^2}{\tau_\mathrm{pr}^2}}\, \varepsilon^{-1,\mathcal{R}}_q\!\left(T+\tfrac{\tau}{2},\, T-\tfrac{\tau}{2}\right)\,,\label{eq:epsGauss}
\end{align}
where $\varepsilon^{-1,\mathcal{R}}_q$ denotes the retarded inverse dielectric function without its instantaneous contribution $\delta(t_1-t_2)$, and $\tau_\mathrm{pr}=3.6\,\mathrm{fs}$ is the width of the probe field envelope, corresponding to an intensity FWHM of $2\sqrt{\ln 2}\,\tau_\mathrm{pr}\approx 6\,\mathrm{fs}$. The Markov and equilibrium spectra follow from Eq.~\eqref{eq:epsGauss} by replacing the
two-time response with a stationary one,
\begin{align}
\varepsilon^{-1,\mathcal{R}}_q\left(T+\tfrac{\tau}{2},T-\tfrac{\tau}{2}\right)\longrightarrow
\varepsilon^{-1,\mathcal{R}}_{\mathrm{RPA},q}[f(T),\tau]\,,    
\label{eq:eps-markov}
\end{align}
 i.e.\ the RPA response of the
momentum distribution $f_p(T)$ at the centre time (Markov), or of a Fermi--Dirac
distribution with the same density and kinetic energy (equilibrium). The $\tau$-integral
then yields the inverse of the familiar RPA dielectric function, Eq.~\eqref{eq:eps_rpa}, with the infinitesimal damping $i0$
replaced by a Gaussian broadening of width $1/\tau_\mathrm{pr}$ in frequency. The $T$-integral averages it over the duration of the probe pulse, exactly as for the two-time result. All three curves are thus subject to the same time and frequency resolution and remain directly comparable.

Differences are strongest in the early phase when only few carriers exist, and new ones are being generated, i.e., where $\frac{d}{dt}\log(n(t))$ is large. Panel d) of Fig. \ref{fig:G1G2_DynScreening} shows the build-up of static screening during the simulation. For nonequilibrium distributions, the static long-wavelength limit of the RPA yields a time-dependent screening parameter $\kappa(t)$, which simplifies to
\begin{align}
    \kappa^2(t)&= \frac{2}{\pi a_B}\sum_\sigma \int_0^\infty dp\ f_{p\sigma}(t)\,,\label{eq:kappa_neq}
\end{align}
which is Eq. \eqref{eq:kappa-noneq} in atomic units, resolved w.r.t. spin.

The loss functions from two-time simulations are essentially broadened versions of the Markov curves with instantaneous nonequilibrium distributions. The corresponding equilibrium loss functions have an entirely different shape. At these times the spectrum is not collective: the freshly ionized electrons occupy a thin shell in momentum space with radius $p=1.636\,\hbar a_B^{-1}$, whose particle--hole continuum is a narrow band of width $\hbar q^2/m$ centered at $\omega = qp/m$, far above the plasma frequency. The loss peak therefore appears close to $\omega = qp/m$, and its height grows with the density, while the equilibrium distribution with the same density and kinetic energy produces a broad, Landau-damped feature at lower frequencies. As the density increases, the peaks detach from the particle--hole continuum and approach the plasma frequency (vertical lines), signaling the formation of a plasmon. In this collective regime, the peak position depends only weakly on the details of the momentum distribution, and the three approaches come to agree for small wave numbers, even though the distribution is still far from equilibrium.

It should be noted that, especially at early times, the wave numbers shown are large compared to the inverse screening length of the dilute plasma: at $t=-10\,$fs ($r_s\approx 27$), the Debye wave number is $k_D\approx 0.013\,a_B^{-1}$, so that even the smallest wave number, $q\approx 0.026\,a_B^{-1}$, exceeds it by a factor of 2, and $q r_s \gtrsim 1$ for all $q$ shown. These wave numbers probe length scales below the mean interparticle distance, where no collective response can be expected. As the density increases, $k_D$ grows by almost an order of magnitude. A plasmon is defined as a mode where $\mathrm{Re}(\varepsilon)=0$. By that definition, at $t=5\,\mathrm{fs}$, the two smallest $q$ values contain a weakly-damped plasmon, the third a strongly-damped plasmon, and the largest $q$ remains an excitation of the electron-hole continuum.

\subsection{Numerical illustration: Time-resolved stopping of electron projectiles}\label{ss:t-dep-stopping}

Stopping of energetic ions or electrons is an important process in order to heat and excite dense plasmas. It is also one of the fundamental mechanisms considered for achieving inertial confinement fusion \cite{PhysRevLett.70.3059,BROWN2005237}. 
There has been remarkable progress in recent years \cite{PhysRevLett.114.215002,Cayzac2017,malko:2022,PhysRevLett.121.145001}, including first-principles RT-TDDFT simulations~\cite{kononov2024reproducibility,kononov2023trajectory,kononov2026nonlinear,kononov_prb_2020,kononov_anomalous_2021,ward_npj_2024}, cf. Sec.~\ref{ss:rt-tddft} and Fig.~\ref{fig:tddft_excitation}, but, nevertheless, high uncertainties remain for stopping under warm dense matter conditions, for a recent overview, see Ref.~\cite{malko_ppcf_26}.

\begin{figure}
    \centering
    \includegraphics[width=\linewidth]{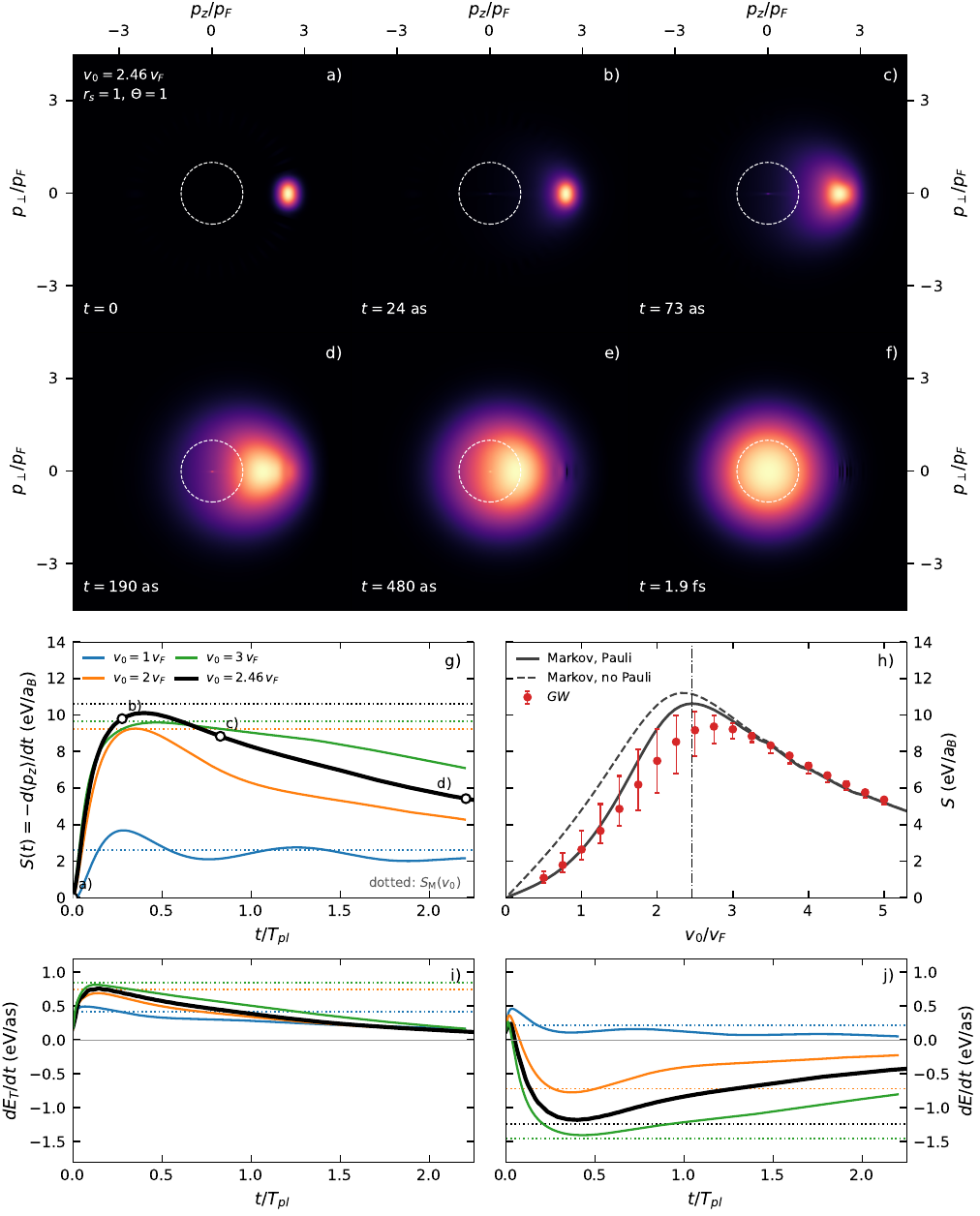}
    \caption{$GW$ stopping simulations with electron projectiles. Panels a) to f) show the time evolution of a Gaussian projectile distribution starting with $\sigma_p=0.075\,p_F$, and with mean velocity $v_0$ at the Bragg peak (vertical line in panel h)). The dotted circle is the Fermi sphere of the target. The equilibration consists of two simultaneous parts: broadening (heating) of the beam, and stopping of the drift $p_z$, panel g). The time-dependent stopping power does not converge to the Markovian value, cf. Eq. \eqref{eq:StopMarkovPauli}, since relaxation time and correlation time are on the same scale for electrons. Panel h) demonstrates the effect of Pauli blocking in the Markovian stopping formula, and the non-Markovian and broadening effects ($GW$, red). The values and  error bars represent the mean and standard deviation of the time-dependent values between $t=0.25\,T_\mathrm{pl}$ and $t=1.25\,T_\mathrm{pl}$. Panels i) and j) show the rate of change of thermal and total energy of the projectiles. All curves start positive in panel j), where kinetic energy of projectiles increases due to correlation induced heating. We characterize the isotropization of the beam by the decay of the mean direction cosine, $\langle\cos\theta\rangle=\int d^3p\,(p_z/p)\,f(\mathbf{p},t)\big/\!\int d^3p\,f(\mathbf{p},t)$. The decay is not a single exponential, and its early part depends on the initial momentum. For the simulation shown, $\langle\cos\theta\rangle$ reaches $1/e$ after $5.4\,T_\mathrm{pl}$ and then decays exponentially with $t_{\mathrm{iso}}\approx4.0\,T_\mathrm{pl}$, independent of $v_0$. In hydrogen (not shown), electron--proton scattering isotropizes the beam faster: $\langle\cos\theta\rangle=1/e$ is reached after $2.5\,T_\mathrm{pl}$, and the decay time drops to $t_{\mathrm{iso}}\approx1.4\,T_\mathrm{pl}$. The energy transfer is barely affected (within $3\,\%$).}
    \label{fig:GWStopping}
\end{figure}

In kinetic theory, stopping can be modeled by solving the kinetic equation for a projectile distribution $f^p$ in the presence of a target distribution, which represents the plasma background. The projectile distribution starts with a sharp peak, corresponding to a well-defined projectile velocity. Since $f^p$ offers insight into time-dependent observables, its time-derivative can be used to deduce the stopping power. 
By using the Lenard-Balescu kinetic equation, Eq. \eqref{eq:I_LB}, one obtains \cite{Gericke_pre_99}
\begin{align}
S_M(v)=-\frac{\partial \langle E\rangle}{\partial x}&=\frac{2Z^2e^2}{\pi\hbar v^2}\int_0^\infty \frac{\mathrm{d}k}{k}\int_{\omega_-}^{\omega_+}\mathrm{d}\omega\,
\mathrm{Im}\,\varepsilon^{-1}_k(\omega)\,n_B(\hbar\omega)\Big(\hbar\omega-\frac{\hbar^2k^2}{2m_p}\Big)\,\label{eq:StopMarkov}
\end{align}
with the substitution $\hbar\omega=\hbar\mathbf{k}\cdot\mathbf{v}+\hbar^2k^2/2m_a$, i.e., the energy gained by the projectile, and with the integration boundaries $\hbar\omega_\pm=k^2/2\hbar m_\alpha\pm kv$. This formula neglects Pauli-blocking that can occur if the  target contains the same particles as the projectile. The ion distribution of the target is much less degenerate than its electron part, so for ion projectiles, this assumption is met.
To account for this effect, e.g. for electron stopping, we include the Pauli-blocking factor of the final projectile states in the quantum Lenard--Balescu collision integral, Eq.~\eqref{eq:I_LB}. Assuming a sharp projectile velocity and a target in equilibrium, this yields
\begin{align}
S_M(v)=-\frac{\partial \langle E\rangle}{\partial x}&=\frac{2Z^2e^2}{\pi\hbar v^2}\int_0^\infty \frac{\mathrm{d}k}{k}\int_{\omega_-}^{\omega_+}\mathrm{d}\omega\,
\mathrm{Im}\,\varepsilon^{-1}_k(\omega)\,n_B(\hbar\omega)\Big(\hbar\omega-\frac{\hbar^2k^2}{2m_p}\Big)\nonumber\\
&\qquad\times\Big[1-f^t\Big(\frac{m_p v^2}{2}+\hbar\omega\Big)\Big]\,,\label{eq:StopMarkovPauli}
\end{align}
where $f^t$ is the distribution function of the target electrons parametrized over the kinetic energy,
\begin{align}
    f^t(E)=\frac{1}{e^{(E-\mu)/k_BT}+1}\,.
\end{align}
If the target consists of degenerate electrons, the states that the projectile could scatter into (primarily small transfer momenta $\mathbf{q}$) are already partially occupied, and the scattering rates are, therefore, reduced. Figure~\ref{fig:GWStopping} shows a solution of the $GW$ equations from Sec.~\ref{ss:gw}, cf. Refs. \cite{makait_cpp_23,makait_cpp_25} for earlier solutions in 1D, and compares the stopping power from time-dependent simulations to the static formulas that were mentioned above. It shows that these formulas do not capture the stopping dynamics of light particles: Stopping happens on shorter time scales where retardation does play a role, and the beam quickly broadens, indicating significant thermalization during stopping of the drift component. A similar transient build-up of the stopping power was found for classical plasmas in time-dependent linear response \cite{seele_pre_98} and in molecular dynamics simulations \cite{zwicknagel_physrep_99,bernstein_19}, where the latter also showed that a stationary stopping power is only well defined if the projectile-plasma collision frequency is small compared to the plasma frequency. For ion projectiles, the quantum-mechanical first-principles counterpart is visible in the RT-TDDFT results of Fig.~\ref{fig:tddft_excitation}, where the instantaneous stopping force exhibits an initial transient during the first {\AA}ngstr\"om of the trajectory; pre-equilibrium stopping and charge capture were analyzed with RT-TDDFT in Ref.~\cite{kononov_prb_2020}. Electron projectiles described as quantum wave packets, similar to the Gaussian projectile distributions in Fig.~\ref{fig:GWStopping}a)--f), were recently studied with RT-TDDFT for graphene, where quantum reflection leads to sizable differences in the energy loss and, in particular, in backscattering compared to a classical point-charge description~\cite{yao_npj_2026}.

\subsection{Outlook. Quantum fluctuations approach for dense plasmas}\label{ss:qfa}

The $GW$-G1--G2 scheme of Sec.~\ref{ss:gkba} captures the build-up of dynamical screening, cf. Fig.~\ref{fig:G1G2_DynScreening}, but it is associated with significant numerical costs. For a uniform plasma, the correlation function $\mathcal G^{ab}_{\mathbf{kpq}}$ has to be stored and propagated for all momentum triples, which limits the accessible momentum resolution and propagation times. Moreover, the scheme is formulated on the time diagonal, so that two-time quantities such as the density response function or the dynamic structure factor, which are the quantities probed in the experiments of Sec.~\ref{s:experiments}, require a separate propagation, cf. Eq.~\eqref{eq:g1g2eps}. The quantum fluctuations approach \cite{schroedter_cmp_22,schroedter_23,schroedter_pssb23,schroedter_cpp_24} addresses both issues. It is the quantum generalization of Klimontovich's classical fluctuations approach of Sec.~\ref{ss:ble}, in which the microscopic phase-space density $N_a$ is replaced by the operator of the single-particle Green function, $\hat G^\gtrless$, i.e., a product of two field operators, and the single-particle fluctuations $\delta N_a$ by the fluctuation operator $\delta\hat G=\hat G^\gtrless-G^\gtrless$. As in the classical case, the fluctuations are random quantities whose statistics are fixed by the initial state, and the EOM for $\delta\hat G$ follows directly from the Heisenberg equation of the field operators. The correspondence extends to the two-particle level. The equal-time correlation function of two fluctuation operators decomposes, in analogy
to Eq.~\eqref{eq:ble-gamma-decomp}, into a source contribution, which is now given by particle-hole pairs of fermions (bosons), and the correlated part $\mathcal G$ of the two-particle Green function, i.e., the same quantity that is propagated in the G1--G2 scheme. The quantum analogue of the polarization approximation of Sec.~\ref{ss:ble}, i.e., the linearization of the EOM for $\delta\hat G$, reproduces the $GW$ approximation of the G1--G2 scheme and, in the limit $t_0\to-\infty$, the quantum LBE of Sec.~\ref{ss:kin-eq:lb}. 

In the following, we summarize the formalism for a uniform quantum plasma and then discuss the general properties of the approach that are relevant for dense plasmas.
The recently developed quantum fluctuations approach is centered around fluctuation operators that contain products of two field operators
\begin{align}
    \delta \hat{G}^{\mathbf{q}}_{\mathbf{p}a}(t) =\hat{G}^\gtrless_{\mathbf{p}a,\mathbf{p+q}a}(t)- G^\gtrless_{\mathbf{p}a}(t) \delta_{\mathbf{q}0}\,,
    \label{eq:delta-g-momentum}
\end{align}
Correlation effects are here represented by expectation values of products of fluctuation operators which give rise to generalized susceptibilities
\begin{align}
    \chi^{>,ab}_{\mathbf{kpq}}(t,t') &= -\mathrm{i}\hbar\left\langle \delta\hat{G}^\mathbf{q}_{\mathbf{k}a}(t) [\delta\hat{G}^{\mathbf{q}}_{\mathbf{p}b}(t')]^\dagger \right\rangle,\\
        \chi^{<,ab}_{\mathbf{kpq}}(t,t') &= -\mathrm{i}\hbar\left\langle [\delta\hat{G}^{\mathbf{q}}_{\mathbf{p}b}(t')]^\dagger \delta\hat{G}^\mathbf{q}_{\mathbf{k}a}(t) \right\rangle\,.
\end{align}
Further, the following relation between the single-time XC function and the correlated part of the two-particle Green function holds,
\begin{align}
    \chi^{\gtrless,ab}_{\mathbf{kpq}}(t,t) &= \pm\mathrm{i}\hbar\, \delta_{ab} \delta_{\mathbf{kp}} G^\gtrless_{\mathbf{k}a}(t) G^\lessgtr_{\mathbf{k}+\mathbf{q},a}(t) + \mathrm{i}\hbar\,\mathcal{G}^{ab}_\mathbf{kpq}(t).\label{eq:qfa-chi-tt}
\end{align}
Other components, such as the Keldysh (``K'') and the Delta (``$\Delta$'') component, are derived from this, via
\begin{align}
    \chi^\mathrm{K}&=\chi^>+\chi^<\,,\\
    \chi^\Delta&=\chi^>-\chi^<\,.
\end{align}
In this formalism, the exchange-correlation collision integral is given by
\begin{align}
    I_{\mathbf{p}a}(t)&=\pm \frac{1}{2} \sum\limits_{\mathbf{kq}}\sum\limits_{b} Z_aZ_b\, w_\mathbf{q}\,\chi^{\mathrm{K},ba}_{\mathbf{kpq}}(t,t)\,,
\end{align}
similarly to the G1--G2 scheme, but also contains Fock exchange contributions (which evoke trivial dynamics in uniform systems). The fluctuation approach allows constructing selfenergy approximations which are related to those in the G1--G2 scheme, but have cleaner analytic properties.

In $\delta GW$, the equations of motion for $\chi$ (all components, since the equation is linear) are given by [note that the $\mathbf{p}b$-trace of the first equation yields Eq. \eqref{eq:g1g2eps}]
\begin{align}
    \mathrm{i}\hbar\partial_t \chi^{ab}_{\mathbf{kpq}}(t,t')&=-\hbar\omega^a_{\mathbf{kq}}\chi^{ab}_{\mathbf{kpq}}(t,t') \pm \mathrm{i}\hbar\, Z_a w_\mathbf{q}\left[G^<_{\mathbf{k}+\mathbf{q},a}(t)-G^<_{\mathbf{k}a}(t)\right]\sum_c Z_c\sum_{\tilde{\mathbf{k}}} \chi^{cb}_{\tilde{\mathbf{k}}\mathbf{pq}}(t,t')\,,\\
    -\mathrm{i}\hbar\partial_{t'} \chi^{ab}_\mathbf{kpq}(t,t')&=-\hbar\omega^b_{\mathbf{pq}}\chi^{ab}_\mathbf{kpq}(t,t') \pm \mathrm{i}\hbar\, Z_b w_\mathbf{q}\left[G^<_{\mathbf{p}+\mathbf{q},b}(t')-G^<_{\mathbf{p}b}(t')\right]\sum_c Z_c\sum_{\tilde{\mathbf{p}}} \chi^{ac}_{\mathbf{k}\tilde{\mathbf{p}}\mathbf{q}}(t,t')\,,\label{eq:qfa-eom}
\end{align}
and, on the time diagonal, $\chi(t,t)$ fulfills the G1--G2 equation \eqref{eq:G2eom}, with the $\Psi$-term set to zero.

The nonequilibrium (retarded) two-time density response function $\chi_\mathbf{q}(t,t')$ can be derived from (the $\Delta$ component of) $\chi$ by tracing over all additional indices,
\begin{align}
    \chi^\mathcal{R}_\mathbf{q}(t,t')=\Theta(t-t')\sum_{\mathbf{kp}ba}\chi^{\Delta,ba}_{\mathbf{kpq}}(t,t')\,.\label{eq:qfa-chiR}
\end{align}
In equilibrium, one can show that the Fourier transform of the two-time solution w.r.t. $t-t'$ yields exactly the RPA (mean field) result which contains the Lindhard expression, $\chi^0 = \pi^{\rm RPA}$, Eq.~\eqref{eq:pi_rpa},
\begin{align}
    \chi^\mathcal{R}_\mathbf{q}(\omega)&=\frac{\chi^0_\mathbf{q}(\omega)}{1-w_\mathbf{q}\chi^0_\mathbf{q}(\omega)}\,,\\
    \chi^0_\mathbf{q}(\omega)&=\sum_{\mathbf{p}a}Z_a^2\,\frac{f_{\mathbf{p},a}-f_{\mathbf{p}+\mathbf{q},a}}{\hbar\omega - \hbar\omega^a_{\mathbf{pq}}+\mathrm{i}0^+}\,,
\end{align}
known from the Lenard-Balescu equation, cf. also Eq. \eqref{eq:RPA}. This offers insight into plasmon dynamics, similarly to Eq. \eqref{eq:g1g2eps}, via Wigner transformation w.r.t. the times and
\begin{align}
    \varepsilon^{-1,\mathcal{R}}_\mathbf{q}(T,\omega)=1+w_\mathbf{q} \chi_\mathbf{q}^{\mathcal{R}}(T,\omega)\,.
\end{align}

We conclude with the general properties of the fluctuations approach. Analogously to the classical approach, cf. Sec.~\ref{ss:ble}, approximations are introduced at the level of the fluctuations, i.e., for the EOM for $\delta\hat G$. The quantum polarization approximation, Eq.~\eqref{eq:qfa-eom}, is equivalent to the $GW$ approximation of the G1--G2 scheme with additional exchange contributions \cite{schroedter_cmp_22} and, its two-time version, to the Bethe-Salpeter equation for the density response function within the HF-GKBA \cite{schroedter_23}.

The EOMs for the fluctuations are linear, and the source fluctuations enter only through the initial condition, Eq.~\eqref{eq:qfa-chi-tt}. Therefore, the solution is available for arbitrary times $t,t'$, and $\chi^>$ and $\chi^<$ are obtained separately. Out of equilibrium, where the fluctuation-dissipation theorem does not hold, the dynamic structure factor measured in the experiments of Sec.~\ref{ss:exp-diagnostics} cannot be inferred from the response function, Eq.~\eqref{eq:qfa-chiR}, but follows directly from $\chi^<$, including its dependence on the center-of-mass time $T$. In equilibrium, the Lindhard expression, Eq.~\eqref{eq:pi_rpa}, and, in the Markovian limit, the quantum LBE of Sec.~\ref{ss:kin-eq:lb} are recovered.

Another important property is that the operator equations admit a stochastic realization. Following the stochastic mean-field approach \cite{ayik_stochastic_2008,lacroix_stochastic_2014}, the
fluctuation operators are replaced by an ensemble of random single-particle quantities whose first two moments reproduce the source fluctuations, and the susceptibilities are recovered as ensemble averages \cite{schroedter_cmp_22,schroedter_23}. Each sample obeys a mean-field-type equation, so that the memory requirement is reduced from $\mathcal O(N_{\rm b}^4)$ to $\mathcal O(N_{\rm s}N_{\rm b}^2)$, for a basis of size $N_{\rm b}$ and $N_{\rm s}$ samples \cite{schroedter_cpp_24}. For dense plasmas, where the memory of the G1--G2 scheme is the limiting
factor, cf.\ Sec.~\ref{ss:gkba}, this allows one to extend the simulations of Secs.~\ref{ss:plasmon-buildup} and \ref{ss:t-dep-stopping} to larger momentum grids and longer times.

The power and attractive scaling  behavior of the quantum fluctuations approach has been demonstrated extensively for lattice models, e.g. \cite{schroedter_26} and references therein. Numerical applications to dense plasmas and other spatially uniform systems are more challenging due to the more complicated tensor structure of the fluctuations, $\delta \hat G$, Eq.~\eqref{eq:delta-g-momentum} and are expected to emerge in the near future.

\section{Towards quantum hydrodynamics}\label{s:qhd}
Here we recall the limitations of Madelung-type QHD equations for plasmas that were discussed in Sec.~\ref{ss:qhd} and briefly outline strategies to overcome them.
\subsection{Microscopic QHD equations}\label{ss:mqhd}
Following Ref.~\cite{bonitz_pop_20} we return to the coupled time-dependent Kohn-Sham equations, i.e., to the time-dependent Hartree equation \eqref{eq:td-ks} with the replacement \eqref{eq:xc-potential} and the Madelung ansatz, $\phi_i(\textbf{r},t)=A_i(\textbf{r},t)e^{\frac{i}{\hbar}S_i(\textbf{r},t)}$
\begin{align}
\frac{\partial n_i}{\partial t} + \nabla \cdot(\textbf{v}_in_i) &= 0,
\label{eq:density-balance-fermions_i_neu}
\\
\frac{\partial \textbf{p}_i}{\partial t} + (\textbf{v}_i\cdot \nabla) \textbf p_i &= -\nabla(U_{\rm tot}[n]+V^{\rm xc}[n]+Q_i[n_i])\,,
\label{eq:momentum-balance-fermions_i_neu}
\end{align}
where $Q_i$ and $U_{\rm tot}$ were given by Eq.~\eqref{eq:qpot-fermions_i}.
To convert these microscopic equations into QHD equations that have a similar structure as classical hydrodynamic equations we consider, instead of the mean orbital density $\overline{n}$ and the mean momentum $\overline{\vec p}$, the density $n(\vec r,t)$ and the current density $\vec j(\vec r,t)$, defined in terms of the orbital-dependent quantities, $n_i$ and $\vec j_i=n_i\,\vec v_i$, defined by (the factor $g_s$ accounts for the electron spin projections)~\cite{manfredi_fields_05, palade2018prb}
\begin{align}
    n(\vec r,t)&=g_s\sum_i f_i \, n_i(\vec r,t),\\
    \vec j(\vec r,t)&=g_s\sum_i f_i \, \vec j_i(\vec r,t)\,.
\end{align}
 Using the definitions for $n$ and $\vec j$, we define a mean velocity field, $\vec u(\vec r,t)=\vec j(\vec r,t)/n(\vec r,t)$ which differs from the mean velocity $\overline{\vec p}/m$ that was used above, cf. Eqs.~(\ref{eq:density-balance-fermions}) and (\ref{eq:momentum-balance-fermions}).

The dynamical equations for $n$ and $\vec j$ follow from Eqs.~\eqref{eq:density-balance-fermions_i_neu},~\eqref{eq:momentum-balance-fermions_i_neu} and~\eqref{eq:qpot-fermions_i} and have the form (see also Ref.~\cite{palade2018prb})
\begin{align}
    \frac{\partial n}{\partial t}+\nabla\cdot \vec j&=0,
    \label{eq:continuity_neu}\\
    \frac{\partial \vec j}{\partial t}+\nabla\cdot \left(\frac{\vec j \otimes \vec j}{n}\right)&=-\frac{n}{m}\nabla U_{\rm tot}[n]-\frac{1}{m}\nabla\cdot \vec \Pi\label{eq:momentum_neu},
\end{align}
where $\vec \Pi(\vec r,t)$ appears as a ``pressure'' tensor,
\begin{align}
    \vec \Pi(\vec r,t) = g_s\sum_i f_i \,n_i \bigg[ m  (\vec v_i-\vec u)\otimes (\vec v_i-\vec u)   
    \left. -\frac{\hbar^2}{4m}\nabla\otimes\nabla \ln n_i \right].
\end{align}
The first contribution arises from fluctuations of the orbital velocity fields while the second term is due to the microscopic Bohm potential, i.e. due to the curvature of the orbital amplitudes. 
Analogous equations have been discussed in Ref.~\cite{palade2018prb}, see also Refs.~\cite{tokatly2009, ciraci2017prb}. 
Note that the ``average Bohm'' potential contained in $\Pi$ differs slightly from $Q$ defined in Eqs.~\eqref{eq:meqn-bohm} and \eqref{eq:bohm-dft}m where the orbitals are weighted just by $f_i$, which is in contrast to $f_i n_i$, in the equation for the current density.

\subsection{Plasma oscillations in MQHD and QHD}\label{ss:plasma_oscillations}
An important test for the QHD and MQHD models is the result for electron plasma oscillations (Langmuir waves) in the limit of a weak external field (linear response). Here we consider the simplest case of a spatially homogeneous weakly non-ideal electron gas (interactions are included only via the Hartree mean field, whereas exchange-correlation effects are neglected) at zero temperature, i.e. the statistical weights $f^{\rm eq}_i$ reduce to unity, for $\epsilon_i \le E_F$, and zero otherwise.

First, we consider the MQHD equations, Eqs.~(\ref{eq:density-balance-fermions_i}, \ref{eq:momentum-balance-fermions_i}), and (\ref{eq:qpot-fermions_i}),  and apply a harmonic monochromatic excitation, given by the potential $\phi_1(\textbf{r},t)\sim e^{-i\omega t+i \textbf{q}\cdot \textbf{r}}$, and linearize $n_i(t)$  and $\vec p_i(t)$ around the unperturbed solution. Finally, the density response is computed via orbital averaging and Fourier transformation, with the result given by Eq.~(\ref{eq:mqhd-dispersion}). This result is compared to the one following from the QHD equations~\eqref{eq:continuity}, \eqref{eq:momentum},
which already contain the orbital averaging. Here, in order to make further progress, an approximation for $\vec \Pi$ is required. If we approximate the tensor by the Fermi pressure and the Bohm term [with the density $n(\vec r,t)$], by
\begin{align}\label{eq:approxpress}
    \vec \Pi(\vec r,t)\approx p_F[n(\vec r,t)] \vec I -\frac{\hbar^2}{4m}n(\vec r,t)\nabla\otimes\nabla \ln n(\vec r,t),
\end{align}
linearization of these equations and Fourier transformation yields the plasmon dispersion for the case of $D=1, 2, 3$ dimensions \cite{zhandos_cpp17_1d}, given by Eq.~(\ref{eq:qhd-dispersion}). 
 \begin{align}
\omega^2_{\rm MQHD}(q) &= \omega^2_{pl}+ \frac{3 v_F^2 q^2}{D+2} + (1-\delta_{2,D})\frac{\hbar^2}{4m^2}q^4,
\label{eq:mqhd-dispersion}\\
\omega^2_{\rm QHD}(q) &= \omega^2_{pl} + \frac{v_F^2 q^2}{D} + \frac{\hbar^2}{4m^2}q^4,
\label{eq:qhd-dispersion}
\end{align}
where we introduced the Fermi velocity via $E_F=mv_F^2/2$. Note that the plasma frequency depends on the dimensionality of the system.
First, we observe that the MQHD-dispersion (\ref{eq:mqhd-dispersion}) coincides with the zero temperature limit of the RPA. In particular, the small-q (large-q) limit given by the first (third) term in Eq.~(\ref{eq:mqhd-dispersion}) are correct. However, comparing with the QMC benchmarks \cite{dornheim_prl_18}, the MQHD dispersion at intermediate wave numbers, $1 \lesssim q/q_F \lesssim 3$, strongly overestimates the oscillation frequency. This is due to the neglect of  correlation effects in the present calculation. These effects can be restored by including a proper expression for the exchange-correlation potential in the MQHD equations.

\begin{figure}
    \centering
    \includegraphics[width=0.49\textwidth]{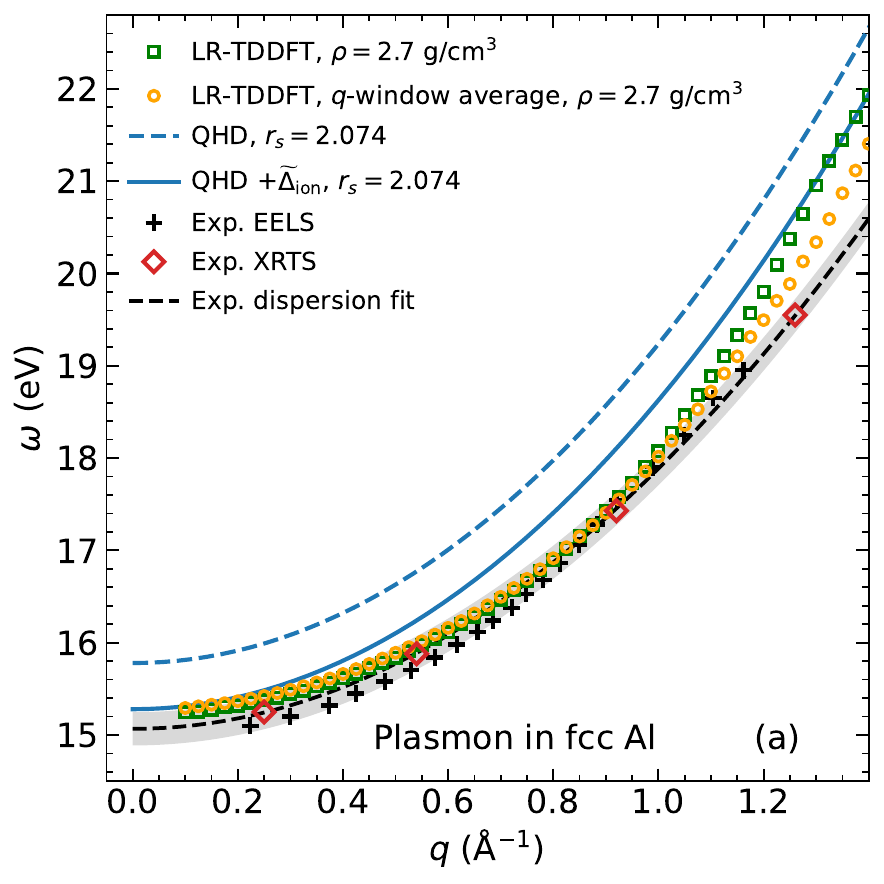}
    \hfill
    \includegraphics[width=0.49\textwidth]{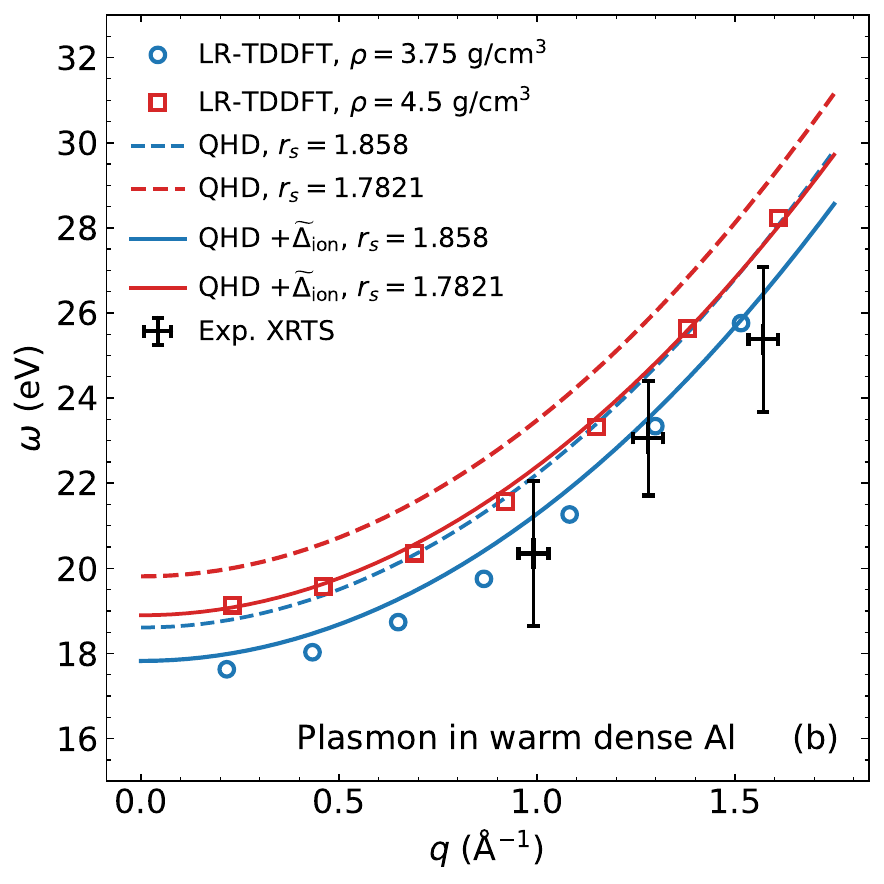}
    \caption{
Comparison of QHD [Eq.~(\ref{eq:qhd-dispersion})], LR-TDDFT [Sec.~\ref{ss:lr-tddft}], and experimental plasmon dispersions for (left) ambient fcc Al and (right) warm dense Al at $T\simeq 0.6~{\rm eV}$.
For fcc Al, the XRTS and EELS data are from Refs.~\cite{Gawne_PRB} and \cite{EELS_PRB_1989}, respectively.
The fitted XRTS dispersion from Ref.~\cite{Gawne_PRB} (dashed black line in panel (a)) gives  plasmon energy of $\omega_{\rm exp}=(15.067\pm0.18)~\mathrm{eV}$, at $q\to0$.
The uncertainty accounts for the measurement resolution and comparison with the EELS data.
The warm dense Al XRTS data are from Ref.~\cite{BespalovPRL}.
QHD+$\widetilde{\Delta}_{\rm ion}$ includes the plasmon shift associated with the nonlocal electron--ion interaction, determined from KS-DFT  data~\cite{moldabekov2026_TDDFT}.
The LR-TDDFT calculations use the PBE exchange--correlation functional~\cite{PBE}.
}
    \label{fig:plasmon_Al}
\end{figure}
Since the MQHD dispersion agrees with the kinetic theory (RPA) result, we can use it to test the accuracy of the QHD model and the involved averaging procedure (note that the QHD model is -- by construction -- less accurate than MQHD because it involves an orbital averaging and thus, a loss of resolution of small length and energy scales). First we observe that the small-q limit of QHD is correct. The large-q limit, on the other hand, is correct for 1D and 3D systems, but it is incorrect for 2D quantum plasmas. Third, the behavior at intermediate wave numbers (second term proportional to $q^2$) is correct in 1D. In 2D the QHD yields a coefficient $1/2$ whereas MQHD yields $3/4$. Similarly, in 3D the QHD result ($1/3$) deviates from the MQHD result ($3/5$). Therefore, high-frequency electronic plasma oscillations ($\omega \ge \omega_{pl}$) are correctly reproduced only in one-dimensional quantum plasmas. 

Going back to the QHD equations it is easy to verify that the origin of this incorrect coefficient, as compared to the RPA (MQHD) result, is the Fermi pressure term. To recover the correct coefficient of the $q^2$ term in the dispersion (\ref{eq:qhd-dispersion}) the pressure has to be multiplied by a factor $\bar \alpha$ that was reported in Ref.~\cite{zhandos_pop18}: for example for a 3D plasma, the Fermi pressure that appears in Eq.~(\ref{eq:approxpress}) has to be multiplied by a factor $\bar \alpha=9/5$. Note that this value applies only to small wave numbers whereas for large wavenumbers, $q\gg 2k_F$,  it will approach the value $3/5$ \cite{zhandos_pop18}.

To test the QHD prediction for the plasmon dispersion under realistic conditions, Fig.~\ref{fig:plasmon_Al} compares Eq.~(\ref{eq:qhd-dispersion}) with experimental measurements and LR-TDDFT calculations for aluminum (Al). Panel (a) shows ambient face-centered cubic (fcc) Al alongside x-ray Thomson scattering (XRTS)~\cite{Gawne_PRB} and electron energy-loss spectroscopy (EELS)~\cite{EELS_PRB_1989} measurements. Panel (b) shows warm dense Al alongside XRTS measurements~\cite{BespalovPRL}, in which Al was compressed to densities of approximately $\rho=3.75$--$4.5~{\rm g/cm^3}$ at a temperature of $T\simeq0.6~{\rm eV}$. Under these conditions, the ionic structure is disordered while the electrons remain strongly degenerate, with $\Theta\simeq0.0380$--$0.0413$. The LR-TDDFT calculations were performed using the PBE-XC functional~\cite{PBE}, where computational details are provided in Ref.~\cite{moldabekov2026}.
For fcc Al, we show LR-TDDFT results averaged over the [100], [110], [111], [120], and [141] directions, since the plasmon dispersion depends on the orientation of the wavevector relative to the crystal lattice, and the XRTS measurements were performed on a polycrystalline sample. We also show plasmon peak positions extracted from the LR-TDDFT dynamic structure factor (DSF) averaged over a wavevector window of $\pm 1$ \AA$^{-1}$ around each nominal $q$ to account for the finite detector acceptance in the XRTS measurements, as discussed in Ref.~\cite{Gawne_PRB}. For warm dense Al, experimental noise and uncertainty in the achieved compression dominate the uncertainty in the plasmon peak position.
Equation~(\ref{eq:qhd-dispersion}) was evaluated using the valence electron density, with $r_s=2.074$ for fcc Al and $r_s=1.858$, at $\rho=3.75~{\rm g/cm^3}$, and $r_s=1.7821$, at $\rho=4.5~{\rm g/cm^3}$, for warm dense Al.

From Fig.~\ref{fig:plasmon_Al}(a), we see that the LR-TDDFT results for the wavenumber dependence of the DSF peak position agree well with the experimental data, particularly for $q<1$ \AA$^{-1}$. At higher wavenumbers, the agreement deteriorates as the orientation of the scattering wavevector relative to the crystal lattice becomes more important (as discussed in detail in Ref.~\cite{Gawne_ElectronicStructure_2025}), the effect of finite detector size becomes more pronounced~\cite{Gawne_PRB}, and the DSF becomes more sensitive to variations in wavenumber. At $q\simeq 1.3~$\AA$^{-1}$, the dispersion enters the electron--hole pair continuum, beyond the collective plasmon regime. Comparison of the experimental and LR-TDDFT data to the QHD result~(\ref{eq:qhd-dispersion}) (dashed line) reveals that the valence-electron plasmon energy, in the limit $q\to0$, is approximately $0.8~{\rm eV}$ lower than the QHD prediction. The same discrepancy occurs for the uniform electron gas model, to which the QHD plasmon prediction converges as $q\to0$. Recently, Moldabekov et al.~\cite{moldabekov2026} showed that this difference arises from the effect of L-shell electrons, which is accounted for in LR-TDDFT calculations through the nonlocal part of the electron--ion potential. Here, an ion comprises the nucleus and the chemically inert, tightly bound core electrons. The corresponding shifted plasmon frequency is given by (atomic units)
\begin{equation}
\widetilde{\omega}_{pl}^2=\omega^2_{pl}\left(1+\widetilde{\Delta}_{\mathrm{ion}}\right),\quad \widetilde{\Delta}_{\mathrm{ion}}={2\Delta_{\mathrm{ion}}(\vec q)}/{q^2}, \qquad q\rightarrow0,
\label{eq:plasmon_deltaion_new}
\end{equation}
where we have neglected the directional dependence of the plasmon frequency (see Ref.~\cite{moldabekov2026} for a more general discussion).

As discussed in Ref.~\cite{moldabekov2026}, the correction to the plasmon frequency due to the nonlocal part of the electron--ion potential $\hat v_{\mathrm{ion}}^{\mathrm{NL}}$ can be calculated without performing TDDFT calculations by evaluating its double commutator with the density operator $\hat\rho_{\bm q}$,
\begin{equation}
\Delta_{\mathrm{ion}}(\bm q)
=\frac{1}{2N_e}\sum_{i=1}^{N_e}\sum_{\Lambda}P_\Lambda
\left\langle \Lambda \left|
[\hat\rho_{-\bm q},[\hat v_{\mathrm{ion}}^{\mathrm{NL},(i)},\hat\rho_{\bm q}]]
\right| \Lambda \right\rangle ,
\label{eq:Delta_ion}
\end{equation}
where the states $|\Lambda\rangle$ are the many-electron eigenstates of the Kohn--Sham system, satisfying $\hat H_{\mathrm{KS}}\ket{\Lambda}=\mathcal E_{\Lambda}^{\mathrm{KS}}\ket{\Lambda}$, $N_e$ is the total number of valence electrons in the simulation cell, and the equilibrium probability of the many-electron state is defined as $P_\Lambda={e^{-\beta \mathcal E_\Lambda}}/{Z}$, with $Z=\sum_\Lambda e^{-\beta \mathcal E_\Lambda}$ and $\beta=1/k_BT$ being the inverse temperature. An open-source code that uses \texttt{GPAW}~\cite{GPAW_2024,Enkovaara_2010,Mortensen_PRB_2005} KS wavefunctions to compute $\Delta_{\mathrm{ion}}(\bm q)$ within the PAW method is available in an online repository~\cite{GitLab_codes}.

Figure~\ref{fig:plasmon_Al}(a) shows that replacing $\omega_{pl}$ with $\widetilde{\omega}_{pl}$ (with $\widetilde\Delta_{\rm ion}=-0.0624$) in the QHD dispersion (solid line) substantially improves the agreement with LR-TDDFT and the experiment, particularly at $q\lesssim0.2~$\AA$^{-1}$. The remaining discrepancy at intermediate wavenumbers, $0.3~$\AA$^{-1}\lesssim q\lesssim1.2~$\AA$^{-1}$, is due to XC effects, which are neglected in the QHD dispersion considered here.

For warm dense Al, Fig.~\ref{fig:plasmon_Al}(b) shows that the LR-TDDFT results agree with the XRTS data within the experimental uncertainties. The QHD results without the $\widetilde{\Delta}_{\mathrm{ion}}$ correction (dashed lines) overestimate the plasmon energies by approximately $1~{\rm eV}$ at both densities considered. Replacing $\omega_{pl}$ with $\widetilde{\omega}_{pl}$ (solid lines) brings the QHD dispersion into substantially better agreement with both LR-TDDFT calculations and experiment, where we have $\widetilde\Delta_{\rm ion}=-0.0826$ at $\rho=3.75~{\rm g/cm^3}$ and 
 $\widetilde\Delta_{\rm ion}= -0.09$ at $\rho=4.5~{\rm g/cm^3}$.
 
The missing  effect of core electrons on collective oscillations of valence electrons  can be incorporated into QHD equations by adding the effective non-local potential $U_{\mathrm{ei}}^{\rm NL}(\bm r,t)$ to the momentum equation \cite{moldabekov2026}, with $U_{\mathrm{ei}}^{\rm NL}(\bm r,t)$ defined as
\begin{equation}
\nabla^2 U_{\mathrm{ei}}^{\rm NL}(\bm r,t)
= \frac{\widetilde{\Delta}_{\mathrm{ion}}}
{n_0\left[\frac{1}{2}+\widetilde{\Delta}_{\mathrm{ion}}\right]}
\frac{\partial^2 n(\bm r,t)}{\partial t^2}.
\label{eq:app_Vei_realspace_main}
\end{equation}

We reiterate that calculating $\widetilde{\Delta}_{\mathrm{ion}}$ does not require TDDFT calculations. Eq.~(\ref{eq:Delta_ion}) determines the correction entirely from the equilibrium KS state, and an implementation is available in an online repository~\cite{GitLab_codes}. This is useful because equilibrium KS-DFT calculations are substantially less computationally demanding than TDDFT simulations, particularly at high temperatures~\cite{moldabekov2026_tddft}. Thus, $\widetilde{\Delta}_{\mathrm{ion}}$ can be precalculated on a suitable temperature--density grid and used, for example, in QHD modeling of nonequilibrium quantum plasma dynamics on length and time scales for which local thermodynamic equilibrium can be assumed.

\subsection{Benchmarking the Bohm potential against KS-DFT simulations}\label{ss:bohm-tddft}
The orbital resolved MQHD equations provide the opportunity to test the QHD results against DFT. This was done in Ref.~\cite{moldabekov_scipost_22} for a uniform electron gas exposed to a strong harmonic perturbation, with the hamiltonian
\begin{align}\label{eq:ham}
\hat{H} &= \hat{H}_{\rm UEG}+ \sum_{i=1}^N 2 A \cos\left(\textbf{r}_i \cdot \textbf{q} \right)\,,
\end{align}
where $\hat{H}_{\rm UEG}$ denotes the Hamiltonian of the uniform electron gas with periodic boundary conditions. We choose the x-axis along $\mathbf{q}$ with $q=j q_{\rm min}$, where $q_{\rm min}=2\pi/L$, $L=(N/n_0)^{1/3}$, and $n_0$ denotes the number density of electrons. The perturbation gives rise to a density enhancement in the center, $x=0$, which inctreases with $A$.
In Ref.~\cite{moldabekov_scipost_22} an orbital averaging was performed with 
\begin{align}
    \bar  n(\textbf{r},t) & = \frac{1}{N}\sum_i f_i n_i(\textbf{r},t)\,,\quad n_i=\bar n+\delta n_i\,,\\
    \textbf{v}(\textbf{r},t) &= \frac{1}{N}\sum_i f_i \textbf{v}_i(\textbf{r},t)\,,
    \quad \vec v_i={\vec v}+\delta \vec v_i\,,\\
    Q(\textbf{r},t) & = \frac{1}{N}\sum_i f_i Q_i(\textbf{r},t)\,,\quad Q_i= Q +\delta Q_i\,,
    \label{eq:bohm-dft}
\end{align}
where Q was termed ``many-fermion Bohm potential'', and we also introduced the fluctuations of density, velocity and Bohm potential. This averaging
results in the microscopic QHD equations \cite{bonitz_pop_19}
\begin{align}
 \frac{\partial  {\bar n}}{\partial t} &+\frac{1}{N}  \sum_i f_i \nabla\cdot (n_i\vec v_i) = 0\,,\label{eq:continuity}\\
 m \frac{\partial \vec v}{\partial t} &= - \nabla Q 
-\frac{1}{n} \nabla P_e + \frac{1}{n}{\nabla \cdot \sigma_e} + e \vec E-\vec \nabla V^{\rm xc}\, \label{eq:momentum},
\end{align}
In Eq.~(\ref{eq:momentum}), $e$ is the absolute value of the electron charge, $P_e=\frac{1}{2m} \partial_\alpha\overline{\delta {p}_{i\alpha}^2}$ the electronic pressure term (with $\delta \vec p_i=m\delta \vec v_i$), ${\bm \sigma}_e=\frac{1}{m}\partial_\gamma \overline{\delta {p}_{i\alpha}\delta p_{i\gamma}}$, with $\gamma\ne\alpha$ the electronic viscous stress-tensor, and $\vec E=-\vec \nabla \left[ V + U^{\rm H} \right]$ the electric field due to the Hartree and external potentials. The first equation is the continuity equation, whereas the second is the momentum conservation equation. Notice that the \emph{many-fermion Bohm potential} emerges naturally \cite{bonitz_pop_19}. These QHD equations are equivalent to the time-dependent KS equations.

\begin{figure}[th]
\center
\includegraphics[width=1 \textwidth]{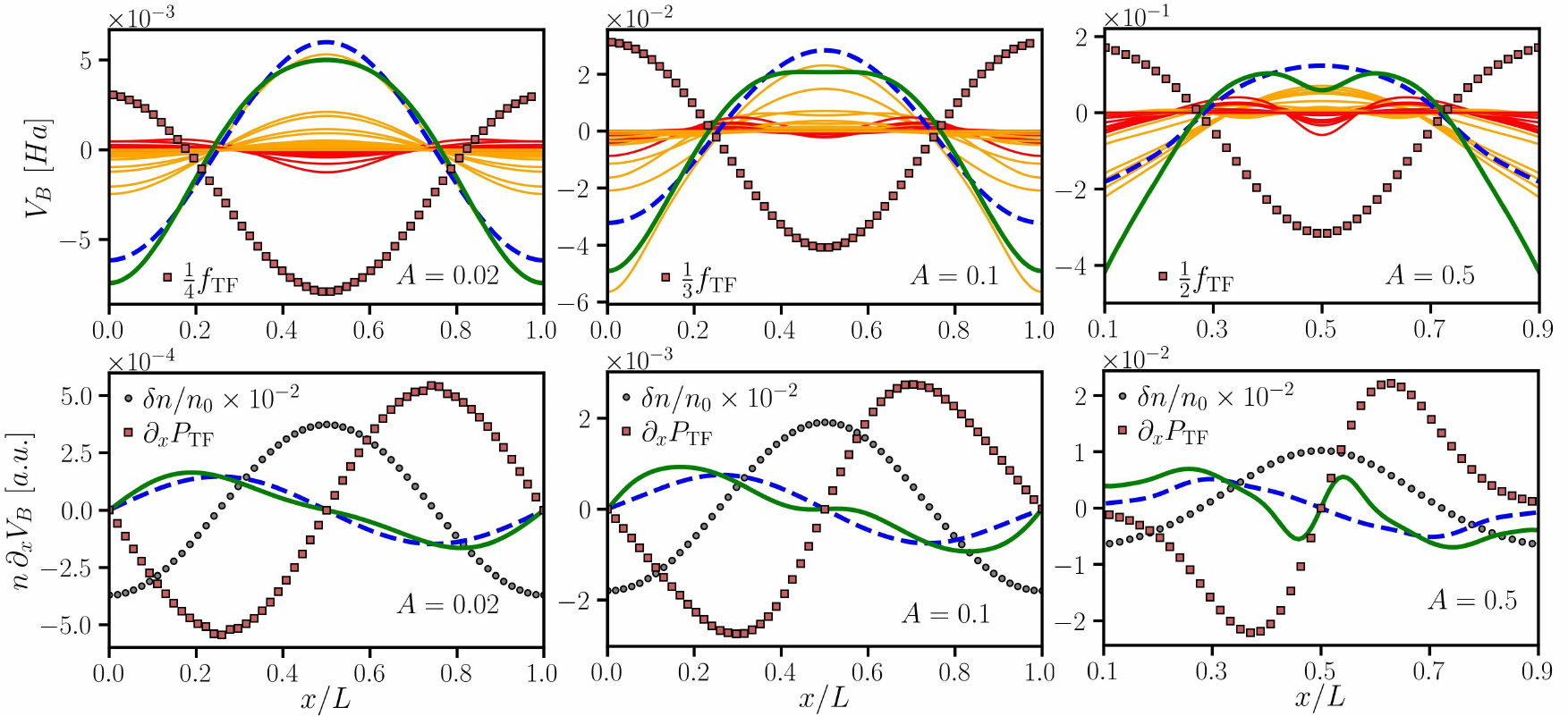}
\caption{\label{fig:Vx_A0_02}
Upper panel: Comparison of the exact \emph{many-fermion Bohm potential} (thick green) with the standard Bohm potential (dashed blue) at $r_s=2$ and $\theta=1$. Additionally, the TF free energy density (red squares, scaled) and the contributing KS orbitals  are illustrated (thin red (dark) and orange (light) lines for the contributions with the local maximum and minimum in the central region, respectively).  The contribution of orbitals is scaled by a factor two (three) at $A=0.02$ ($A=0.1$ and $A=0.5$). Lower panel: Comparison of the forces from the \emph{many-fermion Bohm potential} (green)  with forces from the standard Bohm potential (dashed blue). We also display the Thomas-Fermi pressure (squares) and the density profile (grey circles). Note the different scales in the three columns. Figure reproduced with permission from Moldabekov et al., Scipost \textbf{12}, 062 (2022). Copyright 2022 Authors, licensed under a Creative Commons Attribution (CC BY) license.}
\end{figure} 

In Fig.~\ref{fig:Vx_A0_02} we compare the predictions of the standard QHD (with mean Bohm potential -- dashed blue curves) to the many-particle Bohm potential (full green curves). The test case is a uniform electron gas that is perturbed by a monochromatic potential, Eq.~\eqref{eq:ham} which creates a density peak in the center of the box, at $x=0.5 L$, and a density depletion at the edges, cf. the grey dots in the lower row. From the left column to the middle (right) the  amplitude $A$ of the perturbation increases by a factor 5  (25). For the analysis of the Bohm potential accurate DFT simulations with the SCAN functional were performed. They provided the benchmark data for the many-particle Bohm potential.
Note that the electron dynamics are affected by the gradient of the Bohm potential (the force) where differences between the two versions are dramatic, in particular at the edges and in the center. The detailed  analysis of Ref.~\cite{moldabekov_scipost_22} reveals that,  even for moderate amplitudes, $A=0.1$, the standard Bohm potential force significantly overestimates (up to fifty times) the exact result in the central region and underestimates it by a factor two in the depletion region. The effect increases systematically when the plasma becomes more inhomogeneous, i.e., when $A$ increases. Therefore, an inclusion of the many-particle Bohm potential, or reliable approximations, instead of the standard Bohm potential is crucial for computing the quantum dynamics of electrons, in particular, in the nonlinear regime. Alternative benchmarks are possible by using real-time TDDFT, Sec.~\ref{ss:rt-tddft}.

\subsection{Outlook}\label{ss:qhd-outlook}
In the previous section we demonstrated the importance of an accurate treatment of the Bohm potential. The exact many-particle Bohm potential requires a full Kohn-Sham DFT simulation which, however, is currently not possible for the large spatial scales of many experiments, cf. the discussion in Ref.~\cite{bonitz_pop_26}. Therefore, it is of high interest to derive improved versions of the Bohm potential without reference to the KS orbitals.


A possible alternative route for extending the hydrodynamic equations to include exchange and correlation effects is to exploit their variational structure. 
In particular, the macroscopic Madelung-type quantum hydrodynamic equations discussed in Secs.~\ref{ss:qhd} and \ref{ss:mqhd} can be derived from a variational principle~\cite{1974_Ying, Yan_2015, zhandos_pop18}. 
Starting from an ideal system, a macroscopic Lagrangian of the form
\begin{equation}
    \label{eq:ideal_qhd_lagrangian}
    L = \int \left( \frac{1}{2} m \vec{v}^2- \frac{\hbar^2}{8m} \frac{|\nabla n|^2}{n^2} -\varepsilon_{\textrm{id}}(n, T) \right) n(\vec{x})\mathrm{d}\vec{x}\,,
\end{equation}
can be used, together with the usual constraints expressing particle number and entropy conservation. 
Here, the integration is performed over the laboratory frame coordinate $\vec{x}$.
The macroscopic velocity, density, and temperature, denoted by $\vec{v}$, $n$, and $T$, respectively, depend on both $\vec{x}$ and time $t$, although these dependencies are not written explicitly for readability.
The first term in Eq.~\eqref{eq:ideal_qhd_lagrangian} represents the macroscopic kinetic energy per particle, the second is the macroscopic quantum gradient energy whose variation generates the Bohm potential defined in Eq.~\eqref{eq:meqn-bohm}, and the last term is the internal kinetic energy per particle of the ideal quantum gas, $\varepsilon_{\textrm{id}}(n,T)$, given by the standard ideal Fermi gas finite-temperature expression~\cite{pathriaStatisticalMechanics2011}.
The variations are performed at fixed entropy per particle, $s$, with the local temperature determined by the equation of state, $T=T(n,s)$. 
The resulting hydrodynamic equation is
\begin{equation}
    mn \left( \frac{\partial \vec{v}}{\partial t} + \left( \vec{v}\cdot\nabla \right) \vec{v} \right) = -\nabla p_{\textrm{id}} -n\nabla Q,
\end{equation}
where $p_{\textrm{id}}(n,T) = -\partial \varepsilon_{\textrm{id}}/\partial \nu|_s=n^2(\partial \varepsilon_{\textrm{id}}/\partial n|_s)$ is the finite-temperature ideal Fermi pressure~\cite{pathriaStatisticalMechanics2011} with $\nu = 1/n$ being the volume per particle, and $Q$ is the Bohm potential given by Eq.~\eqref{eq:meqn-bohm}. 
The expression is analogous to the ideal pressure tensor introduced in Eq.~\eqref{eq:approxpress}, but generalized here to finite temperature.
\par

In the classical regime, it is well known that the equations of ideal hydrodynamics can be derived from a variational principle.
Moreover, as summarized in paper I~\cite{bonitz_pop_26}, this approach can be generalized to strongly coupled systems by adding to the macroscopic Lagrangian an interaction energy contribution constructed from a given pair interaction potential, such as the Coulomb or Yukawa potential, and weighted by the pair distribution function $g(n,T;r)$, which, in addition to its dependence on the local thermodynamic parameters, depends on the interparticle separation $r$.
Variation of this interaction contribution gives rise to additional terms in the hydrodynamic equations that explicitly depend on the pair distribution function and thereby account for interparticle correlations.
Such a generalization provides an accurate description of the dispersion relation of strongly coupled classical plasmas over a wide range of coupling strengths, including wavelengths comparable to the mean interparticle distance, and is, in principle, also applicable to nonlinear phenomena~\cite{krimans2024fluids, krimans2025pre}.
Motivated by the success of this approach in the classical regime, and by the fact that ideal quantum hydrodynamics likewise can be formulated in terms of a variational approach, we next consider a possible extension of quantum hydrodynamics in which correlation effects are incorporated through an analogous variational construction.
\par 

Motivated by the corresponding classical construction, a natural generalization of the ideal macroscopic Lagrangian in Eq.~\eqref{eq:ideal_qhd_lagrangian} to an interacting quantum system is
\begin{equation}
    \begin{gathered}
        L = \int \left( \frac{1}{2} m \vec{v}^2- \frac{\hbar^2}{8m} \frac{|\nabla n|^2}{n^2} -\varepsilon_{\textrm{id}}(n, T) -\Delta \varepsilon_{\textrm{kin}}(n,T) \right) n(\vec{x})\mathrm{d}\vec{x} 
        \\
        -\frac{1}{2} \iint w(|\vec{x}-\vec{x}'|)n(\vec{x})n(\vec{x}')g(n_0, T; |\vec{x}_0-\vec{x}_0'|)\,\mathrm{d}\vec{x}\mathrm{d}\vec{x}', 
    \end{gathered}
\end{equation}
where, as before, the time dependence of the hydrodynamic variables is implicit.
The first modification is the introduction of an interaction-induced correction to the kinetic energy per particle~\cite{dornheim_physrep_18}, denoted by $\Delta\varepsilon_{\textrm{kin}}=\varepsilon_{\textrm{kin}}-\varepsilon_{\textrm{id}}$. 
In contrast to the classical case, interactions modify the quantum-mechanical momentum distribution and, consequently, the kinetic energy per particle $\varepsilon_{\textrm{kin}}$.
The second modification is the addition of the nonlocal interaction energy term. 
For a warm dense electron gas, $w$ corresponds to the Coulomb interaction, while correlation effects are incorporated through the two-particle number density $n_2(\vec{x}, \vec{x}')=n(\vec{x})n(\vec{x}')g(\vec{x},\vec{x}')$.
For Coulomb systems, the corresponding neutralizing background contributions must also be included to ensure that quantities such as the total interaction energy remain finite.
These terms can be introduced in the same way as in the corresponding classical treatment.
The pair distribution function is approximated using an equilibrium parametrization, while its arguments are chosen according to the out-of-equilibrium closure that follows the corresponding classical construction.
In this case, its spatial and density dependence is assumed to enter through the reference coordinates $\vec{x}_0$ and reference density $n_0$, which may correspond, for example, to their initial or equilibrium values, rather than through the instantaneous laboratory frame quantities $\vec{x}$ and $n$.
\par

Because no independent equation of motion for the pair distribution function is introduced, this closure implicitly assumes a particular relaxation behavior of $g$.
To our knowledge, there is presently no general derivation establishing the optimal nonequilibrium prescription for $g$ within such a quantum variational formulation.
The form adopted here is therefore motivated by the corresponding classical theory and should ultimately be tested for quantum systems.
Depending on the physical regime and characteristic time scales, alternative closures may be more appropriate, for example by allowing $g$ to depend on the instantaneous rather than reference density, temperature, or coordinates, i.e., by replacing $n_0$ by $n$, $T_0$ by $T$, and/or $\vec{x}_0$ by $\vec{x}$.
Similar considerations apply to the interaction-induced kinetic energy correction, for which prescriptions such as $\varepsilon_{\textrm{xc}}(n_0,T)$, $\varepsilon_{\textrm{xc}}(n,T_0)$, or $\varepsilon_{\textrm{xc}}(n_0,T_0)$ may correspond to different assumptions regarding its relaxation.    
\par 

With the closure specified above, the variational principle leads to a hydrodynamic equation of the form
\begin{equation}
    \begin{gathered}
    mn \left( \frac{\partial \vec{v}}{\partial t} + \left( \vec{v}\cdot\nabla \right) \vec{v} \right) = -\nabla p -n\nabla Q \\
    - \int\nabla w|_{\vec{x}'}n(\vec{x})n(\vec{x}')\left(\frac{g+g^T}{2}\right)\mathrm{d}\vec{x}'.
    \end{gathered}
\end{equation}
The additional nonlocal force generalizes the mean-field interaction by explicitly incorporating the pair distribution function, where $g^T(\vec{x},\vec{x}')=g(\vec{x}',\vec{x})$ is its transpose.
Within the present closure, the corresponding local pressure contribution can be written as
\begin{equation}
    \begin{gathered}
        p = -\frac{\partial \varepsilon_{\textrm{id}}}{\partial \nu}\Bigg|_s - \frac{\partial \Delta \varepsilon_{\textrm{kin}}}{\partial \nu}\Bigg|_s - \frac{1}{2}\int n(\vec{x}')\,w(|\vec{x}-\vec{x}'|)\frac{\partial g}{\partial T} \frac{\partial T}{\partial \nu}\Bigg|_s \mathrm{d}\vec{x}'.
    \end{gathered}
\end{equation}
%
Compared with the Madelung-type hydrodynamic equations discussed in Secs.~\ref{ss:qhd} and \ref{ss:mqhd}, the proposed nonlocal equations explicitly incorporate correlation effects through the interaction term and thereby go beyond the mean-field approximation.
In addition, the pressure contains the interaction-induced correction to the kinetic energy.
The resulting equations may therefore be particularly relevant in regimes where interparticle correlations are significant, for example, at large $r_s$ and small $\Theta$.
Compared with the microscopic QHD formulation discussed in Sec.~\ref{ss:mqhd}, the present framework does not require the introduction of individual orbitals and instead remains formulated in terms of a small number of macroscopic fields.
\par 

The presented framework can also be compared with the density-functional theory methods discussed in Sec.~\ref{s:tddft}. 
Ground-state DFT and finite-temperature DFT are formulated in terms of the minimization of an energy or free energy functional, respectively, whereas the present hydrodynamic formulation is based on the stationarity of the mechanical action, obtained by integrating the macroscopic Lagrangian over time. 
In Kohn-Sham DFT, the basic variational degrees of freedom are represented through single particle orbitals, whereas orbital-free DFT is formulated directly in terms of the density. In particular, the Bohm potential is the functional derivative of the von Weizs\"acker kinetic-energy functional, so that QHD is closely related to time-dependent orbital-free DFT, which has been used, e.g., for stopping in warm dense matter~\cite{PhysRevLett.121.145001}, cf. Sec.~\ref{s:tddft}. 
Moreover, in standard equilibrium finite-temperature DFT, the temperature is prescribed as a spatially uniform and time-independent thermodynamic parameter. 
By contrast, in the present hydrodynamic framework individual orbitals are not used, both the density and temperature depend on position and time, and the macroscopic velocity is included explicitly as an additional dynamical field.
\par 

A natural first step in the development and validation of this framework, analogous to the classical case, is to investigate the linear response regime through the corresponding dispersion relations.
This problem is considerably simpler than the various nonlinear applications, and benchmark data from first-principles calculations is available, allowing a direct assessment of the proposed hydrodynamic description~\cite{dornheim_prl_18, groth_prb_19, hamann_cpp_20, dornheim_comphys_22, Chuna_PRB_2025}.
Moreover, by comparing the resulting dispersion relations obtained under different assumptions for the nonequilibrium behavior of $\Delta\varepsilon_{\textrm{kin}}$ and $g(r)$, one may assess the validity of the corresponding closure assumptions.
If the framework proves successful in the linear regime, the resulting hydrodynamic equations could then be used to explore nonlinear phenomena for which first-principles calculations become computationally much more demanding.   
\par 

A full numerical implementation of the proposed framework requires two main pieces of microscopic input.
The first is an accurate thermodynamic equation of state, needed to determine $\Delta\varepsilon_{\textrm{kin}}$ and the relation $T=T(n,s)$.
The second is information about the pair distribution function and its thermodynamic derivatives entering the hydrodynamic equations.
Accurate first-principles data for the uniform electron gas is available from quantum Monte Carlo calculations, and has been used to construct parametrizations of the exchange-correlation free energy per particle, $f_{\textrm{xc}}(r_s, \Theta)$, over a broad range of density and temperature with $0.1 < r_s < 20$ and $0.5 < \Theta < 8$~\cite{groth_prl17}.
These parametrizations can, in turn, be used to obtain quantities such as the interaction-induced kinetic energy correction $\Delta\varepsilon_{\textrm{kin}}=-f_{\textrm{xc}}-r_s(\partial f_{\textrm{xc}}/\partial r_s) - \Theta(\partial f_{\textrm{xc}}/\partial \Theta)$ and the interaction energy per particle $v=2f_{\textrm{xc}}+r_s(\partial f_{\textrm{xc}}/\partial r_s)$~\cite{dornheim_physrep_18}.
As a first approximation, the need for detailed knowledge of the pair distribution function may be avoided by using the step-function model that has proved useful in the corresponding classical theory.
In this approximation, the pair distribution function is taken to vanish below a characteristic distance $r_c$ and to be unity above it.
This construction reproduces the limiting behavior at short and large distances, while considerably simplifying the evaluation of the nonlocal terms.
The dependence of $r_c$ on the thermodynamic parameters can then be fixed by requiring that the interaction energy obtained within this approximation reproduces the corresponding thermodynamic value of $v$.
\par 

\section{Comparison of quantum simulations}\label{s:comparson-sims}
Here we present a brief comparison of the simulation approaches that were introduced and discussed above. But, before doing this, we briefly mention alternative methods a detailed discussion of which is beyond the scope of this article.

\subsection{Other quantum simulation methods}\label{ss:other-sims}
The most fundamental approach to the time evolution of quantum systems is the time-dependent Schrödinger equation (TDSE). It allows one to compute the dynamics if the system is in a pure quantum state (zero temperature). However, the TDSE can only be solved for a small particle number not exceeding 10...20, because the numerical effort grows exponentially with the system size. This is usually way too small to study quantum plasmas. On the other hand, the Schrödinger equation can be solved for few particles in order to compute reaction rates, bound state spectra and similar properties that then can be used as input into plasma simulations. There exist a variety of approximate methods to solve the TDSE such as restricted active space approaches, e.g., \cite{hochstuhl_pra_12}, multiconfiguration time-dependent Hartree-Fock (MCTDHF) \cite{hochstuhl_jcp_11} and other methods, for an overview, see Ref.~\cite{hochstuhl_epjst_14}. 
Other powerful approaches to quantum many-body systems out of equilibrium are time-dependent density matrix renormalization (DMRG) simulations and real time quantum Monte Carlo (RT-QMC). However, these methods are usually restricted to very short simulation times and DMRG is effective only for 1D systems. For these reasons DMRG and RT-QMC did not yet find applications to quantum plasmas. On the other hand, there have been applications of quantum generalizations of MD, including path integral MD or wave packet MD. More information and references can be found in Ref.~\cite{bonitz_pop_24}. Further approaches include mixed quantum--classical dynamics, such as Ehrenfest dynamics~\cite{li_jcp_2005} and surface hopping~\cite{tully_jcp_1990}, NEGF-based real-time Bethe--Salpeter (TD-HSEX) approaches~\cite{Attaccalite_2011}, time-dependent orbital-free DFT~\cite{PhysRevLett.121.145001}, and stochastic or mixed stochastic--deterministic DFT schemes that reduce the computational cost at high temperatures~\cite{gao_jcp_2015,baer_prb_18,white_prl_2020}.

\subsection{Quantum simulation for various time scales and relaxation processes}\label{ss:q-sim-t-scales}
\begin{figure}[ht]
 \centering
        \includegraphics[width=1.\textwidth]{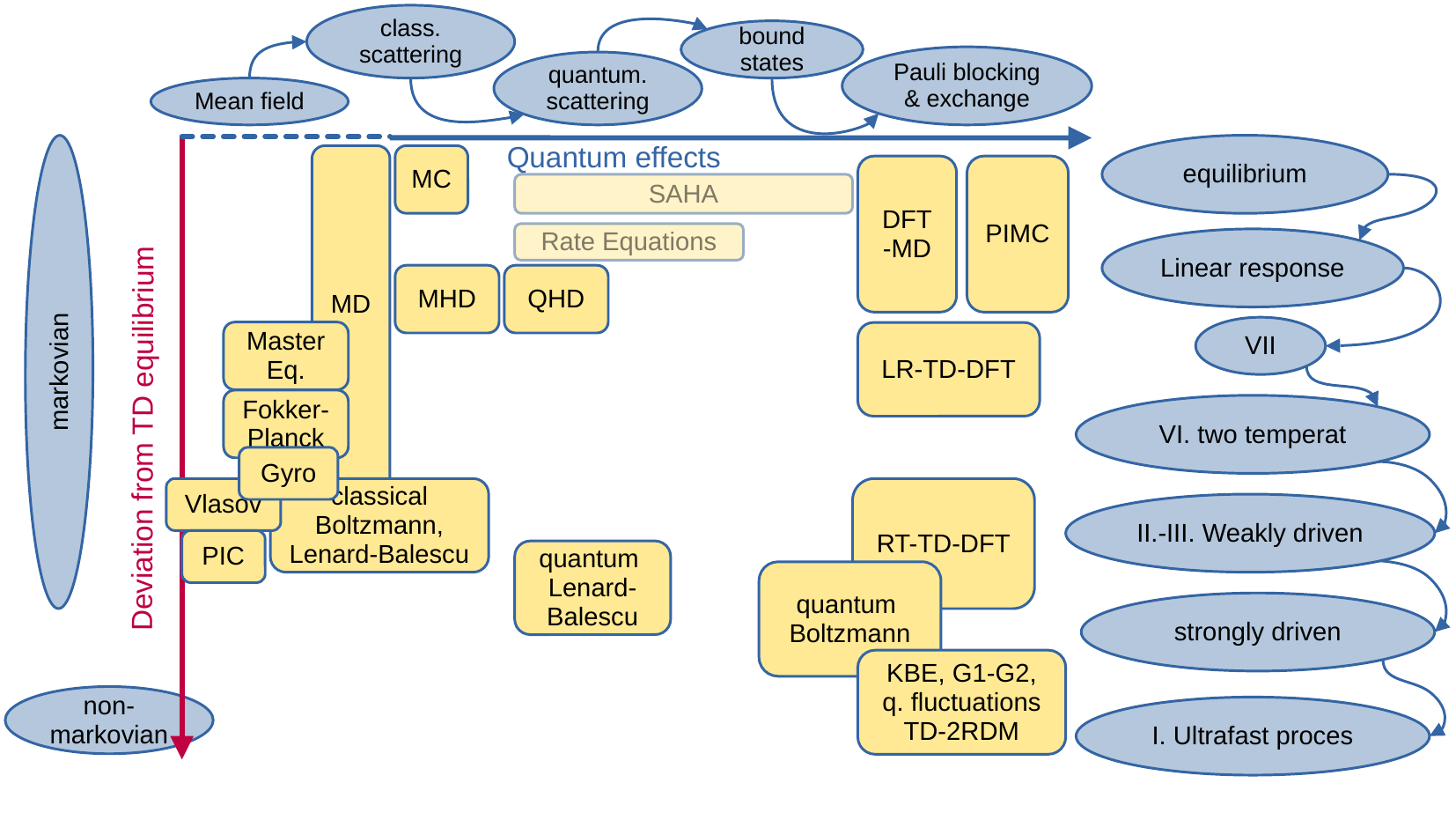}
 \caption{Schematic comparison of different classical and quantum simulation approaches (yellow boxes) for plasmas with respect to the relevance of quantum effects (horizontal axis) and nonequilibrium effects (vertical axis). The ellipses comprise important many-particle effects (along the horizontal axis) and relaxation effects (along the vertical axis, the numbers refer to Tab.~\ref{tab:nonequilibrium-overview}). This figure does not distinguish the methods by quality and accuracy, this aspect is illustrated in Fig.~\ref{fig:methods-noneq}. Explanation of key words (alphabetic): G1-G2: G1-G2 scheme, Sec.~\ref{ss:gkba}, Gyro: gyrokinetic equations, KBE: Keldysh-Kadanoff-Baym equations, Sec.~\ref{ss:kbe},  MC: Monte Carlo, MD: molecular dynamics, MHD: magneto-hydrodynamics, PIC: particle in cell simulations, q. fluctuations: quantum fluctuations, Sec.~\ref{ss:qfa}, QHD: quantum hydrodynamics, SAHA: Saha equation with ab initio input, TD-2RDM: time-dependent reduced density matrices. 
 }
\label{fig:methods-noneq-quant}
\end{figure}
Here we return to the time scales and relaxation processes that were discussed in Sec.~\ref{ss:time-scales}. We now relate the methods that we discussed before to those time scales, a schematic is presented in Fig.~\ref{fig:methods-noneq-quant}. On the right the blue ellipses contain the different regimes, characterizing qualitatively the distance from equilibrium (increasing from top to bottom). The ellipses on the top contain important quantum many-body effects, where the accuracy of their account increases towards the right. The main body of the figure displays the most important many-body simulation methods (yellow rectangles). As we discussed before, the most accurate quantum many-body approach is based on NEGF -- either full two-time formulations (KBE), or single-time generalized non-Markovian quantum kinetic equations (G1--G2 scheme) or the recently developed quantum fluctuations approach ($\delta$NEGF). The next lower level, in terms of resolution of fast processes, are standard (Markovian) kinetic equations, such as Vlasov, Boltzmann or Lenard-Balescu (LBE) in either their classical or quantum variants. The entries above the Fokker-Planck equation correspond to systems with an equilibrium momentum distribution that are in local thermodynamic equilibrium (LTE). This is the domain of linear response theory (LR-TD-DFT) or hydrodynamic equations where space dependence occurs on large scales via space dependence of the densities, currents and other macroscopic observables. If these quantities have relaxed towards uniformity the system can be described by rate equations that describe the time dependence of the degree of ionization. Finally, on still longer time scales the system approaches thermodynamic equilibrium where the thermodynamic properties are accurately described using Monte Carlo (MC) and quantum Monte Carlo (PIMC) or DFT-MD methods. A phenomenological description is possible using the Saha equation (SAHA) which yields the fraction of free and bound electrons. How far this model extends into the quantum domain crucially depends on the quality of the input parameters, e.g. for the ionization potential depression, see Refs.~\cite{bonitz_cpp_25} and references therein.

\subsection{Balancing accuracy and computational effort}\label{ss:accuracy-effort}
\begin{figure}[ht]
 \centering
        \includegraphics[width=.9\textwidth]{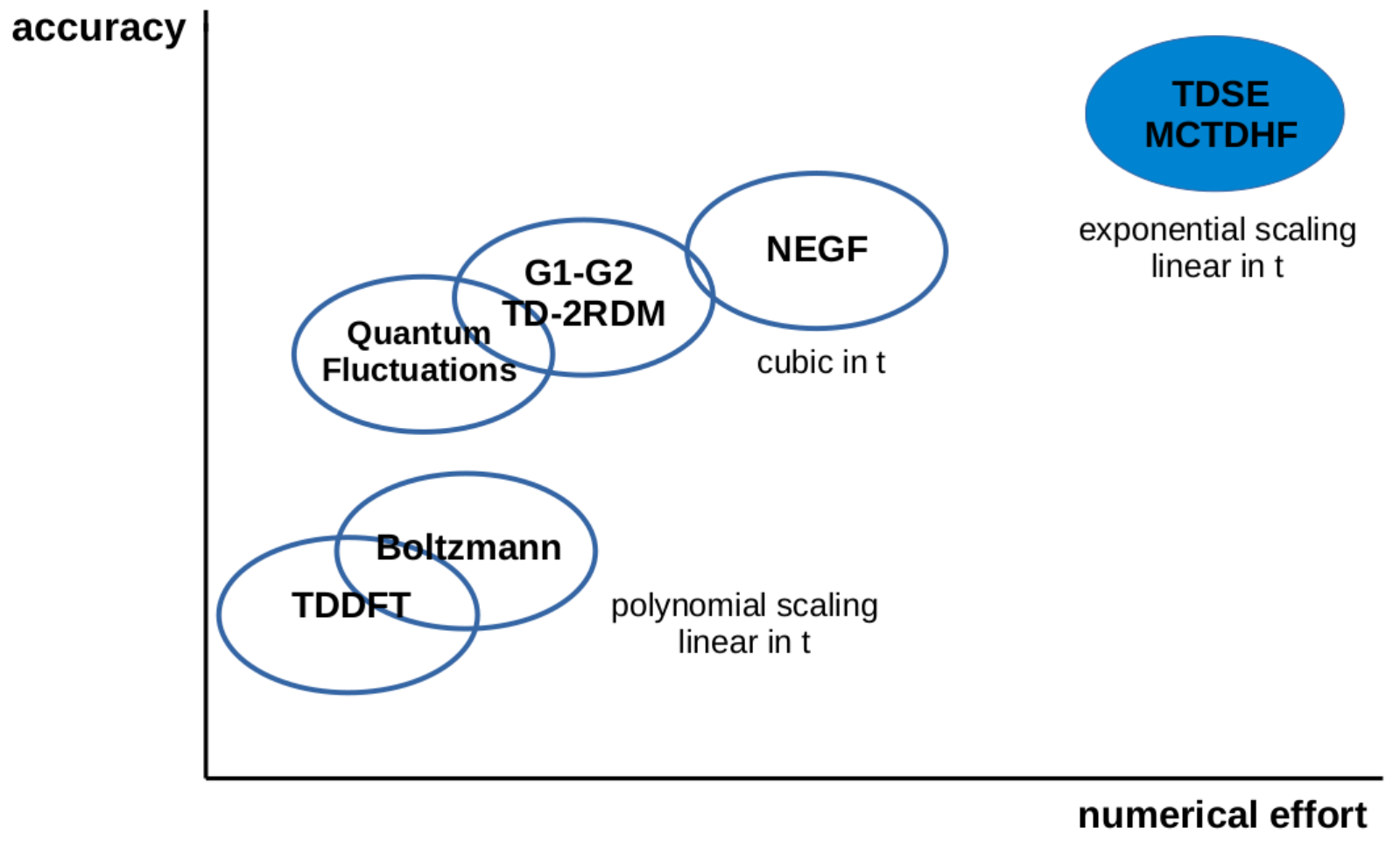}
 \caption{Schematic comparison of different quantum simulation approaches with respect to accuracy and computational effort. The open ellipses are discussed in this paper. Boltzmann: Boltzmann-type Makrovian kinetic equations, Sec.~\ref{ss:kin-eq}, G1-G2: G1-G2 scheme, Sec.~\ref{ss:gkba}, MCTDHF: multiconfiguration time-dependent Hartree-Fock, quantum fluctuations: $\delta$NEGF scheme, Sec.~\ref{ss:qfa}, TD-2RDM: time-dependent reduced density matrices, TDDFT: Sec.~\ref{s:tddft}, TDSE: time-dependent Schrödinger equation. The capability of different methods to resolve nonequilibrium processes and time scales is summarized in Fig.~\ref{fig:methods-noneq-quant}.
 }
\label{fig:methods-noneq}
\end{figure}

In figure~\ref{fig:methods-noneq-quant} we included a large variety of computational approaches but did not compare their quality and accuracy. This is done for some of them in Fig.~\ref{fig:methods-noneq}. 
The most accurate methods, located at the top, are based on solutions of the time-dependent Schrödinger equation (TDSE) and approximate solution schemes, see Sec.~\ref{ss:other-sims}, where we listed MCTDHF as a representative example. At the same time, these methods suffer from the exponential scaling of CPU time with system size and are, therefore, very costly and limited to small systems. In addition, for plasmas, a pure state description, as given by the TDSE is not appropriate. Instead ensemble averages have to be considered that are described by nonequilibrium Green functions (NEGF) or, equivalently, with their time-diagonal limit -- reduced density matrices. These methods are less accurate than TDSE but capable of producing predictive results by properly choosing the input quantity - the selfenergy $\Sigma$. At the same time, high level selfenergies, such as GW or T-matrix selfenergies are computationally expensive and the propagation of the the equations of motion of the NEGF (the Keldysh-Kadanoff-Baym equations, KBE) requires a CPU time that scales cubically with the number of time steps $N_{\rm t}$. This arises from the two-time structure of the NEGF as well as from the non-Markovian (time non-local) character of the KBE. Instead of two-time NEGF one can concentrate on the time-diagonal via approximations, such as the HF-GKBA and further remove the time non-locality. This is achieved with the G1--G2 scheme and alternative time-dependent reduced density matrix methods (denoted TD-2RDM in the figure) which achieve linear scaling with $N_{\rm t}$. The advantage of the G1--G2 scheme is that approximations are directly derived from the relevant NEGF approximations
(Feynman diagrams) that were listed in Fig.~\ref{fig:sigmas}. The many-body methods located closer to the bottom are Boltzmann-type quantum kinetic equations, Sec.~\ref{ss:kin-eq} and TDDFT, Sec.~\ref{s:tddft}. Both are fairly accurate many-body approaches that are based on first principles and complementary to each other. While Boltzmann-type kinetic equations allow for accurate inclusion of electron-electron scattering and thermalization in plasmas and simple solids, the advantage of TDDFT is the access to core level electrons and realistic band structure of complex materials.

\section{Discussion and outlook}\label{s:outlook}
Quantum phenomena are omnipresent in plasmas, and their importance is rapidly increasing in numerous areas of plasma physics. Quantum effects are particularly relevant at low temperatures or/and high densities such as in compact astrophysical objects or in strongly compressed laboratory systems. An overview on the different quantum effects and their manifestation in plasmas was given in paper I \cite{bonitz_pop_26} and in the recent roadmap \cite{vorberger_wdm_26}. In this review we extended the discussion of paper I to nonequilibrium and time-dependent phenomena in dense quantum plasmas. We analyzed the different time scales and the main physical processes in dense quantum plasmas that govern the relaxation towards thermal equilibrium. In contrast to classical plasmas, in dense quantum plasmas (taking solid density with $r_s \sim 1$ as a reference) the relevant time scales are very short -- on the scale of a few femtoseconds to picoseconds requiring special dedicated tools for diagnostic and modeling.

We presented a detailed overview on the current status of time-resolved experiments with dense plasmas. Here the main drivers are free electron laser facilities and their capabilities for monitoring the time evolution of quantum plasmas with pump-probe techniques using x-rays - the source that is based suited to interact with dense plasmas. Of particular importance is x-ray Thomson scattering (XRTS) where recently significant progress in experiments and dedicated simulations, in particular, using DFT and quantum Monte Carlo simulations, has been achieved \cite{bonitz_pop_26}. The next level of XRTS is the application of pump probe techniques that gives access to the time evolution of dense quantum plasmas. To simulate these measurements nonequilibrium techniques are required.  
Therefore, the main part of this review was devoted to different simulation methods that are suitable for dense quantum plasmas out of equilibrium, cf. Fig.~\ref{fig:methods-noneq}: The standard simulation tools are kinetic equations, such as the Lenard-Balescu and Boltzmann equation, molecular dynamics and hydrodynamics. In addition, novel more advanced and more accurate methods have emerged that were discussed in some detail: 
time-dependent density functional theory (TDDFT, both, linear response and real-time versions), generalized (non-Markovian) quantum kinetic equations (QKE), and quantum hydrodynamics (QHD). These methods are seeing a rapid development that are expected to overcome current open questions. For TDDFT, these are the choice of the exchange-correlation functional, the importance of non-adiabatic (memory) effects and concepts to properly capture electron-electron correlations and thermalization. For QKE important questions are the extension to large basis sets and ab initio (DFT based) input data and the smooth connection to Markovian kinetic equations, in the long time limit. Finally, for QHD, still the main open questions concern the accurate treatment of quantum diffraction (Bohm potential and extensions) and exchange effects as well as of strong Coulomb correlations.

Each of the nonequilibrium methods, in particular, TDDFT, QKE and QHD, has its advantages and limitations, but often the precise applicability limits are not known, because no exact benchmarks are available. This is in contrast to quantum plasmas in equilibrium where fermionic quantum Monte Carlo simulations allow for rigorous benchmarks in broad parameter ranges, e.g.~\cite{filinov_pre_23,bonitz_pop_24}. In nonequilibrium exact simulations would require to solve the Schrödinger equation or the von Neumann equation for the density operator, which is possible only for small systems, but not for plasma applications. Therefore, the most accurate nonequlibrium methods available are based on generalized quantum kinetic equations that were discussed in Sec.~\ref{s:gen-qka}. However, these methods compute the density matrix and have large computational overhead, as compared to TDDFT or hydrodynamics, and can presently be performed only for small systems or model systems. For example, extensive simulations that combine strong coupling, quantum effects and various time dependent external excitations have been performed for one-dimensional plasmas \cite{makait_cpp_23, makait_cpp_25}  or lattice models, e.g. \cite{schluenzen_prb16,bonitz_pssb23,joost_prr_25}. Nevertheless, such model studies could be the basis to systematically improve the input for other simulations in the near future, including the exchange-correlation functional of TDDFT, closures of hydrodynamic equations, or the proper choice of the Bohm potential, in QHD. Such a ``downfolding'' procedure that starts from the most accurate approach  available (fermionic PIMC), was introduced for quantum plasmas in equilibrium in paper I \cite{bonitz_pop_26}. A similar procedure in nonequilibrium should start from quantum kinetic theory and would allow to significantly improve less advanced simulation methods, cf. Fig.~ \ref{fig:methods-noneq-quant}, beyond standard approximation schemes, possibly also with the assistance of AI tools.

At the same time one has to realize that the properties of dense quantum plasmas far from equilibrium are extremely complex and the excitation scenarios tremendously diverse.
Therefore, none of the methods that were discussed in this paper will be capable to alone fully describe all relevant situations.
The way to go, therefore, will be a parallel development and smart combination of different methods \cite{bonitz_pop_24} which allows one to fully exploit the advantages of each of them and, at the same time, to preserve maximum accuracy: the access to strong correlations and ultrafast processes, by generalized quantum kinetic equations, the ability to capture atomic core levels and realistic band structure of condensed matter systems by DFT and TDDFT, and the ability to track transport and collective properties on large space and time scales by quantum and radiation hydrodynamics.

\ack{This article is dedicated to Werner Ebeling on the occasion of his 90th birthday who is one of the pioneers of quantum plasma theory and simulation. Already in the 1960s and early 1970s he produced important theoretical results, together with Yuri Klimontovich (Moscow). This was the basis for the development of a strong school in quantum statistical and quantum kinetic theory in Rostock, Greifswald and Berlin (including D. Kremp, W.D. Kraeft, G. Röpke, M. Schlanges and their students) that produced important theory papers and influential text books, e.g.,~\cite{red-book,green-book}. These concepts have been picked up by many students and scientists worldwide and were also complemented by state of the art computer simulations -- works that are still highly recognized today, as seen by recent reviews \cite{bonitz_pop_24,bonitz_pop_26,vorberger_wdm_26}, as well as the present article.
We further acknowledge useful discussions with 
Stephanie Hansen, Thomas Hentschel, Normand Modine, and Cheng-Wei Lee.}

\funding{
The work of the Kiel group has been supported by the Deutsche Forschungsgemeinschaft via grants BO1366-13/2 and BO1366-16/2.
AK, ADB, YY, and AS were partially supported by Sandia National Laboratories' Laboratory Directed Research and Development (LDRD) Project No. 233196.
This work was performed, in part, at the Center for Integrated Nanotechnologies, an Office of Science User Facility operated for the U.S.\ Department of Energy (DOE) Office of Science.
Sandia National Laboratories is a multi-mission laboratory managed and operated by National Technology \& Engineering Solutions of Sandia, LLC (NTESS), a wholly owned subsidiary of Honeywell International Inc., for the U.S. Department of Energy’s National Nuclear Security Administration (DOE/NNSA) under contract DE-NA0003525. This written work is authored by an employee of NTESS. The employee, not NTESS, owns the right, title and interest in and to the written work and is responsible for its contents. Any subjective views or opinions that might be expressed in the written work do not necessarily represent the views of the U.S.\ Government. The publisher acknowledges that the U.S.\ Government retains a non-exclusive, paid-up, irrevocable, world-wide license to publish or reproduce the published form of this written work or allow others to do so, for U.S.\ Government purposes. The DOE will provide public access to results of federally sponsored research in accordance with the DOE Public Access Plan. 
TD and ZM received funding from the European Research Council
(ERC) under the European Union's Horizon 2022 research and innovation
programme (Grant agreement No.~101076233, ``PREXTREME'').
Views and opinions expressed are, however, those of the authors only
and do not necessarily reflect those of the European Union or the
European Research Council Executive Agency. Neither the European
Union nor the granting authority can be held responsible for them.
TD gratefully acknowledges funding from the Deutsche Forschungsgemeinschaft (DFG) via project DO 2670/1-1. Computations were performed on a Bull Cluster at the Center for
Information Services and High-Performance Computing (ZIH) at
Technische Universit\"at Dresden, at the Norddeutscher Verbund
f\"ur Hoch- und H\"ochstleistungsrechnen (HLRN) under grant
mvp00024, and on the high-performance computer Otus at the NHR Center "Paderborn Center for Parallel Computing (PC2)" (project ID 27589, HiFi-WDM).
}

\roles{
\textbf{M. Bonitz}: Conceptualization (equal); Investigation (equal); Methodology (equal); Writing – original draft (equal); Writing – review and editing (equal). \\\textbf{H. Kählert}: Investigation (equal); Methodology (equal); Writing – review and editing (equal). \textbf{D. Krimans}: Investigation (equal); Methodology (equal); Writing – review and editing (equal). \textbf{C. Makait}: Investigation (equal); Methodology (equal); Writing – review and editing (equal).
\textbf{J.P. Joost}: Investigation (equal); Methodology (equal); Writing – review and editing (equal).
\textbf{E. Schroedter}: Investigation (equal); Methodology (equal); Writing – review and editing (equal).
\textbf{D.O. Gericke}: Investigation (equal); Methodology (equal); Writing – review and editing (equal).
\textbf{A. Kononov}: Investigation (equal); Methodology (equal); Writing – review and editing (equal).
\textbf{A.D. Baczewski}: Investigation (equal); Methodology (equal); Writing – review and editing (equal).
\textbf{U. Zastrau}: Investigation (equal); Methodology (equal); Writing – review and editing (equal).
\textbf{Y. Yao}: Investigation (equal); Methodology (equal); Writing – review and editing (equal).
\textbf{A. Schleife}: Investigation (equal); Methodology (equal); Writing – review and editing (equal).
\textbf{J. Vorberger}: Conceptualization (equal); Investigation (equal); Methodology (equal); Writing – review and editing (equal).
\textbf{Zh. Moldabekov}: Investigation (equal); Methodology (equal); Writing – review and editing (equal).
\textbf{T. Dornheim}: Investigation (equal); Methodology (equal); Writing – review and editing (equal).
}

\data{Sample text inserted for demonstration.}

\suppdata{There is no supplementary data to this article.}

\printbibliography
\end{document}